\documentclass[a4paper,10pt]{article}
\usepackage[T1]{fontenc}
\usepackage{lmodern}
\usepackage[margin=23mm,top=25mm,bottom=25mm]{geometry}
\usepackage{amsmath,amssymb,amsthm,mathtools,booktabs,tabularx,array}
\usepackage{needspace,microtype}
\usepackage[unicode,hidelinks,bookmarksdepth=2]{hyperref}
\newcommand{\tr}{\operatorname{tr}}
\newcommand{\Tr}{\operatorname{Tr}}
\newcommand{\vrow}[1]{\operatorname{vec}_{\rm row}(#1)}
\newcommand{\Herm}{\operatorname{Herm}}
\newcommand{\Ran}{\operatorname{ran}}
\newcommand{\LDtag}[1]{\mathrm{LD}_{#1}}
\newcommand{\LDcond}[1]{\hyperref[cond:ld]{\ensuremath{(\LDtag{#1})}}}
\newcommand{\Rea}{\operatorname{Re}}
\newcommand{\Ima}{\operatorname{Im}}
\newcommand{\ii}{\mathrm{i}}
\newcommand{\one}{I}
\newcommand{\R}{\mathbb R}
\newcommand{\C}{\mathbb C}
\newcommand{\CBCRmax}{C_{\mathrm{BCR}}^{\max}}
\newcommand{\CNH}{C_{\mathrm{NH}}}
\newcommand{\CH}{C_{\mathrm H}}
\newcommand{\CN}{C_{\mathrm N}}
\newcommand{\CS}{C_{\mathrm{SLD}}}
\newcommand{\CR}{C_{\mathrm{RLD}}}
\newcommand{\CM}{C_{\mathrm{MLD}}}
\newcommand{\Kop}{\mathcal K}
\newcommand{\normt}[1]{\lVert #1\rVert_1}
\newcommand{\pairmat}{\begin{pmatrix}0&1\\-1&0\end{pmatrix}}
\theoremstyle{plain}
\newtheorem{theorem}{Theorem}[section]
\newtheorem{prop}[theorem]{Proposition}
\newtheorem{lem}[theorem]{Lemma}
\newtheorem{cor}[theorem]{Corollary}
\theoremstyle{definition}
\newtheorem{definition}[theorem]{Definition}
\theoremstyle{remark}
\newtheorem*{remark}{Remark}
\numberwithin{equation}{section}
\hypersetup{pdftitle={Block Extensions of the Quantum Fisher Metric in Multiparameter Estimation},
 pdfauthor={Koichi Yamagata},pdfsubject={Quantum estimation, monotone metrics and covariance bounds},
 pdfkeywords={multiparameter quantum estimation, quantum Fisher information, Holevo bound, spin factors}}
\title{\bfseries Block Extensions of the Quantum Fisher Metric\\ in Multiparameter Estimation}
\author{Koichi Yamagata\\[4pt]
\small Institute of Science and Engineering, Kanazawa University, Kanazawa, Japan\\
\small Correspondence: \href{mailto:yamagata@se.kanazawa-u.ac.jp}{\texttt{yamagata@se.kanazawa-u.ac.jp}}\\
\small ORCID: \href{https://orcid.org/0000-0003-1277-3468}{0000-0003-1277-3468}}
\date{}
\begin{document}
\maketitle
\begin{abstract}
A measurement that extracts all the available information in one tangent direction of a quantum statistical model can lose information in another. We construct a quantum Fisher metric on tuples of tangent vectors by coupling the directions through a positive block operator. The associated tangent cost, extended to $+\infty$ when no logarithmic derivative exists, contracts under quantum channels acting on the state and the coupling operator. It bounds the classical Fisher information of every measurement. Minimizing the cost of a prescribed estimator response gives a dual quadratic form that remains well defined for singular couplings. Maximizing this form over nested families of couplings yields the maximum block Cramér--Rao bound, the Nagaoka--Hayashi bound, the Holevo bound and the bounds for fixed logarithmic derivative parameters. We give a faithful three-parameter model in which the maximum block bound strictly exceeds the Nagaoka--Hayashi bound. For spin factor models, a single coupling at the reference state certifies the attainability of the Nagaoka--Hayashi bound for every positive definite weight, with a suitable response for each weight. For each fixed weight in a $d$-parameter model, at most $\lceil d/2\rceil$ distinct logarithmic derivative constraints suffice to recover the Holevo bound. An optimal product coupling selects these constraints and pairs the weighted estimation directions. The logarithmic derivative parameter can be optimized independently for each pair. The Holevo and maximum logarithmic derivative bounds therefore coincide in every locally identifiable two-parameter model, including at singular states.
\end{abstract}

\section{Introduction}\label{sec:introduction}
For a single parameter, measuring the symmetric logarithmic derivative (SLD) extracts the full quantum Fisher information in the tangent direction of the model \cite{BraunsteinCaves1994}. For several parameters, the optimal observables for different directions can be incompatible. A metric on individual tangent vectors describes the information available in each direction separately. What does the requirement of a \emph{common measurement} imply for the geometry of several directions taken together?

We address this question by coupling the directions with a positive block operator. On the tangent side, the resulting metric bounds the classical Fisher information of every measurement. On the cotangent side, a single quadratic form gives the cost of prescribing the response of an estimator. The choice of admissible couplings then distinguishes bounds with different operational meanings. Two consequences will be central. For a spin factor, one coupling certifies the attainable risk for every positive weight. For the Holevo bound, an optimal product coupling selects a finite set of covariance constraints adapted to the weight.

\paragraph{The estimation problem.}
Let $\rho_\theta$ be a finite-dimensional quantum statistical model with $\theta\in\R^d$. At an interior point $\theta_0$, we assume local identifiability, by which we mean that the tangent vectors $D_j=\partial_j\rho_\theta|_{\theta_0}$ are linearly independent over $\R$. A measurement $M$ on a single copy of the state, described by a positive operator-valued measure (POVM), and an estimator $\hat\theta$ based on its outcome are locally unbiased at $\theta_0$ if
\begin{equation}
 \mathbb E_{\theta_0}[\hat\theta]=\theta_0,\qquad
 \left.\partial_j\mathbb E_\theta[\hat\theta_i]\right|_{\theta=\theta_0}
   =\delta_{ij}\quad(1\le i,j\le d).
 \label{eq:intro-local-unbiased}
\end{equation}
Here $\mathbb E_\theta$ denotes expectation under the measurement outcome law. Given a real symmetric weight $W>0$, the optimal single-copy risk is the infimum of the weighted trace of the covariance matrix $V_{\theta_0}(M,\hat\theta)$,
\begin{equation}
 C_{\rm opt}(W)=
 \inf_{(M,\hat\theta):\,\text{locally unbiased at }\theta_0}
       \Tr\!\left(W V_{\theta_0}(M,\hat\theta)\right).
 \label{eq:intro-risk}
\end{equation}
At a faithful state, the Fisher information matrix $J_\beta$ of the $\beta$-logarithmic derivative ($\beta$-LD) gives the constraint $V\succeq J_\beta^{-1}$ on the real covariance matrix. Following~\cite{Yamagata2021}, we define the fixed $\beta$-LD bound and the maximum LD bound by
\begin{equation}
 C^{(\beta)}(W):=\min_{\substack{V=V^{\mathsf T}\in\R^{d\times d}\\ V\succeq J_\beta^{-1}}}\Tr(WV),
 \qquad
 \CM(W):=\max_{0\le\beta\le1}C^{(\beta)}(W).
 \label{eq:intro-ld-bounds}
\end{equation}
The endpoints $\beta=0$ and $\beta=1$ correspond to the SLD and the right logarithmic derivative (RLD), respectively, for faithful states. At a singular state, we use~\eqref{eq:intro-ld-bounds} with $J_\beta^{-1}$ replaced by the minimum cost matrix $B_\beta$ of~\eqref{eq:finite-quot}. In particular, $B_1$ is the limit of $B_\beta$ as $\beta\uparrow1$ (Theorem~\ref{th:fixed-beta-duality}).
Together with the Holevo bound $\CH(W)$~\cite{Holevo2011} and the Nagaoka--Hayashi (NH) bound $\CNH(W)$~\cite{Nagaoka1989,Conlon2021}, these bounds satisfy
\begin{equation}
 \CS(W)=C^{(0)}(W)\ \le\ \CM(W)\ \le\ \CH(W)\ \le\ \CNH(W)\ \le\ C_{\rm opt}(W).
 \label{eq:intro-bound-order}
\end{equation}

On the complexified tangent space at a faithful state, $\CM(W)$ is the strongest weighted bound obtainable from the covariance constraint of any single monotone quantum Fisher metric \cite{Yamagata2021}. Indeed, among the normalized operator monotone functions with slope $f'(1)=(1+\beta)/2$, the $\beta$-LD metric is minimal, so its inverse imposes the strongest constraint. The conjugate slope $(1-\beta)/2$ gives the same constraint on real covariances (Corollary~\ref{prop:ordinary-metric-extrema}). More generally, the information matrix of any normalized monotone metric in the classification of Petz~\cite{Petz1996} is an average of the signed $t$-LD information matrices $J_t$ with respect to a probability measure on $[-1,1]$. For a symmetric metric this reduces to an average of $\Rea J_\beta$ over $[0,1]$ (Theorem~\ref{thm:petz-ld-measure}).

\paragraph{Coupling the tangent directions.}
The dual formulations of the NH and Holevo bounds in \cite{YamagataIkeura} contain a common operator block $K$. Write $\rho=\rho_{\theta_0}$. For the NH bound, $K$ ranges over normalized operator blocks. For the Holevo bound, $K=L\otimes\rho$ with $L\succeq0$ and $\Rea L=I_d$, where $\Rea$ denotes entrywise real part. We take this block as the starting point and allow the number $m$ of quantities to be estimated to differ from $d$.

\begin{definition}[Block coupling operator]\label{def:block-coupling}
For a state $\rho$ on $\mathcal H$, an integer $m\ge1$ and $u\in\R^m$, let $U(u)\colon\mathcal H\to\C^m\otimes\mathcal H$ be the map $U(u)\psi=u\otimes\psi$. A \emph{block coupling operator} for $\rho$ is an operator $K=(K_{ab})_{a,b=1}^m$ on $\C^m\otimes\mathcal H$ in the family
\begin{equation}
 \mathcal B_m^{\le}(\rho)
 =\bigl\{K\succeq0:\ U(u)^\dagger K U(u)\preceq\|u\|^2\rho
       \quad(\forall u\in\R^m)\bigr\}.
 \label{eq:block-admissibility}
\end{equation}
We call $K$ \emph{normalized} if equality holds in~\eqref{eq:block-admissibility} for every real $u$ and denote the normalized family by $\mathcal B_m(\rho)$. A coupling operator of the form $L\otimes\rho$ is called a \emph{product coupling operator}.
\end{definition}
For a column $R=(R_1,\ldots,R_m)^{\mathsf T}$ of self-adjoint estimator operators, $K_{ab}$ couples the $a$th and $b$th components in the cost $q_K(R)=\tr(R^\dagger K R)$. Denote the minimum cost at prescribed response $T_{aj}=\tr(D_jR_a)$ by $\Phi_T(K)$. Keeping $K$ fixed makes $\Phi_T(K)$ a quadratic form on tuples of differentials of the quantities to be estimated. When extended logarithmic derivatives exist in every model direction, this form is the squared dual norm of the extended quantum Fisher metric. The response formulation remains valid for singular couplings as well.

Absorbing the weight into the response yields a \emph{block Cramér--Rao bound} for each $K$. Its maximum over the full admissible family is the \emph{maximum block Cramér--Rao bound}, $\CBCRmax(W)$. Maximizing the same cost over the normalized family, its product subfamily and the fixed-$\beta$ subfamily gives the NH, Holevo and fixed $\beta$-LD bounds, respectively. The distinction between the full and normalized families has consequences even at faithful states. In a three-parameter model on a seven-level system, a single admissible coupling gives a strictly larger lower bound than the NH bound (Appendix~\ref{app:pointwise-seven}).

\paragraph{Attainment and spectral reduction.}
For two parameters the NH bound agrees with Nagaoka's bound \cite{Nagaoka1989}, as shown in \cite{Conlon2021}. In a faithful two-parameter qubit model it is attainable for every positive definite weight \cite{Nagaoka1991}. An eight-parameter qutrit example is also known. At the maximally mixed state, a symmetric informationally complete measurement attains the NH bound for the identity weight \cite{Das2025}. Spin factors, which include the qubit Bloch ball, provide examples with arbitrarily many parameters. Earlier work determined the single-copy optimum in these models and constructed randomized SLD measurements attaining it \cite{YamagataSpin}. Theorem~\ref{thm:spin-factor} identifies the coupling that certifies that optimum. Once $K_{\rm SF}$ is chosen at the reference state, each $W>0$ admits a response $T$ with $T^{\mathsf T}T=W$ for which $\Phi_T(K_{\rm SF})$ equals the NH bound, the maximum block Cramér--Rao bound and the optimal single-copy risk.

For the Holevo bound, Yamaguchi and Tajima \cite{YT2026} characterized the covariance region by imposing all the $\beta$-LD constraints simultaneously. We ask which constraints suffice to recover the minimum of $\Tr(WV)$ for \emph{one given weight}. An optimal product coupling $K=(I_d+\ii A)\otimes\rho$ answers this question in two ways. The spectrum of $\ii A$ selects at most $\lceil d/2\rceil$ distinct $\beta$-LD constraints on a common covariance matrix, and the orthogonal normal form of $A$ determines how to pair the weighted estimation directions. Previous two-parameter results include the equality $\CM=\CH$ and its explicit value when the two SLDs lie in a three-dimensional real space invariant under the commutation operator $\mathcal D$ \cite{Yamagata2021}, and a one-variable dual formula for faithful models \cite{Sidhu2021}. The pair decomposition gives $\CH(W)=\CM(W)$ for every locally identifiable two-parameter model, including at singular states.

Section~\ref{sec:start} states the main results. Sections~\ref{sec:metric-contraction} and~\ref{sec:risk} prove channel contraction, the dual representations of the estimation bounds and attainment for spin factors. Sections~\ref{sec:lifted-spectrum}--\ref{sec:holevo-finite} analyze product couplings and derive the finite spectral and pairwise formulas. Section~\ref{sec:examples} computes the metric and its dual for classical, qubit, spin factor and pure-state models.

\section{Main results}\label{sec:start}\label{sec:nh-metric}
A single coupling operator $K$ determines a tangent cost and a cotangent quadratic form. The tangent cost bounds the information that a measurement can extract along a tuple of directions. The cotangent form bounds the sum of variances for estimands with prescribed differentials. We first give these bounds for fixed $K$, then identify a common optimal coupling for spin factor models and show how an optimal product coupling determines the Holevo bound.

\subsection{The extended quantum Fisher metric and measurement information}\label{sec:main-geometry}
Consider a model on a finite-dimensional Hilbert space $\mathcal H$. At an interior point $\theta_0$ of the parameter domain, write $\rho=\rho_{\theta_0}$ and $D_j=\partial_j\rho_\theta|_{\theta_0}$. The tangent space $T_\rho\mathcal M$ is the real span of the linearly independent operators $D_1,\ldots,D_d$.
Identify each row of $B\in\R^{m\times d}$ with the tangent vector $X_a(B)=\sum_j B_{aj}D_j$, and denote the resulting tuple by $X(B)$.
We write $\tr$ for the trace on the physical system and $\Tr$ for the trace of a numerical matrix. We regard a column of operators $R=(R_1,\ldots,R_m)^{\mathsf T}$ as a map from $\mathcal H$ to $\C^m\otimes\mathcal H$.

\begin{definition}[Extended quantum logarithmic derivative and Fisher metric]\label{def:nhmetric}
Equip the real Hilbert space $\mathcal E_m=\mathcal L_{\rm sa}(\mathcal H)^{\oplus m}$ of $m$-tuples of self-adjoint operators with the inner product $\langle L,R\rangle=\sum_a\tr(L_a R_a)$.
Given $K\in\mathcal B_m^{\le}(\rho)$ and a tangent tuple $X$, an \emph{extended quantum logarithmic derivative} of $X$ with respect to $K$
is a solution $L_X\in\mathcal E_m$ of
\begin{equation}
 \Gamma_K L_X=X,\qquad
 (\Gamma_K L)_a:=\Herm\!\left(\sum_{b=1}^m K_{ab}L_b\right)
 \quad(1\le a\le m).
 \label{eq:block-logarithmic-derivative}
\end{equation}
Here $\Herm Z=(Z+Z^\dagger)/2$.
Extended quantum logarithmic derivatives exist for all tangent tuples $X$ precisely under the condition
\begin{equation*}
 (T_\rho\mathcal M)^{\oplus m}\subseteq\Ran\Gamma_K.
 \tag{\(\LDtag{K}\)}\label{cond:ld}
\end{equation*}
Under this condition, the \emph{extended quantum Fisher metric} on $X,Y\in(T_\rho\mathcal M)^{\oplus m}$ is given by
\begin{equation}
 g_K(X,Y)=\langle X,L_Y\rangle
 =\Rea\tr(L_X^\dagger K L_Y)=\langle X,\Gamma_K^+Y\rangle
 \label{eq:nh-metric-def}
\end{equation}
for any extended quantum logarithmic derivatives $L_X,L_Y$. Here $+$ denotes the Moore--Penrose inverse, so $\Gamma_K^+X$ is the solution of minimum Hilbert--Schmidt norm.
Let $\vrow B$ denote the column obtained by stacking the rows of $B$ in order. The real symmetric $md\times md$ matrix $\widehat F_K$ defined by
\begin{equation}
 g_K\bigl(X(B),X(B')\bigr)
 =\vrow{B}^{\mathsf T}\widehat F_K\,\vrow{B'}
 \qquad(B,B'\in\R^{m\times d})
 \label{eq:metric-row-matrix}
\end{equation}
is the \emph{extended quantum Fisher information matrix}. By~\eqref{eq:nh-metric-def}, it is the Gram matrix of the extended quantum logarithmic derivatives for the row-coordinate basis.
Under~\LDcond{K}, $\widehat F_K$ is positive definite and hence invertible.
\end{definition}
For $K=I_m\otimes\rho$, equation~\eqref{eq:block-logarithmic-derivative} reduces in each row to the SLD equation $X_a=(\rho L_{X,a}+L_{X,a}\rho)/2$, and $g_K$ is the direct sum of the SLD metrics. For $m=1$, admissibility means $0\preceq K\preceq\rho$, and the only normalized coupling is $\rho$.

For any $K\succeq0$, define the \emph{minimum cost} of a tangent tuple $X\in(T_\rho\mathcal M)^{\oplus m}$ by
\begin{equation}
 \bar g_K[X]:=
 \begin{cases}
 \langle X,\Gamma_K^+X\rangle_{\mathcal E_m},&X\in\Ran\Gamma_K,\\
 +\infty,&X\notin\Ran\Gamma_K .
 \end{cases}
 \label{eq:nh-metric-cost}
\end{equation}
This is the infimum of the trace of the upper left block, attained whenever finite, in the Gram representation~\eqref{eq:gram-minimum-trace}. Under~\LDcond{K}, we have $\bar g_K[X]=g_K(X,X)$. Assigning the value $+\infty$ to directions without an extended logarithmic derivative allows the contraction inequality below to include the boundary of the admissible family.

\begin{theorem}[Contraction under quantum channels]\label{thm:nh-contraction}
Let $\Lambda$ be a parameter-independent quantum channel and set
$\rho'=\Lambda(\rho)$, $D'_j=\Lambda(D_j)$ and $K'=(\operatorname{id}_m\otimes\Lambda)(K)$.
The output tangent space is the real span of the $D'_j$.
If $K\in\mathcal B_m^{\le}(\rho)$, then $K'\in\mathcal B_m^{\le}(\rho')$, and normalization is preserved.
For any tangent tuple $X\in(T_\rho\mathcal M)^{\oplus m}$, write $X'=\Lambda^{\oplus m}X:=(\Lambda(X_a))_{a=1}^m$. Then
\begin{equation}
 \bar g_{K'}[\Lambda^{\oplus m}X]\le \bar g_K[X].
 \label{eq:nh-metric-channel}
\end{equation}
If the input satisfies~\LDcond{K}, the output satisfies~\LDcond{K'} and
\begin{equation}
 g_{K'}(X',X')\le g_K(X,X).
 \label{eq:contraction-tangent-metric}
\end{equation}
\end{theorem}

If $K_j\in\mathcal B_m^{\le}(\rho)$ all refer to the same state and each satisfies~\LDcond{K_j}, then any finite convex combination $\sum_j w_jg_{K_j}$ with fixed weights is again a metric that contracts under channels. It is the pullback of the metric for $\bigoplus_j K_j$ under $X\mapsto(\sqrt{w_j}X)_j$ (Proposition~\ref{prop:mixture-pullback}).
For a measurement channel the output is classical, and the contraction inequality bounds its Fisher information.
\begin{cor}[Fisher information bound for measurements]\label{cor:nh-classical}\label{prop:pointwise-fisher}
For a finite-outcome measurement $M=(M_x)_x$, set $p_x=\tr(\rho M_x)$, $\dot p_x=(\tr(D_jM_x))_{j=1}^d$ and
$F_M=F(M)=\sum_{p_x>0}\dot p_x\dot p_x^{\mathsf T}/p_x$.
For every $K\in\mathcal B_m^{\le}(\rho)$,
\begin{equation}
 \Tr(BF_MB^{\mathsf T})\le \bar g_K[X(B)]\qquad(B\in\R^{m\times d}).
 \label{eq:measured-cost-bound}
\end{equation}
If $K\in\mathcal B_m(\rho)$, the minimum cost after measurement equals the left-hand side.
Under~\LDcond{K}, the information matrix and the weighted information for $H=B^{\mathsf T}B$ satisfy
\begin{equation}
 I_m\otimes F_M\preceq\widehat F_K,\qquad
 h(H):=\sup_M\Tr(HF_M)\le g_K\bigl(X(B),X(B)\bigr).
 \label{eq:ng-matrix}
\end{equation}
\end{cor}
The same bounds hold for general outcome spaces by the finite-partition approximation~\eqref{eq:finite-partition-fisher}. Sections~\ref{sec:proof-channel-geometry} and~\ref{sec:proof-measurement-geometry} prove the contraction inequality and the measurement bound, respectively.

\subsection{The dual metric and four estimation bounds}\label{sec:main-dual-bounds}
The rows of $B$ specify tangent directions. The rows of a response matrix $T\in\R^{m\times d}$ specify differentials of the quantities to be estimated. Indeed, for $\eta_m(\theta)=T\theta$ we have $d\eta_{m,a}|_{\theta_0}=\sum_j T_{aj}\,d\theta_j$, and the pairing with a tangent tuple is
$\ell_{\eta_m}(X(B))=\sum_a d\eta_{m,a}(X_a(B))=\Tr(TB^{\mathsf T})$. Local unbiasedness imposes the response constraints $\tr(D_jR_a)=T_{aj}$ on the estimator operators. Minimizing $q_K(R)$ under these constraints gives a quadratic form on the cotangent space.
\begin{prop}[Dual form for a fixed coupling operator]\label{prop:dual-representations}
Fix an admissible coupling operator $K\in\mathcal B_m^{\le}(\rho)$.
There is a unique real symmetric positive semidefinite matrix $\widehat F_K^{\vee}$ representing the minimum cost below for all response matrices $T\in\R^{m\times d}$.
We call it the \emph{dual matrix} of the extended quantum Fisher metric. The superscript $\vee$ denotes the quadratic form on the cotangent space.
\begin{equation}
 \begin{aligned}
 \Phi_T(K)&:=\min_{\substack{R\in\mathcal E_m\\\tr(D_jR_a)=T_{aj}\ (\forall a,j)}}\tr(R^\dagger K R)
              =\vrow{T}^{\mathsf T} \widehat F_K^{\vee}\,\vrow{T},\\
 \widehat F_K^{\vee}&=\widehat F_K^{-1},\qquad
 \Phi_T(K)=\|\ell_{\eta_m}\|_{K,*}^2
   =\vrow{T}^{\mathsf T}\widehat F_K^{-1}\,\vrow{T}
   \quad\text{under~\LDcond{K}}.
 \end{aligned}
 \label{eq:nh-metric-inverse}
\end{equation}
For any $K$, the regularization $K_\varepsilon=(1-\varepsilon)K+\varepsilon(I_m\otimes\rho)$, $0<\varepsilon<1$, satisfies~\LDcond{K_\varepsilon},
and $\widehat F_{K_\varepsilon}^{-1}\to\widehat F_K^\vee$ as $\varepsilon\downarrow0$.
For each $T$, the function $K\mapsto\Phi_T(K)$ is upper semicontinuous on the admissible family.
The dual matrix is concave in $K$. For all $K_0,K_1\in\mathcal B_m^{\le}(\rho)$ and $0\le s\le1$,
\[
 \widehat F_{(1-s)K_0+sK_1}^{\vee}
 \succeq (1-s)\widehat F_{K_0}^{\vee}+s\widehat F_{K_1}^{\vee}.
\]
\end{prop}

A change of local coordinates leaves the coupling operator $K$ unchanged. It transforms the components of tangent vectors and covectors, while the basis of $\C^m$ indexing the blocks $K_{ab}$ remains fixed.
For a change of coordinates from $\theta$ to $\vartheta$, let $A_{j\alpha}=\partial\theta^j/\partial\vartheta^\alpha$ at the reference point and set $P=I_m\otimes A$.
The tangent basis transforms as $D_\alpha^{(\vartheta)}=\sum_j A_{j\alpha}D_j^{(\theta)}$. The corresponding matrices are
\[
 \begin{aligned}
 \widehat F_K^{(\vartheta)}
   &=P^{\mathsf T}\widehat F_K^{(\theta)}P
   &&\text{under~\LDcond{K}},\\
 \widehat F_K^{\vee,(\vartheta)}
   &=P^{-1}\widehat F_K^{\vee,(\theta)}P^{-\mathsf T}
   &&\text{for every admissible $K$}.
 \end{aligned}
\]
Indeed, with $T_\vartheta=T_\theta A$, the response constraints give the same feasible set in either chart, so $\Phi^{(\vartheta)}_{T_\theta A}(K)=\Phi^{(\theta)}_{T_\theta}(K)$.
This identity and~\eqref{eq:nh-metric-inverse} give the second transformation law even when the dual matrix is singular.

Section~\ref{sec:gram-dual-forms} proves~\eqref{eq:nh-metric-inverse}. Section~\ref{sec:dual-form-proof} establishes upper semicontinuity, concavity and the regularization limit. If a channel preserves linear independence of the $d$ tangent directions, then $\widehat F_K^{\vee,\rm in}\preceq\widehat F_{K'}^{\vee,\rm out}$ in the same local coordinates (Corollary~\ref{cor:dual-channel-geometry}).

To incorporate the weight $W$ into the response, put $S=\sqrt W$ and estimate $S\theta$. If $\hat\theta$ has covariance $V$, the sum of the variances of $S\hat\theta$ is $\Tr(SVS)=\Tr(WV)$. Bounding this sum for fixed $K$ and then varying $K$ over four different families gives the following representations.
\begin{theorem}[Four estimation bounds from one dual form]\label{thm:unified-bounds}\label{prop:two-duals}\label{prop:nh-metric}
Let $W=W^{\mathsf T}>0$ and $m\ge d$, and let $T\in\R^{m\times d}$ be obtained from $S=\sqrt W$ by appending zero rows.
For every $K\in\mathcal B_m^{\le}(\rho)$, $\Phi_T(K)$ is a lower bound on the weighted variance $\Tr(WV)$ of any locally unbiased estimator.
We call it the \emph{block Cram\'er--Rao bound} for $K$.
Its maximum over the full admissible family is the \emph{maximum block Cram\'er--Rao bound}, denoted by $\CBCRmax(W)$.
Maximizing the same function $\Phi_T(K)$ over the indicated families gives
\begin{equation}
 \begin{aligned}
 \CBCRmax(W)&:=\max_{K\in\mathcal B_m^{\le}(\rho)}\Phi_T(K),\\
 \CNH(W)&=\max_{K\in\mathcal B_m(\rho)}\Phi_T(K),\\
 \CH(W)&=\max_{L\in\mathcal H_m}\Phi_T(L\otimes\rho),\\
 C^{(\beta)}(W)&=\max_{\Omega\in\mathfrak J_m}\Phi_T\bigl((I_m+\ii\beta\Omega)\otimes\rho\bigr)
          \qquad(0\le\beta\le1,\ m\text{ even}).
 \end{aligned}\label{eq:three-metric-bounds}
\end{equation}
Here $\CNH$, $\CH$ and $C^{(\beta)}$ are the NH, Holevo and fixed $\beta$-LD bounds, respectively. The two matrix families are $\mathcal H_m=\{L\in\C^{m\times m}:L\succeq0,\ \Rea L=I_m\}$ and
$\mathfrak J_m=\{\Omega\in\R^{m\times m}:\Omega^{\mathsf T}=-\Omega,\ \Omega^2=-I_m\}$, where $\Rea$ and $\Ima$ denote the entrywise real and imaginary parts.
Each maximum in~\eqref{eq:three-metric-bounds} is independent of $m$ in the stated range. For the first three bounds, $m=d$ suffices.
At every state rank, the bounds and the optimal one-copy risk in~\eqref{eq:intro-risk} satisfy
\begin{equation}
 C^{(\beta)}(W)\le\CH(W)\le\CNH(W)\le\CBCRmax(W)\le C_{\rm opt}(W).
 \label{eq:unified-bound-order}
\end{equation}
\end{theorem}
The LD parameter $t$ in~\cite{Yamagata2021} ranges over $[-1,1]$. Since $\mathfrak J_m$ is invariant under $\Omega\mapsto-\Omega$, we can absorb the sign of $t$ into $\Omega$ and set $\beta=|t|$ in~\eqref{eq:three-metric-bounds}.
The last representation requires even $m$ because $\Omega$ defines an orthogonal complex structure on the real row space.

The proof is given in Section~\ref{sec:unified-proof}. Table~\ref{tab:coupling-families} lists the minimum row counts and the domains of maximization for positive definite weights.
\begin{table}[htbp]
\centering
\caption{Coupling families for the weighted estimation bounds}\label{tab:coupling-families}
\small
\begin{tabular}{@{}lll@{}}
\toprule
Bound & Minimum row count & Maximization domain\\
\midrule
Maximum block Cram\'er--Rao & $d$ & $K\in\mathcal B_d^{\le}(\rho)$\\
NH & $d$ & $K\in\mathcal B_d(\rho)$\\
Holevo & $d$ & $L\in\mathcal H_d$\\
Fixed $\beta$-LD ($0<\beta\le1$) & $m=2\lceil d/2\rceil$ & $\Omega\in\mathfrak J_m$\\
SLD ($\beta=0$) & $d$ & $K=I_d\otimes\rho$ fixed\\
\bottomrule
\end{tabular}
\end{table}
For instance, $K=I_d\otimes\rho$ gives the usual SLD bound $\Phi_S(I_d\otimes\rho)=\Tr(WJ_0^{-1})$. At a faithful state, $\beta=1$ gives the RLD bound.
The inequality $\CNH(W)\le\CBCRmax(W)$ can be strict. For a faithful seven-level model with three parameters, Appendix~\ref{app:pointwise-seven} exhibits
a single $K$ for which $\CNH(I_3)\le352/225<8/5=\Phi_{I_3}(K)\le\CBCRmax(I_3)$, as shown in~\eqref{eq:seven-bound-gap}.

\subsection{A coupling operator attaining the NH bound for spin factor models}\label{sec:main-spin}
For a spin factor model, one normalized coupling operator realizes the optimal single-copy risk determined in~\cite{YamagataSpin} for every positive definite weight.
Let $G_1,\ldots,G_q$ be traceless self-adjoint operators on an $n$-dimensional system satisfying
$G_\mu G_\nu+G_\nu G_\mu=2\delta_{\mu\nu}I$.
Write $\gamma(u)=\sum_{\mu=1}^q u_\mu G_\mu$. A spin factor model is a smooth state model of the form
$\rho_\theta=(I+\gamma(r(\theta)))/n$ with $\|r(\theta)\|\le1$.
Write $J_0>0$ for the SLD information matrix and $r=r(\theta_0)$ for the spin factor coordinate at the reference point.

\begin{theorem}[A spin factor coupling common to all weights]\label{thm:spin-factor}
At the reference point there exist self-adjoint operators $\gamma_1,\ldots,\gamma_d$ in the real span of $G_1,\ldots,G_q$ with the following properties.
They satisfy $\gamma_a\gamma_b+\gamma_b\gamma_a=2\delta_{ab}I$, and the coupling operator
\begin{equation}
 (K_{\rm SF})_{ab}=\sqrt\rho\,\gamma_a\gamma_b\sqrt\rho
 \qquad (1\le a,b\le d)
 \label{eq:spin-coupling}
\end{equation}
belongs to the normalized family $\mathcal B_d(\rho)$.
For this single $K_{\rm SF}$, in every system of local coordinates $\theta$ and for every positive definite weight $W$,
there exists a response $T$ with $T^{\mathsf T}T=W$ such that
\begin{equation}
 \begin{aligned}
 \Phi^{(\theta)}_T(K_{\rm SF})
 &=\CNH(W)=\CBCRmax(W)=C_{\rm opt}(W)\\
 &=\bigl(\Tr\sqrt{J_0^{-1/2}WJ_0^{-1/2}}\bigr)^2 .
 \end{aligned}
 \label{eq:spin-attainment}
\end{equation}
A randomized measurement of SLDs attains this value on one copy. The state at the reference point may be singular.
\end{theorem}

When $d\ge2$, the dual matrix of this weight-independent coupling has a nontrivial kernel. The next corollary identifies a family of responses in that kernel.
\begin{cor}[Dual form for responses parametrized by symmetric matrices]\label{cor:spin-dual}
In any local coordinates $\theta$ there exists a matrix $A$ with $A^{\mathsf T}A=J_0$ such that, for every real symmetric $S$,
$\Phi^{(\theta)}_{SA}(K_{\rm SF})=(\Tr S)^2$.
In particular, $\Tr S=0$ implies $\vrow{SA}\in\ker\widehat F_{K_{\rm SF}}^{\vee,(\theta)}$.
Hence~\LDcond{K_{\rm SF}} fails when $d\ge2$.
\end{cor}
Section~\ref{sec:spin-proof} gives the proof. At the center of the four-level, five-parameter spin factor model, $W=J_0$ gives $\CNH(J_0)=\CBCRmax(J_0)=25$. Equation~\eqref{eq:example-clifford-dual} in Section~\ref{sec:examples} gives the dual form for arbitrary responses $T$ in this example and identifies its kernel.

\subsection{Finite spectral constraints and a pair decomposition of the Holevo bound}\label{sec:main-holevo}
The product form $K=L\otimes\rho$ in the Holevo bound separates the state from the matrix $L$ that couples the estimation directions. Fix $W>0$ and write $L=I_m+\ii A$ with $A^{\mathsf T}=-A$. Each eigenvalue $t$ of $\ii A$ lies in $[-1,1]$ and the corresponding logarithmic derivative parameter is $\beta=|t|$.
For each $t$, set $\Kop_t(Y)=\tfrac{1+t}{2}\rho Y+\tfrac{1-t}{2}Y\rho$.
The minimum cost for a complex response $y\in\C^d$ defines a Hermitian matrix $B_t$ by
\begin{equation}
 y^\dagger B_t y=\min_{\substack{Y\in\mathcal L(\mathcal H)\\\tr(D_jY)=y_j\ (1\le j\le d)}}
 \tr\!\left[Y^\dagger\Kop_t(Y)\right].
 \label{eq:finite-quot}
\end{equation}
We have $B_{-t}=\overline{B_t}$. If $\rho>0$ or $|t|<1$, then $B_t=J_t^{-1}$, where $(J_t)_{jk}=\tr[D_j\Kop_t^+(D_k)]$ is the $t$-LD Fisher information matrix. The covariance constraint at fixed $\beta$ takes the form $V\succeq B_\beta$ even at the endpoints for singular states (Theorem~\ref{th:fixed-beta-duality}).
Let $\ii A=\sum_t t\Pi_t$ be the spectral decomposition. By Theorem~\ref{prop:spectrum-dual-norm}, the dual matrix of $L\otimes\rho$ is
\begin{equation}
 \widehat F_{L\otimes\rho}^{\vee}=\sum_t\Pi_t\otimes B_t.
 \label{eq:opening-product-fisher}
\end{equation}

If $\rho>0$ or $\operatorname{spec}(\ii A)\subset(-1,1)$, condition~\LDcond{L\otimes\rho} holds (Proposition~\ref{prop:joint-fisher}). Inverting~\eqref{eq:opening-product-fisher} on each eigenspace gives the extended information matrices
\begin{equation}
 \begin{aligned}
 \text{Holevo}\qquad
 &\widehat F_{L\otimes\rho}=\sum_t\Pi_t\otimes J_t,\\
 \text{fixed $\beta$-LD}\qquad
 &\widehat F_{(I_m+\ii\beta\Omega)\otimes\rho}
     =I_m\otimes\Rea J_\beta-\Omega\otimes\Ima J_\beta
     \qquad(\Omega\in\mathfrak J_m).
 \end{aligned}
 \label{eq:opening-beta-fisher}
\end{equation}
The matrices $B_t$ and $J_t$ are in general complex Hermitian. Combining the conjugate components at $t$ and $-t$ makes $\widehat F_{L\otimes\rho}^{\vee}$ and $\widehat F_{L\otimes\rho}$ real symmetric in the real row coordinates.
Equation~\eqref{eq:beta-fisher-components} in Section~\ref{sec:lifted-spectrum} recovers the ordinary $J_\beta$ from the blocks at fixed $\beta$.

Which finite set of constraints on a real symmetric covariance candidate $V_\theta$ suffices to recover $\CH(W)$? For each nonempty finite set $\mathcal S\subset[-1,1]$, consider the minimum
\begin{equation}
 c_{\mathcal S}(W):=\min_{\substack{V_\theta=V_\theta^{\mathsf T}\in\R^{d\times d}\\
                                  V_\theta\succeq B_t\ (t\in\mathcal S)}}\Tr(WV_\theta).
 \label{eq:finite-T-program}
\end{equation}
Since $V_\theta$ is real, the constraints at $t$ and $-t$ are equivalent.
\begin{theorem}[Finite spectral constraints for the Holevo bound at fixed weight]\label{thm:finite-spectrum}
For every $W>0$ and every state rank, there exists a symmetric set $\mathcal S_*=\mathcal S_*(W)$ such that
\begin{equation}
 \CH(W)=c_{\mathcal S_*}(W)
  =\max_{\substack{\varnothing\ne\mathcal S=-\mathcal S\subset[-1,1]\\ |\mathcal S|\le d}}c_{\mathcal S}(W).
 \label{eq:finite-main}
\end{equation}

With $m=d$, choose any $L_*=I_d+\ii A_*$ attaining the Holevo maximum in~\eqref{eq:three-metric-bounds}. One may then take
\begin{equation}
 \mathcal S_*=\operatorname{spec}(\ii A_*)=\operatorname{spec}(-\ii A_*).
 \label{eq:optimal-holevo-spectrum}
\end{equation}

There are at most $\lfloor d/2\rfloor$ positive points, and $0\in\mathcal S_*$ if $d$ is odd. In particular, for each fixed $W>0$, at most $\lceil d/2\rceil$ distinct constraints $V_\theta\succeq B_\beta$ with $\beta\in[0,1]$ suffice to recover $\CH(W)$.
\end{theorem}

The orthogonal normal form of $A_*$ also determines how to pair the weighted estimation directions.
\begin{cor}[The Holevo bound as a sum over pairs of estimands]\label{cor:holevo-pair-sum}
For $P\in\R^{2\times d}$, write the fixed $\beta$-LD bound on the sum of the variances for the two-component estimand $P\theta$ as
\begin{equation}
 c_\beta(P):=
 \min_{\substack{V=V^{\mathsf T}\in\R^{2\times2}\\ V\succeq Q_\beta(P)}}\Tr V
 =\Tr\Rea Q_\beta(P)+2\bigl|\Ima (Q_\beta(P))_{12}\bigr|,
 \qquad Q_\beta(P):=P B_\beta P^{\mathsf T}.
 \label{eq:two-response-beta-bound}
\end{equation}

For even $m\ge d$, let $T\in\R^{m\times d}$ be obtained by appending zero rows to $\sqrt W$.
For each $O\in O(m)$, let $T_j(O)$ consist of rows $2j-1$ and $2j$ of $OT$. Then, at every state rank,
\begin{equation}
 \CH(W)=\max_{O\in O(m)}
          \sum_{j=1}^{m/2}\ \max_{0\le\beta_j\le1}c_{\beta_j}\bigl(T_j(O)\bigr).
 \label{eq:holevo-pair-sum}
\end{equation}
If $m=d$ is odd, add the one-direction SLD term $rB_0r^{\mathsf T}$ for the last row $r$ of $O\sqrt W$ to the sum over $\lfloor d/2\rfloor$ pairs, then maximize over $O\in O(d)$.
\end{cor}

Local unbiasedness for $P\theta$ requires each of the two estimator operators $R_a$ to satisfy $\tr(D_kR_a)=P_{ak}$ for all $d$ original parameters ($1\le k\le d$).
In~\eqref{eq:holevo-pair-sum} a single orthogonal matrix $O$ selects all pairs. Once they are fixed, the parameters $\beta_j$ can be optimized independently. For two parameters, taking $m=d=2$ leaves one pair.
\begin{cor}[Equality of the Holevo and maximum LD bounds for two parameters]\label{cor:metric-two}\label{cor:two-from-finite}
For every locally identifiable two-parameter model and every $W>0$, regardless of the rank of $\rho$,
\begin{equation}
 \CH(W)=\max_{0\le\beta\le1}c_{\{-\beta,\beta\}}(W)
 =\max_{0\le\beta\le1}C^{(\beta)}(W)=\CM(W).
 \label{eq:metric-two-app}
\end{equation}
\end{cor}
Sections~\ref{sec:finite-proof}--\ref{sec:metric-two-application} prove Theorem~\ref{thm:finite-spectrum} and its two corollaries.

\section{Monotonicity of the extended quantum Fisher metric and the measurement bound}\label{sec:metric-contraction}
\subsection{Positive definiteness of the metric and the normalized family}
We first verify that Definition~\ref{def:nhmetric} gives a real inner product on tuples of tangent vectors.
For self-adjoint operator columns $R,L$, we have
$\langle R,\Gamma_KL\rangle=\Rea\tr(R^\dagger K L)$. The right-hand side is symmetric in $R,L$
and equals $\|K^{1/2}L\|_{\rm HS}^2$ when $R=L$. Thus $\Gamma_K$ is positive semidefinite and self-adjoint on the real space.
Any two solutions of $\Gamma_KL_Y=Y$ differ by an element of $\ker\Gamma_K$, which is orthogonal to $X\in\Ran\Gamma_K$.
Hence $\langle X,L_Y\rangle$ is independent of the solution, and the minimum-norm solution gives the last expression in~\eqref{eq:nh-metric-def}.
If $B\ne0$, the real linear independence of the $D_j$ implies $X(B)\ne0$. Since $\Gamma_K^+$ is positive definite on $\Ran\Gamma_K$, equation~\eqref{eq:nh-metric-def} gives $g_K(X(B),X(B))>0$.

\begin{lem}[A measurement criterion for admissibility and normalization]\label{lem:block-families}
Let $K=(K_{ij})\succeq0$. For each outcome of a measurement $M=(M_x)_x$, put $p_x=\tr(\rho M_x)$ and $K(x)=(\tr(M_xK_{ij}))_{ij}$.
Then $K\in\mathcal B_m^{\le}(\rho)$ if and only if $\Rea K(x)\preceq p_x I_m$ for every outcome of every finite measurement.
The same equivalence holds with equality. The normalized family is the face of the admissible family on which the total trace $\operatorname{tr}_{\rm tot}K$ is maximal:
\begin{equation}
 \mathcal B_m(\rho)=\{K\in\mathcal B_m^{\le}(\rho):\operatorname{tr}_{\rm tot}K=m\}
 =\{K\succeq0:K_{aa}=\rho,\ K_{ab}+K_{ba}=0\ (a\ne b)\}.
 \label{eq:normalized-trace-face}
\end{equation}

\end{lem}
\begin{proof}
Taking the trace pairing of the operator inequality~\eqref{eq:block-admissibility} with $M_x$ gives $u^{\mathsf T}\Rea K(x)u\le p_x\|u\|^2$ for every real vector $u$.
Conversely, for any unit vector $\psi$, choose $|\psi\rangle\langle\psi|$ as one effect of a binary measurement. This gives the operator inequality on every $\psi$. The equality case follows in the same way.
Taking $u=e_i$ gives $\rho-K_{ii}\succeq0$. If the total trace is $m$, then
$\sum_i\tr(\rho-K_{ii})=0$, so each positive semidefinite difference vanishes.
For $i\ne j$, inserting $u=e_i+e_j$ and $e_i-e_j$ gives $\pm(K_{ij}+K_{ji})\preceq0$, hence $K_{ij}+K_{ji}=0$.
Conversely, these block conditions make the cross terms in the compression vanish, giving equality for every real $u$.
Since $I_m\otimes\rho$ attains total trace $m$, the equality set is the trace-maximizing face.
\end{proof}

\subsection{A common Gram representation for the minimum cost and the dual form}\label{sec:gram-dual-forms}
The cost of a prescribed tuple of tangent vectors and the dual form for a prescribed response admit representations in terms of the same positive semidefinite block matrix.
Let $K=(K_{ij})$ be a positive semidefinite operator on $\C^m\otimes\mathcal H$.
Since $K_{ji}=K_{ij}^\dagger$, the block conditions in~\eqref{eq:normalized-trace-face} can be written as
\begin{equation}
 K\in\mathcal B_m(\rho)\quad\Longleftrightarrow\quad
 K\succeq0,\qquad \Herm K_{ij}=\delta_{ij}\rho\quad(1\le i,j\le m).
 \label{eq:nhK}
\end{equation}
The variational representations below hold for every positive semidefinite block operator $K$.
We use the admissibility condition $K\in\mathcal B_m^{\le}(\rho)$ when comparing the cost with measurement Fisher information to bound the variance of a locally unbiased estimator.
For $B\in\R^{m\times d}$, a self-adjoint operator $P$, and a column $C=(C_1,\ldots,C_m)^{\mathsf T}$ of complex operators, impose the Gram conditions
\begin{equation}
 \Herm C_i=X_i(B)\quad(1\le i\le m),\qquad
 G=\begin{pmatrix}P&-C^\dagger\\-C&K\end{pmatrix}\succeq0.
 \label{eq:gram}
\end{equation}

Define the response map $E:\mathcal E_m\to\R^{m\times d}$ by $E(R)_{aj}=\tr(D_jR_a)$.
Equip $\R^{m\times d}$ with the Frobenius inner product $\langle T,B\rangle_{\mathrm F}=\Tr(TB^{\mathsf T})$.
The adjoint of $E$ is then the map $X$ that forms a tuple of tangent vectors:
\begin{equation}
 E^*(B)=X(B),\qquad (E^*(B))_a=X_a(B)=\sum_{j=1}^d B_{aj}D_j
 \qquad(B\in\R^{m\times d}).
 \label{eq:response-adjoint}
\end{equation}
Indeed, for any $R\in\mathcal E_m$ and $B\in\R^{m\times d}$, the definition of the adjoint gives
\[
 \langle R,E^*(B)\rangle=\langle E(R),B\rangle_{\mathrm F}
 =\sum_{a,j}B_{aj}\tr(D_jR_a)
 =\sum_a\tr\!\left(R_a\sum_j B_{aj}D_j\right)=\langle R,X(B)\rangle .
\]
Write $\mathcal A(T)=\{R\in\mathcal E_m:E(R)=T\}$ and, for any $K\succeq0$, denote the cost by $q_K(R)=\tr(R^\dagger K R)$.

Take any $(P,B,C)$ satisfying~\eqref{eq:gram} and any $R\in\mathcal E_m$.
Compressing $G$ by the operator column $\binom{I}{R}$ gives
$P-C^\dagger R-R^\dagger C+R^\dagger K R\succeq0$.
Taking its trace and using $\Rea\tr(R^\dagger C)=\sum_i\tr(R_i\Herm C_i)=\langle R,X(B)\rangle$ yields
\begin{equation}
 \tr P\ge 2\langle R,X(B)\rangle-q_K(R).
 \label{eq:gram-cost-test}
\end{equation}

\begin{prop}[Gram representation of the minimum cost]\label{thm:nh-cost}
For any $K\succeq0$ and $B\in\R^{m\times d}$, put $X=X(B)$.
\begin{subequations}
The minimum cost~\eqref{eq:nh-metric-cost} is
\begin{equation}
 \bar g_K[X]=\inf\left\{\tr P:
 P=P^\dagger,\quad \Herm C_i=X_i\ (1\le i\le m),\quad
 \begin{pmatrix}P&-C^\dagger\\-C&K\end{pmatrix}\succeq0\right\},
 \label{eq:gram-minimum-trace}
\end{equation}
with the convention $\inf\varnothing=+\infty$. The Gram conditions~\eqref{eq:gram} are feasible if and only if $X\in\Ran\Gamma_K$.
In this case, write $L_*=\Gamma_K^+X$. The pair $C_*=KL_*$, $P_*=L_*^\dagger K L_*$ attains the infimum, with
\begin{equation}
 \tr P_*=\langle X,\Gamma_K^+X\rangle=\bar g_K[X].
 \label{eq:gram-minimum-trace-attained}
\end{equation}

\end{subequations}
\end{prop}
\begin{proof}
Suppose $(P,C)$ is feasible. For $R_0\in\ker\Gamma_K$, we have $q_K(R_0)=0$.
Substituting $R=sR_0$ into~\eqref{eq:gram-cost-test} gives $\tr P\ge 2s\langle R_0,X\rangle$ for every $s\in\R$.
Thus $X\perp\ker\Gamma_K$, and self-adjointness of $\Gamma_K$ in finite dimensions implies $X\in\Ran\Gamma_K$.

Conversely, if $X\in\Ran\Gamma_K$, then $\Gamma_KL_*=X$. Substituting $R=L_*$ into~\eqref{eq:gram-cost-test} yields
$\tr P\ge 2\langle L_*,X\rangle-q_K(L_*)=\langle X,L_*\rangle$ for every feasible $(P,C)$.
Moreover, $C_*=KL_*$ satisfies $\Herm(C_{*,i})=X_i$, and the block matrix in~\eqref{eq:gram} with $P_*=L_*^\dagger KL_*$ factors as
$\binom{-L_*^\dagger}{I}K\begin{pmatrix}-L_*&I\end{pmatrix}\succeq0$.
Thus $(P_*,C_*)$ is feasible, and $\tr P_*=q_K(L_*)=\langle X,L_*\rangle$ attains the lower bound in~\eqref{eq:gram-cost-test}. This proves~\eqref{eq:gram-minimum-trace-attained}.
If $X\notin\Ran\Gamma_K$, both sides of~\eqref{eq:gram-minimum-trace} equal $+\infty$.
\end{proof}
Appendix~\ref{sec:mono-gram} gives the minimum-norm representation~\eqref{eq:gram-lift-norm} of the finite cost and, for normalized $K$, the SLD representation~\eqref{eq:min-lift-sld}.

\begin{cor}[Order reversal for the minimum cost]\label{cor:cost-block-order}
For a fixed tangent tuple $X$ of the same model and block operators on $\C^m\otimes\mathcal H$,
\begin{equation}
 0\preceq K\preceq K'\quad\Longrightarrow\quad \bar g_{K'}[X]\le\bar g_K[X].
 \label{eq:cost-block-order}
\end{equation}
\end{cor}
\begin{proof}
If $(P,C)$ satisfies the Gram conditions~\eqref{eq:gram} for $K$, then
\[
 \begin{pmatrix}P&-C^\dagger\\-C&K'\end{pmatrix}
 =\begin{pmatrix}P&-C^\dagger\\-C&K\end{pmatrix}
 +\begin{pmatrix}0&0\\0&K'-K\end{pmatrix}\succeq0 .
\]
Thus the same $(P,C)$ is feasible for $K'$. In~\eqref{eq:gram-minimum-trace} of Proposition~\ref{thm:nh-cost},
taking the infimum of $\tr P$ gives $\bar g_{K'}[X]\le\bar g_K[X]$. If the feasible set for $K$ is empty, then $\bar g_K[X]=+\infty$.
\end{proof}

\begin{lem}[Minimization of a quadratic form under linear constraints]\label{lem:affine-quadratic}
Let $E:U\to V$ be a linear map between finite-dimensional real inner product spaces and $A:U\to U$ a positive semidefinite self-adjoint operator.
Write $Q=A^{1/2}$ and equip its domain with the semi-inner product $\langle u,v\rangle_A:=\langle u,Av\rangle=\langle Qu,Qv\rangle$ induced by $A$, an inner product when $A>0$.
For $t\in\Ran E$, the infimum $v(t):=\inf_{Ez=t}\langle z,Az\rangle$ is attained at points $A$-orthogonal to the constraint-preserving directions $N=\ker E$.
Let $L=QN$ and let $P_L,P_{L^\perp}$ denote the orthogonal projections for the original inner product. For every $x$ satisfying $Ex=t$,
\begin{subequations}
\begin{align}
 v(t)&=\|P_{L^\perp}Qx\|^2,\label{eq:constrained-projection}\\
 \langle x,Ax\rangle=v(t)
 &\quad\Longleftrightarrow\quad \langle x,h\rangle_A=0\quad(\forall h\in N)
 \quad\Longleftrightarrow\quad Ax\in\Ran E^* .\label{eq:constrained-optimality}
\end{align}
The solution coset $a(t)=x+N\in U/N$, where $Ex=t$, depends real-linearly on $t$.
Setting $Zt=P_{L^\perp}Qx$ defines a linear map $Z:\Ran E\to L^\perp$ independent of the representative $x$, and
\begin{equation}
 v(t)=\langle t,Gt\rangle,\qquad G=Z^*Z .
 \label{eq:quotient-response-form}
\end{equation}
Here $G$ is the unique positive semidefinite self-adjoint operator on $\Ran E$ representing $v$.
\end{subequations}
\end{lem}
\begin{proof}
Every feasible point has the form $x+h$ with $h\in N$. Since $Qh\in L$, the orthogonal decomposition $U=L^\perp\oplus L$ gives
\[
 \langle x+h,A(x+h)\rangle
 =\|Qx+Qh\|^2
 =\|P_{L^\perp}Qx\|^2+\|P_LQx+Qh\|^2 .
\]
Since $-P_LQx\in L=QN$, the second term attains its minimum $0$ at $Qh=-P_LQx$. This proves~\eqref{eq:constrained-projection}.
At every minimizer $x_*=x+h$ we have $Qx_*=Qx-P_LQx=P_{L^\perp}Qx$.

The point $x$ itself is a minimizer precisely when the second term vanishes at $h=0$, that is, when $Qx\perp QN$.
By $\langle Qx,Qh\rangle=\langle x,h\rangle_A=\langle Ax,h\rangle$, this is the middle condition in~\eqref{eq:constrained-optimality}, equivalently $Ax\in N^\perp$.
The definition of the adjoint gives $h\perp\Ran E^*\iff\langle Eh,y\rangle=0\ (\forall y\in V)\iff h\in N$. Taking orthogonal complements in finite dimensions yields $N^\perp=\Ran E^*$.

The map $t\mapsto a(t)$ is the inverse of the isomorphism $U/N\to\Ran E,\ [x]\mapsto Ex$.
Since $P_{L^\perp}Q$ vanishes on $N$, it takes the same value $Zt$ on every representative $x$ of $a(t)$.
Thus~\eqref{eq:constrained-projection} gives $v(t)=\|Zt\|^2=\langle t,Z^*Zt\rangle$. Uniqueness of $G$ follows by polarization.
\end{proof}

\begin{lem}[Dual representation for a positive semidefinite block operator]\label{lem:slice}
Extend the minimum-cost definition in~\eqref{eq:nh-metric-inverse} to an arbitrary positive semidefinite block operator $K$.
For each $T\in\R^{m\times d}$, define $\Phi_T(K)$ by the infimum in the first line below. Then
\begin{equation}
 \begin{aligned}
 \Phi_T(K)&:=\inf_{R'\in\mathcal A(T)}q_K(R')\\
 &=\min_{R'\in\mathcal A(T)}q_K(R')
 =\max_{P,B,C\,:\,\eqref{eq:gram}}\bigl\{2\Tr(TB^{\mathsf T})-\tr P\bigr\}.
 \end{aligned}
 \label{eq:slice}
\end{equation}
Both optima are attained. A feasible $R\in\mathcal A(T)$ is optimal precisely under the following condition:
\begin{equation}
 q_K(R)=\Phi_T(K)
 \quad\Longleftrightarrow\quad
 \Gamma_KR\in(\ker E)^\perp=\Ran E^* .
 \label{eq:response-optimality}
\end{equation}
Moreover,
\begin{equation}
 \Phi_T(K)=\max_{B\in\R^{m\times d}}\bigl\{2\Tr(TB^{\mathsf T})-\bar g_K[X(B)]\bigr\}.
 \label{eq:cost-conjugate}
\end{equation}
\end{lem}
\begin{proof}
Since $D_1,\ldots,D_d$ are real-linearly independent, their Gram matrix $S_{jk}=\tr(D_jD_k)$ is invertible.
With $D^j=\sum_k(S^{-1})_{kj}D_k$ we have $\tr(D_\ell D^j)=\delta_{\ell j}$.
Define a linear map $R_0:\R^{m\times d}\to\mathcal E_m$ assigning an operator column to each response $T$ by
\begin{equation}
 R_0(T):=\left(\sum_{j=1}^d T_{aj}D^j\right)_{a=1}^m.
 \label{eq:slice-right-inverse}
\end{equation}
Because $E(R_0(T))_{a\ell}=\sum_j T_{aj}\tr(D_\ell D^j)=T_{a\ell}$, $R_0$ is a right inverse of $E$.

Take any $R\in\mathcal A(T)$ and any $(P,B,C)$ satisfying the Gram conditions~\eqref{eq:gram}.
The constraint $E(R)=T$, the adjoint identity~\eqref{eq:response-adjoint}, and inequality~\eqref{eq:gram-cost-test} give
\begin{equation}
 2\langle T,B\rangle_{\rm F}-\tr P
 =2\langle R,X(B)\rangle-\tr P
 \le q_K(R).
 \label{eq:slice-weak-duality}
\end{equation}

We now construct a point attaining equality in~\eqref{eq:slice-weak-duality}.
By~\eqref{eq:slice-right-inverse}, $\mathcal A(T)$ is nonempty.
Lemma~\ref{lem:affine-quadratic} with $A=\Gamma_K$ and $t=T$ gives a minimizer $R_*$,
and~\eqref{eq:constrained-optimality} gives the optimality criterion~\eqref{eq:response-optimality}.
By~\eqref{eq:response-adjoint}, $\Gamma_KR\in\Ran E^*$ precisely when each component $(\Gamma_KR)_a=\Herm((KR)_a)$ lies in the real span of $D_1,\ldots,D_d$.
Thus for $R_*$ there exists $B_*\in\R^{m\times d}$ such that
\begin{equation}
 E(R_*)=T,\qquad \Gamma_KR_*=E^*(B_*)=X(B_*).
 \label{eq:slice-dual-coefficients}
\end{equation}
Writing the Lagrangian for the response constraint $T-E(R)=0$ as $q_K(R)+2\langle B,T-E(R)\rangle_{\rm F}$ identifies the multiplier as $2B$ and the second identity in~\eqref{eq:slice-dual-coefficients} as the stationarity condition in $R$.

Put $C_*=KR_*$ and $P_*=R_*^\dagger K R_*$. Then $\Herm(C_{*,a})=(\Gamma_KR_*)_a=X_a(B_*)$ and
\begin{equation}
 \begin{pmatrix}P_*&-C_*^\dagger\\-C_*&K\end{pmatrix}
 =\begin{pmatrix}-R_*^\dagger\\ I\end{pmatrix}K
  \begin{pmatrix}-R_*&I\end{pmatrix}\succeq0 .
 \label{eq:gram-cost-optimizer}
\end{equation}
Thus $(P_*,B_*,C_*)$ satisfies the Gram conditions~\eqref{eq:gram}.
By~\eqref{eq:slice-dual-coefficients},
\[
 \langle T,B_*\rangle_{\rm F}
 =\langle R_*,E^*(B_*)\rangle
 =\langle R_*,\Gamma_KR_*\rangle=q_K(R_*)=\tr P_* .
\]
Hence $2\langle T,B_*\rangle_{\rm F}-\tr P_*=q_K(R_*)$,
which gives equality in~\eqref{eq:slice-weak-duality} and proves~\eqref{eq:slice}.

For fixed $B$, Proposition~\ref{thm:nh-cost} identifies the infimum of $\tr P$ under the Gram constraints in~\eqref{eq:slice} with $\bar g_K[X(B)]$. Taking this infimum first gives~\eqref{eq:cost-conjugate}, with the maximum attained at $B_*$.
The proof also applies to linearly dependent tangent vectors whenever $T\in\Ran E$, since $\mathcal A(T)$ is then nonempty.
\end{proof}

\begin{proof}[Proof of Proposition~\ref{prop:dual-representations} for fixed $K$]
With $A=\Gamma_K$, Lemma~\ref{lem:affine-quadratic} gives $v(T)=\Phi_T(K)$, and~\eqref{eq:slice-right-inverse} gives $\Ran E=\R^{m\times d}$.
Thus~\eqref{eq:quotient-response-form}, written in row coordinates $\tau=\vrow{T}$, determines a unique real symmetric positive semidefinite matrix $\widehat F_K^{\vee}$ such that $\Phi_T(K)=\tau^{\mathsf T}\widehat F_K^{\vee}\tau$.

Under \LDcond{K} we have $\bar g_K[X(B)]=g_K(X(B),X(B))$. Since $\Tr(TB^{\mathsf T})=\ell_{\eta_m}(X(B))$, the conjugate representation~\eqref{eq:cost-conjugate} gives the variational formula for the dual norm.
In the coordinates $b=\vrow{B}$ of~\eqref{eq:metric-row-matrix},
\[
 \Phi_T(K)=\|\ell_{\eta_m}\|_{K,*}^2
 =\max_b\bigl\{2\tau^{\mathsf T}b-b^{\mathsf T}\widehat F_K b\bigr\}
 =\tau^{\mathsf T}\widehat F_K^{-1}\tau .
\]
The maximum in the last equality is attained at $b=\widehat F_K^{-1}\tau$. The quadratic forms agree for every $\tau$, whence $\widehat F_K^{\vee}=\widehat F_K^{-1}$.
\end{proof}

\subsection{Contraction under quantum channels}\label{sec:proof-channel-geometry}
\begin{proof}[Proof of Theorem~\ref{thm:nh-contraction}]
The entries of $K'$ are $\Lambda(K_{ij})$, and complete positivity gives $K'\succeq0$.
For real $u$, let $U_{\rm in}(u)$ and $U_{\rm out}(u)$ denote $u\otimes I$ on the input and output systems, respectively. The input admissibility condition~\eqref{eq:block-admissibility} and positivity of $\Lambda$ give
\[
 U_{\rm out}(u)^\dagger K'U_{\rm out}(u)
 =\sum_{i,j}u_i u_j\Lambda(K_{ij})
 =\Lambda\bigl(U_{\rm in}(u)^\dagger K U_{\rm in}(u)\bigr)
 \preceq \|u\|^2\rho' .
\]
If the input compression equals $\|u\|^2\rho$ for every $u$, equality also holds at the output.

Fix a tangent tuple $X$ and take $(P,C)$ satisfying the input Gram conditions~\eqref{eq:gram} with $\Herm C_i=X_i$.
Put $P'=\Lambda(P)$ and $C'_i=\Lambda(C_i)$. Complete positivity and preservation of adjoints by $\Lambda$ give
\begin{equation}
 (\operatorname{id}_{m+1}\otimes\Lambda)(G)
 =\begin{pmatrix}P'&-(C')^\dagger\\-C'&K'\end{pmatrix}\succeq0,\qquad
 \Herm C'_i=\Lambda(\Herm C_i)=\Lambda(X_i)=X'_i .
 \label{eq:contraction-gram-image}
\end{equation}
Thus $(P',C')$ is feasible for $X'=\Lambda^{\oplus m}X$, and trace preservation gives $\tr P'=\tr P$.
The Gram representation~\eqref{eq:gram-minimum-trace} yields $\bar g_{K'}[X']\le\tr P$. Taking the infimum at the input gives~\eqref{eq:nh-metric-channel}. If the input feasible set is empty, the right-hand side is $+\infty$.

Under \LDcond{K} we have $\bar g_K[X]<\infty$ for every $X$. Equations~\eqref{eq:nh-metric-channel} and~\eqref{eq:nh-metric-cost} therefore imply $X'\in\Ran\Gamma_{K'}$.
Since $D'_j=\Lambda(D_j)$, varying $X$ allows $X'$ to range over all output tangent tuples. Thus \LDcond{K'} holds, and writing both costs as squared metric norms gives~\eqref{eq:contraction-tangent-metric}.
If the channel loses a tangent direction, $X'=0$ may hold for $X\ne0$, so the pullback of the output metric may be degenerate.
\end{proof}

\begin{cor}[Channel monotonicity of the dual form]\label{cor:dual-channel-geometry}
In the notation of Theorem~\ref{thm:nh-contraction}, let $E_{\rm out}(R')_{aj}=\tr(D'_jR'_a)$ be the output response map.
Set $\Phi_T^{\rm out}(K')=+\infty$ if response $T$ cannot be realized at the output. For every $T\in\R^{m\times d}$,
\begin{equation}
 \Phi_T^{\rm in}(K)\le\Phi_T^{\rm out}(K').
 \label{eq:channel-dual-form}
\end{equation}
If the output tangent vectors are real-linearly independent, the dual matrices in the same parameter coordinates satisfy
\begin{equation}
 \widehat F_K^{\vee,\rm in}\preceq \widehat F_{K'}^{\vee,\rm out}.
 \label{eq:channel-dual-matrix}
\end{equation}

\end{cor}
\begin{proof}
If $T\notin\Ran E_{\rm out}$, the right-hand side of~\eqref{eq:channel-dual-form} is $+\infty$ by definition.
If $T\in\Ran E_{\rm out}$, the conjugate representation~\eqref{eq:cost-conjugate} of Lemma~\ref{lem:slice} applies at both the input and the output.
For each $B$ put $X=X(B)$. Subtract both sides of~\eqref{eq:nh-metric-channel} from $2\Tr(TB^{\mathsf T})$ and take the supremum over $B$ to obtain~\eqref{eq:channel-dual-form}.
If the output tangent vectors are independent, every $T$ can be realized. By~\eqref{eq:nh-metric-inverse}, both sides of~\eqref{eq:channel-dual-form} are
quadratic forms in $\vrow{T}$, so their comparison gives~\eqref{eq:channel-dual-matrix}.
If \LDcond{K} also holds at the input, then~\eqref{eq:nh-metric-inverse} identifies both sides of~\eqref{eq:channel-dual-matrix} with the inverses of the respective extended information matrices.
\end{proof}

\subsection{Measurement information and single-copy estimation bounds}\label{sec:proof-measurement-geometry}
\begin{proof}[Proof of Corollary~\ref{cor:nh-classical}]
Write the output of the measurement channel $\Lambda_M(A)=\operatorname{diag}(\tr(M_xA))_x$ as
$K_M=(\operatorname{id}_m\otimes\Lambda_M)(K)=\bigoplus_x K(x)$, where $K(x)=(\tr(M_xK_{ij}))_{ij}$.
The output tangent tuple $X_M=\Lambda_M^{\oplus m}X(B)$ satisfies $X_M(x)=B\dot p_x$ at each outcome $x$.

First suppose $\Rea K(x)=p_xI_m$ for every $x$. For $K\in\mathcal B_m(\rho)$ this follows from Lemma~\ref{lem:block-families}.
If $p_x=0$, the function $\theta\mapsto\tr(\rho_\theta M_x)$ takes its minimum $0$ at the interior point $\theta_0$, so $\dot p_x=0$.
The following real diagonal operator column $s$ therefore solves the extended logarithmic derivative equation after the measurement:
\[
 s(x):=\begin{cases}B\dot p_x/p_x,&p_x>0,\\0,&p_x=0,\end{cases}
 \qquad
 (\Gamma_{K_M}s)(x)=\Rea K(x)\,s(x)=p_xs(x)=X_M(x).
\]
Evaluating~\eqref{eq:nh-metric-cost} at this solution gives
\begin{subequations}
\begin{equation}
 \bar g_{K_M}[X_M]=\langle s,X_M\rangle
 =\sum_{p_x>0}\frac{\|B\dot p_x\|^2}{p_x}=\Tr(BF_MB^{\mathsf T}).
 \label{eq:normalized-measurement-cost}
\end{equation}
For arbitrary $K\in\mathcal B_m^{\le}(\rho)$, Lemma~\ref{lem:block-families} gives
$\Delta_x:=p_xI_m-\Rea K(x)\succeq0$.
Put $\widetilde K(x):=K(x)+\Delta_x$ and $\widetilde K_M:=\bigoplus_x\widetilde K(x)$. Then
\[
 \widetilde K_M-K_M=\bigoplus_x\Delta_x\succeq0,\qquad
 \Rea\widetilde K(x)=p_xI_m .
\]
Applying contraction under the measurement channel, order reversal from Corollary~\ref{cor:cost-block-order}, and the formula for the normalized output in succession gives
\begin{equation}
 \bar g_K[X(B)]
 \overset{\eqref{eq:nh-metric-channel}}{\ge} \bar g_{K_M}[X_M]
 \overset{\eqref{eq:cost-block-order}}{\ge} \bar g_{\widetilde K_M}[X_M]
 \overset{\eqref{eq:normalized-measurement-cost}}{=} \Tr(BF_MB^{\mathsf T}).
 \label{eq:measured-cost-chain}
\end{equation}
\end{subequations}
This proves the measurement bound~\eqref{eq:measured-cost-bound}.

Under \LDcond{K}, put $b=\vrow B$ and $H=B^{\mathsf T}B$. Equations~\eqref{eq:measured-cost-chain} and~\eqref{eq:metric-row-matrix} give
\[
 \begin{aligned}
 b^{\mathsf T}(I_m\otimes F_M)b&=\Tr(BF_MB^{\mathsf T})\le b^{\mathsf T}\widehat F_K b
 \qquad(\forall b\in\R^{md}),\\
 h(H)&=\sup_M\Tr(BF_MB^{\mathsf T})\le \bar g_K[X(B)]=g_K\bigl(X(B),X(B)\bigr).
 \end{aligned}
\]
The first inequality is equivalent to $I_m\otimes F_M\preceq\widehat F_K$ and, together with the second, gives~\eqref{eq:ng-matrix}.
\end{proof}

\begin{cor}[Measurement bound for the dual form]\label{cor:dual-measurement-geometry}
Under the assumptions of Corollary~\ref{cor:nh-classical}, if $F_M>0$, the dual form for response $T$ and its matrix satisfy, respectively,
\begin{align}
 \Phi_T(K)&\le\Tr(TF_M^{-1}T^{\mathsf T})\qquad(T\in\R^{m\times d}), \label{eq:measured-response-bound}\\
 \widehat F_K^{\vee}&\preceq I_m\otimes F_M^{-1}. \label{eq:measured-dual-bound}
\end{align}

\end{cor}
\begin{proof}
Substituting~\eqref{eq:measured-cost-bound} into the conjugate representation~\eqref{eq:cost-conjugate} gives
\[
 \Phi_T(K)\le\sup_B\{2\Tr(TB^{\mathsf T})-\Tr(BF_MB^{\mathsf T})\}
 =\Tr(TF_M^{-1}T^{\mathsf T}).
\]
Here we have completed the square as in \cite{YamagataIkeura}. Indeed, the difference between the right-hand side and the expression inside the supremum is
$\Tr[(B-TF_M^{-1})F_M(B-TF_M^{-1})^{\mathsf T}]$, which vanishes at $B=TF_M^{-1}$.
Since~\eqref{eq:measured-response-bound} holds for every $T$, the row-coordinate representation~\eqref{eq:nh-metric-inverse} gives the matrix inequality~\eqref{eq:measured-dual-bound}.
\end{proof}

\begin{cor}[Comparison with the optimal single-copy risk]\label{cor:pointwise-risk}
Let $m=d$ and $W>0$. For every $K\in\mathcal B_d^{\le}(\rho)$,
\begin{equation}
 \Phi_{\sqrt W}(K)\ \le\ \CBCRmax(W)\ \le\ C_{\rm opt}(W)=\inf_{M:F_M>0}\Tr(WF_M^{-1}).
 \label{eq:pointwise-risk}
\end{equation}
\end{cor}
\begin{proof}
Fix a finite measurement $M$ and put $s(x)=\dot p_x/p_x$ when $p_x>0$ and $s(x)=0$ when $p_x=0$.
Let $T_{aj}=\partial_j\eta_a(\theta_0)$ be the derivative of the quantity $\eta$ to be estimated and let $e=\hat\eta-\eta(\theta_0)$ be the estimation error.
Write $\mathbb E=\mathbb E_{\theta_0}$. Then $\mathbb E[s]=0$, $F_M=\mathbb E[ss^{\mathsf T}]$, and local unbiasedness is equivalent to
$\mathbb E[e]=0$ and $\mathbb E[es^{\mathsf T}]=T$.
For $F_M>0$, projection onto the score and the resulting residual give the covariance decomposition
\begin{equation}
 \begin{aligned}
 r&:=e-TF_M^{-1}s,\qquad \mathbb E[rs^{\mathsf T}]=T-TF_M^{-1}F_M=0,\\
 \operatorname{Cov}_{\theta_0}(\hat\eta)
 &=TF_M^{-1}T^{\mathsf T}+\mathbb E[rr^{\mathsf T}]\succeq TF_M^{-1}T^{\mathsf T}.
 \end{aligned}
 \label{eq:cot-vector-cov}
\end{equation}
The estimator $\hat\eta(x)=\eta(\theta_0)+TF_M^{-1}s(x)$ is locally unbiased and satisfies $r=0$.
Thus $\Tr(TF_M^{-1}T^{\mathsf T})$, the right-hand side of~\eqref{eq:measured-response-bound}, is the minimum sum of variances for this measurement $M$.

For $T=I_d$, the decomposition~\eqref{eq:cot-vector-cov} is due to Yamagata and Ikeura~\cite{YamagataIkeura}.
In this case, local unbiasedness implies $F_Mv=0\Rightarrow s^{\mathsf T}v=0$ almost surely, and hence $v=\mathbb E[e(s^{\mathsf T}v)]=0$. Thus a locally unbiased estimator with finite covariance requires $F_M>0$.
Consequently, the minimum weighted risk for fixed $M$ is $\Tr(WF_M^{-1})$.
On the other hand, taking $T=\sqrt W$ in~\eqref{eq:measured-response-bound} gives $\Phi_{\sqrt W}(K)\le\Tr(WF_M^{-1})$ for each $K$. The right-hand side is independent of $K$, so maximizing the left-hand side gives $\CBCRmax(W)\le\Tr(WF_M^{-1})$.

For a general POVM $M$, set $p(A)=\tr(\rho M(A))$ and $\dot p_j(A)=\tr(D_jM(A))$.
The SLD bound for finite measurements gives $|\int h\,d\dot p_j|\le\sqrt{(J_0)_{jj}}\,\|h\|_{L^2(p)}$ for each simple function $h$.
Hence there is a score $s_j\in L^2(p)$ such that $d\dot p_j=s_j\,dp$. Approximate $s=(s_j)_{j=1}^d$ in $L^2(p)$ by simple functions and let $\pi_n$ denote the corresponding finite partitions. The score and Fisher information of $M_{\pi_n}=(M(A))_{A\in\pi_n}$ satisfy
\begin{equation}
 s_{\pi_n}=\mathbb E[s\mid\pi_n]\xrightarrow{L^2(p)}s,\qquad
 F_{M_{\pi_n}}=\mathbb E[s_{\pi_n}s_{\pi_n}^{\mathsf T}]
 \longrightarrow F_M=\mathbb E[ss^{\mathsf T}].
 \label{eq:finite-partition-fisher}
\end{equation}
The measurement bound of Corollary~\ref{cor:nh-classical} therefore applies to $M$.
For a locally unbiased estimator with finite covariance, the mean is a linear functional on the finite-dimensional span of the states near $\theta_0$. Hence $\mathbb E[e_as_j]=\int\hat\eta_a\,d\dot p_j=\partial_j\mathbb E_\theta[\hat\eta_a]|_{\theta_0}=T_{aj}$. The covariance decomposition~\eqref{eq:cot-vector-cov} and the necessity of $F_M>0$ for $T=I_d$ therefore extend to general measurements.
Conversely, if $F_M>0$, then $F_{M_{\pi_n}}^{-1}\to F_M^{-1}$ by~\eqref{eq:finite-partition-fisher}. The score estimators for these finite measurements have weighted risks converging to $\Tr(WF_M^{-1})$. Thus the infimum over finite measurements equals the infimum over all measurements, proving~\eqref{eq:pointwise-risk}.
\end{proof}

\begin{remark}[Number of measurement outcomes]
For every finite measurement $M$, there is a rank-one measurement $N$ with $F_N\succeq F_M$ and at most $N_*=(\dim\mathcal H)^2+d(d+1)/2-1$ nonzero effects~\cite{YamagataSupport}.
Writing $R_W(M)=\Tr(WF_M^{-1})$ and restricting the infima to $F_M>0$, we obtain
\begin{equation}
 C_{\rm opt}(W)=\inf_M R_W(M)
 =\inf_{M\ \text{finite}}R_W(M)
 =\inf_{\substack{M\ \text{rank one}\\|\operatorname{supp}M|\le N_*}}R_W(M).
 \label{eq:risk-support-size}
\end{equation}
\end{remark}

Set $S=\sqrt W$, $\eta(\theta)=S\theta$, and $\hat\eta=S\hat\theta$. Then
$\|\hat\eta-\eta(\theta)\|^2=(\hat\theta-\theta)^{\mathsf T}W(\hat\theta-\theta)$.
When zero rows are appended to $S$ to obtain $T\in\R^{m\times d}$, the $m-d$ zero responses correspond to constant components, so the loss is independent of $m$.
The $d$ model tangent vectors $D_j$ are the same, and the estimation operators corresponding to the zero responses are included in the optimization.

Let $J_0$ denote the symmetric logarithmic derivative (SLD) information matrix. For every $v\in\R^d$, $\sup_M v^{\mathsf T}F_Mv=v^{\mathsf T}J_0v$, with the supremum attained by the spectral measurement of the SLD for $\sum_j v_jD_j$. Consequently, if a real symmetric matrix $J$ satisfies $F_M\preceq J$ for every $M$, then $J\succeq J_0$, and hence $\Tr(WJ^{-1})\le\Tr(WJ_0^{-1})$.
At $\beta=0$, the fixed $\beta$-LD representation in~\eqref{eq:three-metric-bounds} reduces to the single block
$K_0=I_m\otimes\rho$. This block gives the SLD bound directly for any $m\ge d$. On each row $\Gamma_{K_0}$ acts by
$X\mapsto(\rho X+X\rho)/2$. Each $D_j$ belongs to the range of this map for states of any rank, by~\eqref{eq:tangent-kernel-compression}.
Thus the metric of this block is the direct sum of the SLD metrics,
$g_{K_0}(X(B),X(B'))=\Tr(BJ_0(B')^{\mathsf T})$, and
\[
 C^{(0)}(W)=\|\ell_{\eta_m}\|_{K_0,*}^{\,2}
  =\sum_{i=1}^m\|d\eta_{m,i}\|_{J_0^{-1}}^2
  =\Tr(TJ_0^{-1}T^{\mathsf T})=\Tr(WJ_0^{-1}).
\]
At the endpoint $\beta\uparrow1$, the dual matrix has a limit by~\eqref{eq:nh-dual-radial}, and the bound converges to $C^{(1)}(W)$ by Theorem~\ref{th:fixed-beta-duality}. For faithful states, this value is the usual RLD bound.

\subsection{Projection onto a sufficient algebra and the classical model}
For a unital $*$-subalgebra $\mathcal A\subseteq\mathcal L(\mathcal H)$, the Hilbert--Schmidt orthogonal projection
$E_{\mathcal A}$ is a trace-preserving conditional expectation. We use the superscript $\mathcal A$ for quantities of the model reduced to $\mathcal A$. Write $\rho_\theta^{\mathcal A}=E_{\mathcal A}(\rho_\theta)$ for the reduced model and put
$\rho^{\mathcal A}=\rho_{\theta_0}^{\mathcal A}$ and $D_j^{\mathcal A}=E_{\mathcal A}(D_j)$ at the reference point.
The algebra $\mathcal A$ is sufficient if there exists a recovery channel $\mathcal R$, independent of $\theta$, such that
$\mathcal R(\rho_\theta^{\mathcal A})=\rho_\theta$ for every $\theta$~\cite{JencovaPetz2006}.
Then $\mathcal R(D_j^{\mathcal A})=D_j$, so the $d$ tangent vectors remain real-linearly independent after reduction.
For a channel $\Lambda$, write $\Lambda^{(m)}=\operatorname{id}_m\otimes\Lambda$ for its action on block operators.

\begin{cor}[Preservation of the bounds by a sufficient algebra]\label{cor:sufficient-algebra}
If $\mathcal A$ is sufficient, each of the four bounds in~\eqref{eq:three-metric-bounds} has the same value in the original and reduced models.
For each family, the entrywise projection sends every maximizer $K_*$ to a maximizer $E_{\mathcal A}^{(m)}K_*$ in the reduced model.
\end{cor}
\begin{proof}
Fix one of the four families, and let $K_*$ and $H_*^{\mathcal A}$ be maximizers in the original and reduced models, respectively.
Both projection and recovery preserve admissibility and normalization (Theorem~\ref{thm:nh-contraction}).
They also preserve the first factor $L$ for product operators, since $\Lambda^{(m)}(L\otimes\rho)=L\otimes\Lambda(\rho)$. Thus both channels map each family into its counterpart.
Denote the dual form of the reduced model by $\Phi_T^{\mathcal A}$. Channel monotonicity~\eqref{eq:channel-dual-form} and maximality give
\begin{equation}
 \Phi_T(K_*)
 \ \overset{E_{\mathcal A}}{\le}\ \Phi_T^{\mathcal A}(E_{\mathcal A}^{(m)}K_*)
 \ \le\ \Phi_T^{\mathcal A}(H_*^{\mathcal A})
 \ \overset{\mathcal R}{\le}\ \Phi_T(\mathcal R^{(m)}H_*^{\mathcal A})
 \ \le\ \Phi_T(K_*).
 \label{eq:suff-opt-chain}
\end{equation}
The two ends of~\eqref{eq:suff-opt-chain} agree, so $\Phi_T(K_*)=\Phi_T^{\mathcal A}(E_{\mathcal A}^{(m)}K_*)=\Phi_T^{\mathcal A}(H_*^{\mathcal A})$.
\end{proof}
In the Gram representation for the reduced model we may also take $P,C_i$ in $\mathcal A$. Applying $E_{\mathcal A}^{(m+1)}$ to the Gram matrix
preserves positive semidefiniteness and $\tr P$, while leaving the fixed entries $(K^{\mathcal A})_{ab}$ and $\sum_jB_{ij}D_j^{\mathcal A}$ in~\eqref{eq:gram} invariant.

\begin{cor}[Commutative sufficient algebras and classical Fisher information]\label{cor:suff-abelian}
Suppose $\mathcal A$ is commutative and sufficient, and let $(P_x)_x$ denote its minimal projections.
Set $p_x(\theta)=\tr(\rho_\theta P_x)$, $p_x=p_x(\theta_0)$, and $\dot p_x=(\partial_jp_x(\theta_0))_{j=1}^d$.
The classical Fisher information matrix $F_{\mathcal A}=\sum_{p_x>0}\dot p_x\dot p_x^{\mathsf T}/p_x$ of the measurement $(P_x)_x$ is positive definite.
The information matrix of a normalized coupling operator $K^{\mathcal A}$ in the reduced model, with $(K^{\mathcal A})_{ab}\in\mathcal A$, and the four bounds in the original model are given, respectively, by
\begin{subequations}
\begin{align}
 \widehat F_{K^{\mathcal A}}&=I_m\otimes F_{\mathcal A}, \label{eq:suff-classical-fisher}\\
 C^{(\beta)}(W)&=\CH(W)=\CNH(W)=\CBCRmax(W)=\Tr(WF_{\mathcal A}^{-1})
 \qquad(W>0,\ 0\le\beta\le1). \label{eq:suff-classical-bounds}
\end{align}
\end{subequations}
\end{cor}
\begin{proof}
Set $\tau_x=P_x/\tr P_x$. The measurement $\mathsf M(A)=(\tr(P_xA))_x$ and the channel that prepares $\tau_x$ from outcome $x$,
$\mathsf P(q)=\sum_x q_x\tau_x$, satisfy
\begin{equation}
 \mathsf P\mathsf M(A)=\sum_x\tr(P_xA)\tau_x=E_{\mathcal A}(A).
 \label{eq:suff-classical-retraction}
\end{equation}
In particular, $D_j^{\mathcal A}=\sum_x\dot p_{x,j}\tau_x$. If $p_x=0$, the function $p_x(\theta)$ attains its minimum at the interior point $\theta_0$, so $\dot p_x=0$.
Hence $v^{\mathsf T}F_{\mathcal A}v=0$ implies $v^{\mathsf T}\dot p_x=0$ for every $x$.
Thus $\sum_jv_jD_j^{\mathcal A}=0$, and linear independence of the tangent vectors gives $v=0$.

Equation~\eqref{eq:suff-classical-retraction} recovers the state, the tangent vectors, and every component of $K^{\mathcal A}$ in the reduced model.
Denote the reduced tangent tuple by $X^{\mathcal A}=(\sum_jB_{aj}D_j^{\mathcal A})_{a=1}^m$ and its measured image by $X_{\rm cl}=\mathsf M^{\oplus m}X^{\mathcal A}$.
Since $K_{\mathsf M}=\mathsf M^{(m)}K^{\mathcal A}$ and $\mathsf P^{\oplus m}X_{\rm cl}=X^{\mathcal A}$, applying the contraction inequality~\eqref{eq:nh-metric-channel} first to the measurement and then to preparation gives
\[
 \bar g_{K^{\mathcal A}}[X^{\mathcal A}]\ \ge\ \bar g_{K_{\mathsf M}}[X_{\rm cl}]
 \ \ge\ \bar g_{K^{\mathcal A}}[X^{\mathcal A}].
\]
For normalized $K^{\mathcal A}$, the middle cost equals $\Tr(BF_{\mathcal A}B^{\mathsf T})$ by~\eqref{eq:normalized-measurement-cost}.
The cost is finite for every $B$, so \LDcond{K^{\mathcal A}} holds. The two quadratic forms coincide, proving~\eqref{eq:suff-classical-fisher}.

The response $T$ in Theorem~\ref{thm:unified-bounds} satisfies $T^{\mathsf T}T=W$, so the measurement bound~\eqref{eq:measured-response-bound} gives
$\Phi_T^{\mathcal A}(K^{\mathcal A})\le\Tr(TF_{\mathcal A}^{-1}T^{\mathsf T})=\Tr(WF_{\mathcal A}^{-1})$.
By~\eqref{eq:nh-metric-inverse} and~\eqref{eq:suff-classical-fisher}, normalized $K^{\mathcal A}$ attains this upper bound.
Each of the four families contains a normalized element. Maximizing within each family and applying Corollary~\ref{cor:sufficient-algebra} gives~\eqref{eq:suff-classical-bounds}.
\end{proof}
To see the role of normalization, take $K^{\mathcal A}=tI_m\otimes\rho^{\mathcal A}$ with $0<t<1$.
Since $\Gamma_{K^{\mathcal A}}=t\Gamma_{I_m\otimes\rho^{\mathcal A}}$, the information matrix is $t^{-1}I_m\otimes F_{\mathcal A}$ and the corresponding block Cramér--Rao bound is $t\Tr(WF_{\mathcal A}^{-1})$.

\section{Dual metrics and estimation bounds}\label{sec:risk}
\subsection{Regularization of the dual matrix at the boundary}\label{sec:dual-form-proof}
Fix the response $T$ and vary the coupling operator $K$. Since the constraint set $\mathcal A(T)$ is independent of $K$, the following lemma controls the boundary behavior of the minimum cost $\Phi_T(K)$.

\begin{lem}[Limits of minimum costs under a fixed constraint]\label{lem:cost-segment-limit}
Let $\mathcal A$ be a nonempty subset of a finite-dimensional real or complex inner product space. For each nonnegative quadratic form $q$, set $v(q)=\inf_{R\in\mathcal A}q(R)$. Then $v$ is upper semicontinuous and concave in the coefficients of the form. For any nonnegative quadratic form $r$ and $q_s=(1-s)q+sr$ with $0\le s\le1$,
\begin{equation}
 (1-s)v(q)+s v(r)\ \le\ v(q_s)\ \le\ (1-s)q(R)+s r(R)
 \qquad(R\in\mathcal A).
 \label{eq:cost-segment-squeeze}
\end{equation}
In particular, $\lim_{s\downarrow0}v(q_s)=v(q)$.
\end{lem}
\begin{proof}
For each $R$, the evaluation $q\mapsto q(R)$ is continuous. Hence the superlevel set $\{q:v(q)\ge a\}=\bigcap_{R\in\mathcal A}\{q:q(R)\ge a\}$ is closed, proving upper semicontinuity.
Taking the infimum over $R$ in $q_s(R)\ge(1-s)v(q)+s v(r)$ gives the first inequality in~\eqref{eq:cost-segment-squeeze} and proves concavity. The second follows from the definition of $v(q_s)$.
As $s\downarrow0$, concavity yields $\liminf_{s\downarrow0}v(q_s)\ge v(q)$, and upper semicontinuity gives $\limsup_{s\downarrow0}v(q_s)\le v(q)$.
\end{proof}

\begin{proof}[Proof of Proposition~\ref{prop:dual-representations} (conclusion)]
\phantomsection\label{par:nh-boundary}Fix $T$. The constraint set $\mathcal A(T)$ is independent of $K$, and $q_K$ is linear in $K$. Thus Lemma~\ref{lem:cost-segment-limit} gives upper semicontinuity and concavity of $K\mapsto\Phi_T(K)$. By~\eqref{eq:nh-metric-inverse}, evaluating the asserted matrix inequality on $\tau=\vrow{T}$ gives precisely the scalar concavity inequality. Since $\tau$ ranges over $\R^{md}$, the matrix inequality follows.
Set $K_0=I_m\otimes\rho$ and approach $K$ along $K_\varepsilon=(1-\varepsilon)K+\varepsilon K_0$, $0<\varepsilon<1$.

Let $P_0$ project onto $\ker\rho$. For $u\in\ker\rho$, the function $\langle u,\rho_\theta u\rangle$ attains its minimum of zero at the interior point $\theta_0$. Differentiation gives $\langle u,D_j u\rangle=0$, and polarization yields
\begin{equation}
 P_0D_jP_0=0\qquad(1\le j\le d).
 \label{eq:tangent-kernel-compression}
\end{equation}
The map $\Gamma_{K_0}$ acts on each row by the SLD map. In an eigenbasis of $\rho$ its multiplier $(p_k+p_\ell)/2$ vanishes only when $p_k=p_\ell=0$. Thus~\eqref{eq:tangent-kernel-compression} implies $X(B)\in\Ran\Gamma_{K_0}$. Since $K_\varepsilon\succeq\varepsilon K_0$, the order reversal in~\eqref{eq:cost-block-order} gives
\[
 \bar g_{K_\varepsilon}[X(B)]\le \bar g_{\varepsilon K_0}[X(B)]
 =\varepsilon^{-1}\bar g_{K_0}[X(B)]<\infty\qquad(\forall B).
\]
The equality follows from $\Gamma_{\varepsilon K_0}=\varepsilon\Gamma_{K_0}$ and the cost formula~\eqref{eq:nh-metric-cost}.
Finiteness for every $B$ proves~\LDcond{K_\varepsilon}. Convexity of the admissible family makes $K_\varepsilon$ admissible, and $\rho>0$ implies $K_\varepsilon>0$.

Applying Lemma~\ref{lem:cost-segment-limit} to $q_{K_\varepsilon}=(1-\varepsilon)q_K+\varepsilon q_{K_0}$ gives, for $\tau=\vrow{T}$,
\[
 \tau^{\mathsf T}\widehat F_{K_\varepsilon}^{-1}\tau
 =\Phi_T(K_\varepsilon)\longrightarrow\Phi_T(K)=\tau^{\mathsf T}\widehat F_K^{\vee}\tau .
\]
Polarizing this limit gives, for every admissible $K$,
\begin{equation}
 \widehat F_K^{\vee}=\lim_{\varepsilon\downarrow0}\widehat F_{K_\varepsilon}^{-1}.
 \label{eq:nh-dual-radial}
\end{equation}
\end{proof}

When $m=d$, both the admissible and the normalized families are convex and contain $K_0=I_d\otimes\rho$. Hence $K_\varepsilon$ belongs to the same family as $K$. By~\eqref{eq:nh-dual-radial}, $\CBCRmax(W)$ and $\CNH(W)$ are the suprema of $\Phi_{\sqrt W}(K)$ over the members of their respective families satisfying~\LDcond{K}. For $\rho>0$, restricting either supremum to $K>0$ gives the same value.

For even $m$ and fixed $\Omega\in\mathfrak J_m$, put $K_{\beta,\Omega}=(I_m+\ii\beta\Omega)\otimes\rho$. Then
\[
 K_{\beta,\Omega}=\beta K_{1,\Omega}+(1-\beta)K_0,\qquad
 \lim_{\beta\uparrow1}\widehat F_{K_{\beta,\Omega}}^{-1}=\widehat F_{K_{1,\Omega}}^{\vee} .
\]
The limit follows from~\eqref{eq:nh-dual-radial} at fixed $\rho$ with $\varepsilon=1-\beta$. Section~\ref{sec:finite-spectrum} applies this formula to a two-row coupling operator.

\subsection{Local unbiasedness and the NH and Holevo primal problems}\label{sec:dual-primal}
Take $m=d$, $S=\sqrt W$, and $\eta=S\theta$. The centered estimator operators $\widetilde R_i$ for $\theta_i$ satisfy the local unbiasedness conditions~\eqref{eq:intro-local-unbiased} in the form
$\widetilde R_i=\widetilde R_i^\dagger$, $\tr(\rho\widetilde R_i)=0$, and $\tr(D_j\widetilde R_i)=\delta_{ij}$.
The centered estimator for $\eta_i$ is $R_i=\sum_k S_{ik}\widetilde R_k$, with response
$\tr(D_jR_i)=\sum_k S_{ik}\delta_{kj}=S_{ij}=\partial_j\eta_i$.
Thus $R$ satisfies the response constraint $R\in\mathcal A(S)$ of Section~\ref{sec:metric-contraction}. The remark below accounts for centering in the primal problems.

\paragraph{The primal problems.}
Put $Z(R)_{ij}=\tr(\rho R_iR_j)$ and $T=S$. Write $V_\theta$ and $V_\eta$ for candidate covariance matrices in the $\theta$ and $\eta=S\theta$ coordinates. Since $S$ is invertible and $R=S\widetilde R$, the substitution $V_\eta=SV_\theta S^{\mathsf T}$ makes $V_\eta\succeq Z(R)$ equivalent to $V_\theta\succeq Z(\widetilde R)$ and gives $\Tr V_\eta=\Tr(WV_\theta)$. In the $\eta$ coordinates the primal problems become
\begin{align}
 \CNH(W)&=\inf_{R\in\mathcal A(S),\,\mathbb L}
  \left\{\sum_i\tr(\rho\mathbb L_{ii}):
  \mathbb L_{ij}=\mathbb L_{ji}=\mathbb L_{ij}^\dagger,\ \mathbb L\succeq RR^\dagger\right\},
  \label{eq:nhp}\\
 \CH(W)&=\min_{R\in\mathcal A(S),\, V_\eta}
  \left\{\Tr V_\eta: V_\eta=V_\eta^{\mathsf T}\in\R^{d\times d},\ V_\eta\succeq Z(R)\right\}.
  \label{eq:hp}
\end{align}
The inequality in~\eqref{eq:nhp} compares operator matrices. The inequality in~\eqref{eq:hp} compares their numerical matrices of expectations in $\rho$~\cite{Conlon2021}.

The minimum in~\eqref{eq:hp} is attained even for singular $\rho$. Indeed, $Z(R)$ is the Hilbert--Schmidt Gram matrix of $(R_i\sqrt\rho)_i$. On the feasible sublevel set $\Tr V_\eta\le c$, the inequalities $0\preceq Z(R)\preceq V_\eta$ bound both $V_\eta$ and $\sum_i\|R_i\sqrt\rho\|_{\rm HS}^2$.
The image of $\mathcal A(S)$ under $R\mapsto(R_i\sqrt\rho)_i$ is a finite-dimensional closed affine space. Along a subsequence of a minimizing sequence, both $V_\eta$ and the operator tuple in this image converge. The limiting tuple has a preimage in $\mathcal A(S)$, and continuity of its Gram matrix gives feasibility.
For the NH problem~\eqref{eq:nhp}, if $\rho>0$, then $\lambda_{\min}(\rho)\operatorname{tr}_{\rm tot}\mathbb L\le\sum_i\tr(\rho\mathbb L_{ii})$. Together with $0\preceq RR^\dagger\preceq\mathbb L$, this bounds $\mathbb L$ and $R$ along a minimizing sequence. Appendix~\ref{app:nh-nonattainment} gives a singular-state example in which the infimum in~\eqref{eq:nhp} is not attained.

\begin{remark}[Centering in the normalized family]
Set $\mu_i=\tr(\rho R_i)$, $U=(\mu_i\one)_i$, and $R^0=R-U$. Since $\tr D_j=0$, we have $E(R^0)=E(R)$.
For $K\in\mathcal B_m(\rho)$ one has $K_{ii}=\rho$ and $K_{ji}=-K_{ij}$ for $i\ne j$. The $(i,j)$ and $(j,i)$ terms in $q_K(R)$ therefore sum to $\tr[K_{ij}(R_jR_i-R_iR_j)]$, which is invariant under subtraction of scalar multiples of the identity. The diagonal terms satisfy $\tr[\rho(R_i-\mu_i\one)^2]=\tr(\rho R_i^2)-\mu_i^2$. Thus $q_K(R^0)=q_K(R)-\|\mu\|^2$, and imposing centering gives the same value of $\Phi_T(K)$.

Feasible points of the primal problems can be centered directly. For NH, set $\mathbb L^0=\mathbb L-RU^\dagger-UR^\dagger+UU^\dagger$. Its entries remain self-adjoint and symmetric in their indices, and $\mathbb L^0-R^0(R^0)^\dagger=\mathbb L-RR^\dagger\succeq0$.
For Holevo, take $V_\eta^0=V_\eta-\mu\mu^{\mathsf T}$, since $Z(R^0)=Z(R)-\mu\mu^{\mathsf T}$.
Both objective values decrease by $\|\mu\|^2$, so the response-constrained and centered primal problems have the same value.
For general coupling operators $K\in\mathcal B_m^{\le}(\rho)$ we impose only the response constraint of Lemma~\ref{lem:slice}.
\end{remark}

\subsection{Covariance duality and the four bounds}\label{sec:unified-proof}
Taking the expectation in $\rho$ blockwise in the NH constraint $\mathbb L\succeq RR^\dagger$ of~\eqref{eq:nhp} gives a real symmetric matrix $V_{\eta,ij}=\tr(\rho\mathbb L_{ij})$ satisfying the Holevo constraint $V_\eta\succeq Z(R)$ of~\eqref{eq:hp}. Both objectives equal $\Tr V_\eta$, so $\CH(W)\le\CNH(W)$. On the dual side, taking expectations restricts the multiplier $K$ to the product form $L\otimes\rho$. We first determine the multipliers for a real symmetric covariance matrix.

\begin{lem}[Dual representation for a real symmetric covariance constraint]\label{lem:real-covariance}
For any $d\times d$ Hermitian matrix $Q$,
\begin{equation}
 \min_{\substack{X=X^{\mathsf T}\in\R^{d\times d}\\X\succeq Q}}\Tr X
 =\max_{Y\in\mathcal H_d}\Tr(YQ)
 =\Tr\Rea Q+\normt{\Ima Q},
 \qquad \normt{D}:=\Tr\sqrt{D^\dagger D}.
 \label{eq:real-covariance-dual}
\end{equation}
For even $m\ge d$ and $Q_m=Q\oplus0_{m-d}$, this value equals $\max_{\Omega\in\mathfrak J_m}\Tr[(I_m-\ii\Omega)Q_m]$. Moreover, every real skew-symmetric $m\times m$ matrix $D$ satisfies
\begin{equation}
 \max_{\Omega\in\mathfrak J_m}\Tr(\Omega D)
 =-\min_{\Omega\in\mathfrak J_m}\Tr(\Omega D)=\normt{D}.
 \label{eq:skew-extrema}
\end{equation}
\end{lem}
\begin{proof}
Write $Q=H+\ii D$ with $H$ real symmetric and $D$ real skew-symmetric. A multiplier $Y\succeq0$ for the constraint $X\succeq Q$ gives
\begin{equation}
 \Tr X-\Tr[Y(X-Q)]=\Tr[(I_d-\Rea Y)X]+\Tr(YQ).
 \label{eq:real-covariance-lagrangian}
\end{equation}
As $X$ ranges over all real symmetric matrices, the infimum on the right is finite precisely when $\Rea Y=I_d$, or equivalently $Y\in\mathcal H_d$. Feasible $X,Y$ therefore satisfy $\Tr X-\Tr(YQ)=\Tr[Y(X-Q)]\ge0$. To attain equality, take $X_*=H+|\ii D|$ in the primal problem. The matrix $|\ii D|=\sqrt{-D^2}$ is real symmetric, $X_*-Q=|\ii D|-\ii D\succeq0$, and $\Tr X_*=\Tr H+\normt D$.

For the dual problem, put $D_m=D\oplus0_{m-d}$ in canonical form in a real orthonormal basis. On each nonzero block $s_j\Omega_2$, with $s_j>0$ and $\Omega_2=\pairmat$, choose $\Omega_*=-\Omega_2$. This contributes $\Tr[(-\Omega_2)s_j\Omega_2]=2s_j$. The kernel is even-dimensional, so a direct sum of copies of $\Omega_2$ on the kernel completes $\Omega_*$ to an element of $\mathfrak J_m$. For any $\Omega\in\mathfrak J_m$,
$|\Tr(\Omega D_m)|\le\|\Omega\|_{\rm op}\normt{D_m}=\normt{D_m}$, and $\pm\Omega_*$ attain the extremes $\pm2\sum_j s_j$. The same argument for any real skew-symmetric $m\times m$ matrix gives~\eqref{eq:skew-extrema}.

The leading $d\times d$ principal submatrix $Y_*$ of $Y_m=I_m-\ii\Omega_*\succeq0$ belongs to $\mathcal H_d$ and satisfies $\Tr(Y_*Q)=\Tr(Y_mQ_m)=\Tr H+\Tr(\Omega_*D_m)=\Tr X_*$. This proves~\eqref{eq:real-covariance-dual} and gives optimizers on both sides.
\end{proof}

\begin{proof}[Proof of Theorem~\ref{thm:unified-bounds}]
Let $m=d$ and $S=\sqrt W$. First fix $R$ satisfying the response constraint $R\in\mathcal A(S)$.

\textbf{NH multipliers.}
For the constraint $\mathbb L\succeq RR^\dagger$ in~\eqref{eq:nhp}, a multiplier $K\succeq0$ gives the Lagrangian
\[
 q_K(R)+\sum_i\tr[(\rho-K_{ii})\mathbb L_{ii}]
       -\sum_{i<j}\tr[(K_{ij}+K_{ji})\mathbb L_{ij}].
\]
The diagonal and strictly upper triangular entries of $\mathbb L$ are independent self-adjoint variables. The infimum over $\mathbb L$ is therefore finite precisely when
\[
 K_{ii}=\rho,\quad K_{ij}+K_{ji}=0\quad(i<j)
 \quad\Longleftrightarrow\quad K\in\mathcal B_d(\rho).
\]
The equivalence follows from~\eqref{eq:normalized-trace-face}. The remaining term is $q_K(R)$. The choice $\mathbb L=cI$ with $c>\|RR^\dagger\|_{\rm op}$ is strictly feasible, and the objective is nonnegative. Strong duality therefore identifies the infimum at fixed $R$ with $\max_{K\in\mathcal B_d(\rho)}q_K(R)$.

\textbf{Holevo multipliers.}
Apply Lemma~\ref{lem:real-covariance} to $Q=Z(R)$ in~\eqref{eq:hp}. The minimum over $V_\eta$ is $\max_{L\in\mathcal H_d}\Tr(LZ(R))$. By cyclicity of the trace,
\[
 \Tr(LZ(R))=\sum_{i,j}L_{ij}\tr(\rho R_jR_i)
           =\sum_{i,j}L_{ij}\tr(R_i\rho R_j)=q_{L\otimes\rho}(R).
\]
Thus the multiplier on the operator blocks corresponding to the numerical matrix $L$ is $K=L\otimes\rho$.

\textbf{Minimization at fixed response.}
For the NH and Holevo problems take $\mathcal K=\mathcal B_d(\rho)$ and $\mathcal K=\{L\otimes\rho:L\in\mathcal H_d\}$, respectively, and denote the corresponding bound by $C(W)$. Both multiplier families are convex and compact, since $\mathcal B_d(\rho)$ and $\mathcal H_d$ are closed subsets of the positive semidefinite matrices of total trace $d$ in their respective spaces.
The set $\mathcal A(S)$ is a nonempty real affine space. The function $q_K(R)=\|K^{1/2}R\|_{\rm HS}^2$ is continuous and convex in $R$ and continuous and affine in $K$. Sion's minimax theorem~\cite{Sion1958} and the minimum-cost formula~\eqref{eq:nh-metric-inverse} give
\begin{equation}
 C(W)=\inf_{R\in\mathcal A(S)}\max_{K\in\mathcal K}q_K(R)
     =\max_{K\in\mathcal K}\inf_{R\in\mathcal A(S)}q_K(R)
     =\max_{K\in\mathcal K}\Phi_S(K).
 \label{eq:duals}
\end{equation}
The Gram representations of these two multiplier families correspond to the dual problems of Yamagata and Ikeura~\cite{YamagataIkeura}.

\textbf{Comparison of the four families.}
At fixed $\beta$, the covariance constraint for $X=SVS$ is $X\succeq SB_\beta S$. After zero extension to an even dimension $m\ge d$, Lemma~\ref{lem:real-covariance} gives an optimal multiplier of the form $I_m-\ii\Omega$.
Equation~\eqref{eq:fixedomega} identifies its objective value with $\Phi_T((I_m+\ii\beta\Omega)\otimes\rho)$ for the same $\Omega$. This is the fixed $\beta$-LD representation of Theorem~\ref{th:fixed-beta-duality}.
For odd $d$, it suffices to take $m=d+1$. The leading $d\times d$ principal submatrix of the optimal multiplier is then optimal for the original covariance problem. At the endpoint $\beta=1$ for a singular state we use $B_1$ as defined in~\eqref{eq:finite-quot}.
By Proposition~\ref{prop:zero-padding}, we may append zero rows to $S$ and compare all four values in a common even dimension $m\ge d$. The multiplier families satisfy
\[
 \bigl\{(I_m+\ii\beta\Omega)\otimes\rho:\Omega\in\mathfrak J_m\bigr\}
 \ \subseteq\ \{L\otimes\rho:L\in\mathcal H_m\}
 \ \subseteq\ \mathcal B_m(\rho)
 \ \subseteq\ \mathcal B_m^{\le}(\rho).
\]
Indeed, $\ii\Omega$ has eigenvalues $\pm1$, so $I_m+\ii\beta\Omega\in\mathcal H_m$. The middle inclusion follows from $U(u)^\dagger(L\otimes\rho)U(u)=(u^{\mathsf T}\Rea L\,u)\rho=\|u\|^2\rho$.

Finally, $\mathcal B_m^{\le}(\rho)$ is closed, and $K\succeq0$ and $K_{ii}\preceq\rho$ bound its elements' total trace by $m$. It is therefore compact. The normalized family is a closed subset, and the two product families are continuous images of the compact sets $\mathcal H_m$ and $\mathfrak J_m$, respectively, with $\mathfrak J_m$ closed in $O(m)$. Upper semicontinuity of $\Phi_T$ (Proposition~\ref{prop:dual-representations}) ensures that all four maxima are attained.
Maximizing $\Phi_T$ over the nested families gives the first three inequalities in~\eqref{eq:unified-bound-order}. For the last inequality, let $m\ge d$ and $T^{\mathsf T}T=W$. For every admissible $K$ and every finite measurement $M$ with $F_M>0$, Corollary~\ref{cor:dual-measurement-geometry} gives
\[
 \Phi_T(K)\le\Tr(TF_M^{-1}T^{\mathsf T})=\Tr(WF_M^{-1}).
\]
Taking the infimum over $M$ and using Corollary~\ref{cor:pointwise-risk} gives $\Phi_T(K)\le C_{\rm opt}(W)$. This holds in particular for a maximizer in the full admissible family.
\end{proof}

All four bounds are monotone under quantum channels that preserve local identifiability. Indeed, such a channel maps each coupling family into the corresponding output family. Applying Corollary~\ref{cor:dual-channel-geometry} at each $K$ and maximizing yields $C_{\rm in}(W)\le C_{\rm out}(W)$ for each bound.

\begin{cor}[Optimization over all product coupling operators]\label{cor:product-completion}
Let $W>0$, $m\ge d$, and let $T$ be the $m\times d$ matrix obtained by appending zero rows to $\sqrt W$. For any rank of $\rho$, maximizing over all admissible product coupling operators gives the Holevo bound,
\[
 \max_{\substack{L\succeq0\\\Rea L\preceq I_m}}\Phi_T(L\otimes\rho)=\CH(W).
\]
\end{cor}
\begin{proof}
Set $\widetilde L=L+(I_m-\Rea L)$. Then $\widetilde L\succeq L$ and $\Rea\widetilde L=I_m$. Corollary~\ref{cor:cost-block-order} and the conjugate representation~\eqref{eq:cost-conjugate} give
\[
 \bar g_{\widetilde L\otimes\rho}[X(B)]\le \bar g_{L\otimes\rho}[X(B)]\quad(\forall B)
 \quad\Longrightarrow\quad
 \Phi_T(L\otimes\rho)\le\Phi_T(\widetilde L\otimes\rho)\le\CH(W).
\]
The Holevo representation in Theorem~\ref{thm:unified-bounds} attains its maximum at a normalized product coupling operator.
\end{proof}

\subsection{Attainment in spin factor models}\label{sec:spin-proof}
\begin{proof}[Proof of Theorem~\ref{thm:spin-factor} and Corollary~\ref{cor:spin-dual}]
At the reference point choose an orthonormal tangent basis for the SLD metric, and let $x$ be local coordinates inducing this basis. Put $H=(I_q-rr^{\mathsf T})^{1/2}$, $P=\sqrt\rho$, and $Q=\sqrt{(I-\gamma(r))/n}$, so that $\tr Q^2=1$. Decomposing $u$ into components parallel and perpendicular to $r$, the Clifford relations give
\begin{equation}
 \Herm\bigl(P\gamma(u)Q\bigr)=\gamma(Hu)/n.
 \label{eq:spin-tangent}
\end{equation}
For the parallel component, use $PQ=\sqrt{1-\|r\|^2}\,I/n$. For the perpendicular component, $P\gamma(u)=\gamma(u)Q$ and $\Herm(\gamma(u)Q^2)=\gamma(u)/n$. The identity also holds directly at $r=0$.

The vector $v=\partial_{x^a}r$ lies in $\Ran H$. Indeed, at the boundary $\|r\|=1$ one has $\partial_{x^a}\|r\|^2=2r^{\mathsf T}v=0$, since the reference point lies in the interior of the parameter domain. With $H^+$ the Moore--Penrose inverse of $H$, put $u_a=H^+\partial_{x^a}r$ and $\gamma_a=\gamma(u_a)$. Then $Hu_a=v$, and we can choose an SLD $L_a$ satisfying $PL_a=\gamma_a Q$.
For $\|r\|<1$, $P^{-1}$ is a positive scalar multiple of $Q$, so $L_a=P^{-1}\gamma_a Q$ is self-adjoint. At $\|r\|=1$, $u_a\perp r$ allows the choice $L_a=\gamma_a$. In both cases~\eqref{eq:spin-tangent} gives $\Herm(\rho L_a)=\gamma(v)/n=\partial_{x^a}\rho$.
Consequently $u_a^{\mathsf T}u_b=\Rea\tr[(PL_a)^\dagger(PL_b)]=\delta_{ab}$, and $\gamma_a\gamma_b+\gamma_b\gamma_a=2\delta_{ab}I$.
The operator $K_{\rm SF}$ in~\eqref{eq:spin-coupling} is the block Gram matrix of the operators $\gamma_aP$. It belongs to the normalized family since $\Herm((K_{\rm SF})_{ab})=\delta_{ab}\rho$.

For any self-adjoint operator tuple satisfying $E_x(R)=T$, set $Z_R=\sum_a\gamma_a P R_a$. By~\eqref{eq:spin-tangent} and the Hilbert--Schmidt Cauchy--Schwarz inequality,
\begin{equation}
 q_{K_{\rm SF}}(R)=\|Z_R\|_{\rm HS}^2
 \ \ge\ \bigl(\Rea\tr(QZ_R)\bigr)^2
 =\Bigl(\sum_a\tr\bigl((\partial_{x^a}\rho)R_a\bigr)\Bigr)^2
 =(\Tr T)^2 .
 \label{eq:spin-cost}
\end{equation}
If $T=T^{\mathsf T}$, equality is attained by $R_a=\sum_b T_{ab}L_b$, since $E_x(R)=T$ and $Z_R=\sum_{a,b}T_{ab}\gamma_a\gamma_bQ=(\Tr T)Q$.
Return to arbitrary local coordinates $\theta$ and let $A=\partial x/\partial\theta$ at the reference point. Since $J_0^{(x)}=I_d$, one has $A^{\mathsf T}A=J_0$.
For every real symmetric $S$, the coordinate transformation law following Proposition~\ref{prop:dual-representations} gives
$\Phi^{(\theta)}_{SA}(K_{\rm SF})=\Phi^{(x)}_S(K_{\rm SF})=(\Tr S)^2$.
If $\Tr S=0$, positive semidefiniteness of the dual matrix in~\eqref{eq:nh-metric-inverse} puts $\vrow{SA}$ in its kernel. For $d\ge2$ there exists a nonzero such $S$, and $SA\ne0$ since $A$ is invertible. This proves the corollary.

Given $W>0$, put $W_x=A^{-\mathsf T}WA^{-1}$ and apply the corollary with $S=\sqrt{W_x}$. Then $T=\sqrt{W_x}\,A$ satisfies $T^{\mathsf T}T=W$ and $\Phi_T^{(\theta)}(K_{\rm SF})=(\Tr\sqrt{W_x})^2$. Since $A J_0^{-1/2}$ is orthogonal, $W_x$ is orthogonally similar to $J_0^{-1/2}WJ_0^{-1/2}$. The resulting value is the single-copy optimum attained by a randomized SLD measurement~\cite{YamagataSpin}.
Choose an orthogonal matrix $O$ such that $OT=\sqrt W$. Rotating the row basis by $O$ gives, by~\eqref{eq:response-direct-sum}, a normalized coupling operator with the same value at the standard response $\sqrt W$. Now~\eqref{eq:three-metric-bounds} and~\eqref{eq:unified-bound-order} give~\eqref{eq:spin-attainment}.
\end{proof}

\section{Information matrices for product coupling operators}\label{sec:lifted-spectrum}
For $K=(I_m+\ii A)\otimes\rho$, diagonalizing $\ii A$ on the row space splits the extended logarithmic derivative equation into a separate equation for each eigenvalue $t$. Each component gives the ordinary $t$-LD information matrix $J_t$. Combining these matrices with the corresponding spectral projections on the row space gives the extended information matrix in~\eqref{eq:opening-beta-fisher}.
For fixed $\beta$, two real rows represent the conjugate pair $J_\beta,J_{-\beta}$. When $\rho$ is singular and the spectrum meets $t=\pm1$, Section~\ref{sec:finite-spectrum} obtains the dual matrix directly from the minimum cost.

\subsection{Information and minimum cost for one spectral component}
For the eigenvalue $t$, the map in~\eqref{eq:finite-quot} is $\Kop_t(Y)=\tfrac{1+t}{2}\rho Y+\tfrac{1-t}{2}Y\rho$. In an eigenbasis of $\rho$ it multiplies the matrix unit $|k\rangle\langle\ell|$ by $\lambda_{k\ell}(t)=\bigl[(1+t)p_k+(1-t)p_\ell\bigr]/2$.
Define $D:\C^d\to\mathcal L(\mathcal H)$ by $Dz=\sum_j z_jD_j$. Its Hilbert--Schmidt adjoint is $(D^\dagger Y)_j=\tr(D_jY)$.
This is the complex-linear extension of a single row of the response map $E$ of Section~\ref{sec:gram-dual-forms}. For a self-adjoint operator tuple $R$, one has $E(R)_{aj}=(D^\dagger R_a)_j$. Thus the response constraint on a complex operator $Y$ with prescribed response $y\in\C^d$ is $D^\dagger Y=y$.
Suppose first that $\rho>0$. Then $\Kop_t>0$ for every $-1\le t\le1$. For $W>0$ and $S=\sqrt W$, set
\begin{equation}
 J_t=D^\dagger\Kop_t^{-1}D,\qquad
 (J_t)_{jk}=\tr[D_j\Kop_t^{-1}(D_k)],\qquad Q_t=S J_t^{-1} S .
 \label{eq:lddef}
\end{equation}
Real linear independence of the self-adjoint matrices $D_j$ implies that $D$ is injective over $\C$, so $J_t$ is positive definite. Moreover, $\Kop_{-t}(Y^\dagger)=\Kop_t(Y)^\dagger$ gives $J_{-t}=\overline{J_t}=J_t^{\mathsf T}$. With the convention $D_j=\rho L_j^{(\mathrm R)}$, the ordinary $\beta$-LD bounds take the form~\cite{Yamagata2021}
\begin{equation}
 C^{(\beta)}(W)=\Tr\Rea Q_\beta+\normt{\Ima Q_\beta},\qquad
 \CS=C^{(0)},\quad \CR=C^{(1)},\quad
 \CM(W)=\max_{0\le\beta\le1} C^{(\beta)}(W).
 \label{eq:cB}
\end{equation}

\begin{lem}[Minimum norm at prescribed response]\label{lem:norm}
Let $\rho>0$ and $-1\le t\le1$, and put $q_t(Y)=\tr[Y^\dagger\Kop_t(Y)]$ for a complex operator $Y$. For each $y\in\C^d$ the cost has a unique minimizer subject to $D^\dagger Y=y$, given by
\begin{equation}
 Y_t(y)=\Kop_t^{-1}D J_t^{-1}y,\qquad
 \min_{D^\dagger Y=y}q_t(Y)=q_t\bigl(Y_t(y)\bigr)=y^\dagger J_t^{-1}y .
 \label{eq:minnorm}
\end{equation}
\end{lem}
\begin{proof}
Equation~\eqref{eq:lddef} gives $D^\dagger Y_t(y)=y$. Write any other feasible point as $Y=Y_t(y)+Z$. Then $D^\dagger Z=0$ and $\langle\Kop_t(Y_t(y)),Z\rangle_{\rm HS}=(J_t^{-1}y)^\dagger D^\dagger Z=0$. Hence
\[
 q_t(Y)=q_t\bigl(Y_t(y)\bigr)+q_t(Z)=y^\dagger J_t^{-1}y+q_t(Z).
\]
Since $\Kop_t>0$, equality $q_t(Y)=y^\dagger J_t^{-1}y$ holds precisely when $Z=0$.
\end{proof}

\subsection{Spectral decomposition on the row space}
Let $K=L\otimes\rho$, where $L=I_m+\ii A\in\mathcal H_m$ and $A^{\mathsf T}=-A$. Write $\ii A=\sum_t t\Pi_t$. Since $L,\overline L\succeq0$, one has $|t|\le1$, and complex conjugation gives $\overline{\Pi_t}=\Pi_{-t}$.
Expanding $\Herm(KZ)_a$ on self-adjoint tuples and extending by complex linearity gives, for a complex operator tuple $Z$,
\begin{equation}
 (\Gamma_K^{\mathbb C}Z)_a
 =\tfrac12\sum_b\bigl[L_{ab}\rho Z_b+\overline{L_{ab}}\,Z_b\rho\bigr],
 \qquad
 \Gamma_K^{\mathbb C}=\sum_t\Pi_t\otimes\Kop_t.
 \label{eq:product-gamma-spectrum}
\end{equation}
Indeed, $L$ and $\overline L$ act on $\Ran\Pi_t$ by $1+t$ and $1-t$, respectively, giving $\Kop_t$ on the operator component.

\begin{prop}[Extended quantum Fisher information for product coupling operators]\label{prop:joint-fisher}
Suppose $\rho>0$ or $\operatorname{spec}(\ii A)\subset(-1,1)$. Then~\LDcond{K} holds. With $J_t=D^\dagger\Kop_t^+D$, the extended information matrix decomposes as
\begin{equation}
 \widehat F_{L\otimes\rho}
 =(I_m\otimes D)^\dagger(\Gamma_K^{\mathbb C})^+(I_m\otimes D)
 =\sum_t\Pi_t\otimes J_t=:\mathbb J_L .
 \label{eq:joint-fisher-spectrum}
\end{equation}
The minimum cost for the tuple of tangent vectors $X(B)$ and the bound on measurement information are given, respectively, by
\begin{equation}
 \min_{P,C:\,\eqref{eq:gram},\ K=L\otimes\rho}\tr P
 =g_{L\otimes\rho}\bigl(X(B),X(B)\bigr)
 =\vrow{B}^{\mathsf T}\mathbb J_L\,\vrow{B},
 \label{eq:joint-mincost}
\end{equation}
\begin{equation}
 I_m\otimes F_M\preceq\mathbb J_L
 \quad\Longleftrightarrow\quad
 F_M\preceq J_t\quad\bigl(t\in\operatorname{spec}(\ii A)\bigr).
 \label{eq:joint-equivalence}
\end{equation}
\end{prop}
\begin{proof}
If $\rho>0$, each $\Kop_t$ is invertible. If $\rho$ is singular and $|t|<1$, the multiplier $\lambda_{k\ell}(t)$ vanishes only when $p_k=p_\ell=0$.
With $P_0$ the projection onto $\ker\rho$, equation~\eqref{eq:tangent-kernel-compression} gives $P_0D_jP_0=0$, so every $D_j$ lies in $\Ran\Kop_t$. In either case~\eqref{eq:product-gamma-spectrum} implies $X(B)=(I_m\otimes D)\vrow{B}\in\Ran\Gamma_K^{\mathbb C}$. Since $\Gamma_K^{\mathbb C}$ commutes with componentwise adjunction, the self-adjoint part of a solution also solves the equation for $X(B)$. This proves~\LDcond{K}.

The pseudoinverse of the direct sum is $(\Gamma_K^{\mathbb C})^+=\sum_t\Pi_t\otimes\Kop_t^+$. Substitution into the definition~\eqref{eq:nh-metric-def} gives~\eqref{eq:joint-fisher-spectrum}.
Adjunction interchanges $t$ and $-t$, so $J_{-t}=\overline{J_t}$ also holds for the pseudoinverses. Together with $\Pi_{-t}=\overline{\Pi_t}$ this shows that $\mathbb J_L$ is real symmetric.
The Gram representation in Proposition~\ref{thm:nh-cost} gives~\eqref{eq:joint-mincost}. Finally, $\mathbb J_L-I_m\otimes F_M=\sum_t\Pi_t\otimes(J_t-F_M)$, and positivity of the direct sum is equivalent to positivity of each block. This gives~\eqref{eq:joint-equivalence}. In particular, if $F_M>0$, inversion on each component gives $F_M^{-1}\succeq J_t^{-1}$.
\end{proof}

\subsection{Two-row representation at fixed \texorpdfstring{$\beta$}{beta} and a bound on measurement information}
For $0\le\beta\le1$, consider the fixed $\beta$-LD family $K_\Omega=L\otimes\rho$ with
\begin{equation}
 L=I_m+\ii\beta\Omega,\qquad
 \Pi_\pm^\Omega=\tfrac12(I_m\pm\ii\Omega)
 \quad(\Omega\in\mathfrak J_m).
 \label{eq:opening-omega-projectors}
\end{equation}
Here $\Pi_\pm^\Omega$ are the spectral projections of $\ii\Omega$ for the eigenvalues $\pm1$. Under the hypotheses of Proposition~\ref{prop:joint-fisher}, substituting these projections into $\mathbb J_L=\Pi_+^\Omega\otimes J_\beta+\Pi_-^\Omega\otimes\overline{J_\beta}$ gives the second identity in~\eqref{eq:opening-beta-fisher}.

\begin{remark}[Recovering the ordinary $\beta$-LD Fisher information matrix]
Write $R_\beta=\Rea J_\beta$ and $C_\beta=\Ima J_\beta$. The $(a,b)$ block of $\widehat F_{K_\Omega}$ is
\begin{equation}
 \widehat F_{ab}=\delta_{ab}R_\beta-\Omega_{ab}C_\beta\qquad(1\le a,b\le m).
 \label{eq:beta-fisher-components}
\end{equation}
In particular, for $\Omega_2=\left(\begin{smallmatrix}0&1\\-1&0\end{smallmatrix}\right)$,
\[
 \widehat F_{K_{\Omega_2}}=\begin{pmatrix}R_\beta&-C_\beta\\ C_\beta&R_\beta\end{pmatrix},
 \qquad
 \binom{x}{y}^{\mathsf T}\widehat F_{K_{\Omega_2}}\binom{x}{y}
 =(x+\ii y)^\dagger J_\beta(x+\ii y)\qquad(x,y\in\R^d).
\]
Indeed, combining the two extended logarithmic derivatives as $Y=R_1+\ii R_2$ gives the single equation $\Kop_\beta(Y)=D(x+\ii y)$. The diagonal block gives the real part of $J_\beta$, and the lower left block gives its imaginary part. Thus two rows suffice to represent the entire matrix in any parameter dimension $d$. Its imaginary part enters the quadratic form through the cross term $-2x^{\mathsf T}C_\beta y$, which vanishes at $\beta=0$.
For fixed $\Omega$ the information matrix is independent of $W$. To compare weighted risks in~\eqref{eq:three-metric-bounds}, choose an even $m\ge d$ and $T$ with $T^{\mathsf T}T=W$, and vary $\Omega$ with $T$ fixed.
\end{remark}

\begin{cor}[Fisher information of a measurement at fixed $\beta$]
For a real symmetric weight $H\succeq0$, choose an even $m\ge d$ and form $B\in\R^{m\times d}$ by appending zero rows to $\sqrt H$. If $\rho>0$ and $0\le\beta\le1$, or if $\rho$ is singular and $0\le\beta<1$, then
\begin{equation}
 \sup_M\Tr(HF_M)
 \ \le\ \min_{\Omega\in\mathfrak J_m}g_{K_\Omega}\bigl(X(B),X(B)\bigr)
 =\Tr(H\Rea J_\beta)-\bigl\|\sqrt H\,(\Ima J_\beta)\sqrt H\bigr\|_1 .
 \label{eq:beta-fisher-upper}
\end{equation}
\end{cor}
\begin{proof}
Since $B^{\mathsf T}B=H$, the measurement bound~\eqref{eq:ng-matrix} applies for every $\Omega$. Set $C_B=B(\Ima J_\beta)B^{\mathsf T}$. By~\eqref{eq:beta-fisher-components},
\[
 g_{K_\Omega}\bigl(X(B),X(B)\bigr)=\Tr(H\Rea J_\beta)+\Tr(\Omega C_B).
\]
Here $\Tr(\Omega C_B)=-\sum_{ab}\Omega_{ab}(C_B)_{ab}$. By~\eqref{eq:skew-extrema}, $\min_\Omega\Tr(\Omega C_B)=-\normt{C_B}$. Since $C_B=(\sqrt H\,(\Ima J_\beta)\sqrt H)\oplus0_{m-d}$, this gives~\eqref{eq:beta-fisher-upper}. The minimum in~\eqref{eq:skew-extrema} thus controls measurement information from above, while its maximum gives the lower bound~\eqref{eq:finite-beta-cost} on weighted risk in the next section.
\end{proof}

\section{Spectral decomposition of the minimum cost and the fixed \texorpdfstring{$\beta$}{beta}-LD bound}\label{sec:finite-spectrum}
Section~\ref{sec:lifted-spectrum} expresses the information matrix of a product coupling operator $K=(I_m+\ii A)\otimes\rho$ in terms of the information matrices $J_t$ at the eigenvalues $t$ of $\ii A$. At a singular state, a prescribed response can have zero cost at $t=\pm1$. We therefore work with the minimum cost matrix $B_t$ on each spectral subspace. This gives both the dual matrix of a product coupling operator and the fixed $\beta$-LD bound. Throughout this section, $W>0$ and $S=\sqrt W$.

\subsection{Minimum cost of a single response and directions of zero cost}
The cost $q_t(Y)=\tr[Y^\dagger\Kop_t(Y)]$ vanishes precisely on $\ker\Kop_t$. Thus the responses attainable at zero cost form the subspace $U_t=D^\dagger(\ker\Kop_t)$. If $P$ denotes the orthogonal projection onto $U_t^\perp$, only $Py$ contributes to the minimum cost of the response $y$.

\begin{lem}[Minimum response cost at a singular state]\label{lem:ld-response-cost}
Let $-1\le t\le1$ and $J_t=D^\dagger\Kop_t^+D$. Under the constraint $D^\dagger Y=y$, the minimum in~\eqref{eq:finite-quot} is attained. Its matrix is
\begin{equation}
 B_t=P M_t^{-1}P,\qquad M_t=\left.PJ_tP\right|_{U_t^\perp}
 \label{eq:finite-quot-matrix}
\end{equation}
where the inverse is taken on $U_t^\perp$, with $B_t=0$ if $U_t^\perp=\{0\}$. Moreover, $B_t\succeq0$, $\ker B_t=U_t$, and $B_{-t}=\overline{B_t}$. If $\rho>0$ or $|t|<1$, then
\begin{equation}
 B_t=J_t^{-1},\qquad (J_t)_{jk}=\tr[D_j\Kop_t^+(D_k)] .
 \label{eq:response-inverse-ld}
\end{equation}
\end{lem}
\begin{proof}
A vector $u$ belongs to $U_t^\perp$ precisely when $Du\perp\ker\Kop_t$, or equivalently $Du\in\Ran\Kop_t$. Since $D$ is injective,
\[
 u^\dagger M_tu=\bigl\|(\Kop_t^+)^{1/2}Du\bigr\|_{\mathrm{HS}}^2>0
 \qquad(0\ne u\in U_t^\perp).
\]
Set $u=M_t^{-1}Py$ and $Y_1=\Kop_t^+(Du)$. Then $\Kop_t(Y_1)=Du$ and $PD^\dagger Y_1=Py$. The residual response $y-D^\dagger Y_1$ belongs to $U_t$, so choose $Y_0\in\ker\Kop_t$ realizing it. Thus $Y_*=Y_1+Y_0$ satisfies both $D^\dagger Y_*=y$ and $\Kop_t(Y_*)=Du$. Any other solution has the form $Y_*+Z$ with $D^\dagger Z=0$, whence $\langle Du,Z\rangle_{\mathrm{HS}}=0$. It follows that
\[
 q_t(Y_*+Z)=(Py)^\dagger M_t^{-1}Py+q_t(Z).
\]
In particular, $q_t(Y_*+Z)=q_t(Y_*)$ precisely when $Z\in\ker\Kop_t$. This proves~\eqref{eq:finite-quot-matrix} and $\ker B_t=U_t$.

Taking adjoints sends the response $y$ to $\bar y$ and gives $q_{-t}(Y^\dagger)=q_t(Y)$, hence $B_{-t}=\overline{B_t}$. If $\rho>0$, then $\ker\Kop_t=\{0\}$. If $|t|<1$, let $P_0$ project onto $\ker\rho$. Then $\ker\Kop_t=\{Y:Y=P_0YP_0\}$ and $P_0D_jP_0=0$ by~\eqref{eq:tangent-kernel-compression}. In either case $U_t=\{0\}$, so~\eqref{eq:finite-quot-matrix} reduces to~\eqref{eq:response-inverse-ld}.
\end{proof}

\begin{remark}[Endpoint cost for a pure state]
For $|\psi_\theta\rangle=\cos(\theta/2)|0\rangle+\sin(\theta/2)|1\rangle$, at $\theta=0$ we have $\rho=|0\rangle\langle0|$ and $D_1=\sigma_x/2$. The response constraint reads $Y_{01}+Y_{10}=2y$. Setting the diagonal entries to zero and substituting $Y_{10}=2y-Y_{01}$ gives the cost
\[
 \tfrac{1+t}{2}|Y_{01}|^2+\tfrac{1-t}{2}|Y_{10}|^2
 =|Y_{01}-(1-t)y|^2+(1-t^2)|y|^2
\]
and hence $B_t=1-t^2$. At $t=1$, the single entry $Y_{10}=2y$ realizes every response at zero cost, so $U_1=\C$ and $B_1=0$. Here $J_1=\tr[D_1\Kop_1^+(D_1)]=1/4$, whose reciprocal is $4$, while the minimum cost matrix is $B_1=0$.
\end{remark}

\begin{remark}[Two real response rows and the endpoint limit]
A pair of self-adjoint operators $(R_1,R_2)$ is equivalent to a complex operator $Y=R_1+\ii R_2$. Write $y=x+\ii z$ with $x,z\in\R^d$ and set $T_y=\binom{x^{\mathsf T}}{z^{\mathsf T}}$. Then $D^\dagger Y=y$ is equivalent to $E(R)=T_y$. For $\Omega_2=\left(\begin{smallmatrix}0&1\\-1&0\end{smallmatrix}\right)$ and $K_t=(I_2+\ii t\Omega_2)\otimes\rho$, the costs satisfy
\begin{equation}
 q_{K_t}(R)=\tr[\rho(R_1^2+R_2^2)]-\ii t\,\tr(\rho[R_1,R_2])
            =q_t(Y).
 \label{eq:two-row-cost-identity}
\end{equation}
Minimizing both sides under this common constraint and writing the quadratic form on the right in the real coordinates $(x,z)$ gives
\begin{equation}
 \Phi_{T_y}(K_t)=y^\dagger B_t y,\qquad
 \widehat F_{K_t}^{\vee}=\begin{pmatrix}\Rea B_t&-\Ima B_t\\ \Ima B_t&\Rea B_t\end{pmatrix}.
 \label{eq:two-row-response-cost}
\end{equation}
Since $q_{rt}=r q_t+(1-r)q_0$ and the constraint $D^\dagger Y=y$ is independent of $r$, Lemma~\ref{lem:cost-segment-limit} gives $y^\dagger B_{rt}y\to y^\dagger B_ty$ for every complex response $y$. Polarization yields
\begin{equation}
 \lim_{r\uparrow1}B_{rt}=B_t\qquad(-1\le t\le1).
 \label{eq:finite-endpoint-limit}
\end{equation}

\end{remark}

\subsection{The dual matrix of a product coupling operator}
\begin{theorem}[Spectral decomposition of the dual matrix and response cost]\label{prop:spectrum-dual-norm}
Let $K=(I_m+\ii A)\otimes\rho$, where $A^{\mathsf T}=-A$ and $I_m+\ii A\succeq0$, and write $\ii A=\sum_t t\Pi_t$. For a state of any rank and a real response $T\in\R^{m\times d}$, the matrices $B_t$ of~\eqref{eq:finite-quot} give
\begin{subequations}\label{eq:finite-spectral-value}
\begin{align}
 \widehat F_K^{\vee}&=\sum_t\Pi_t\otimes B_t,\label{eq:spectral-dual-matrix}\\
 \Phi_T(K)&=\sum_t\Tr\!\left[(T^{\mathsf T}\Pi_{-t}T)\,B_t\right].\label{eq:spectral-response-value}
\end{align}
\end{subequations}
The right-hand side of~\eqref{eq:spectral-dual-matrix} is real symmetric. The weights $T^{\mathsf T}\Pi_{-t}T$ in~\eqref{eq:spectral-response-value} are positive semidefinite and sum to $T^{\mathsf T}T$. Under~\LDcond{K}, each $B_t$ is positive definite and $\widehat F_K=\sum_t\Pi_t\otimes B_t^{-1}$. If $\rho>0$ or $\operatorname{spec}(\ii A)\subset(-1,1)$, then $B_t^{-1}=J_t$.
\end{theorem}
\begin{proof}
For $0<r<1$, set $K_r=(I_m+\ii rA)\otimes\rho=rK+(1-r)(I_m\otimes\rho)$. The spectral projections of $\ii rA$ are still $\Pi_t$, and all its eigenvalues $rt$ lie in $(-1,1)$. Proposition~\ref{prop:joint-fisher} and~\eqref{eq:response-inverse-ld} therefore give
\[
 \widehat F_{K_r}^{\vee}=\widehat F_{K_r}^{-1}
 =\sum_t\Pi_t\otimes J_{rt}^{-1}
 =\sum_t\Pi_t\otimes B_{rt}.
\]
As $r\uparrow1$, the left-hand side converges to $\widehat F_K^{\vee}$ by~\eqref{eq:nh-dual-radial}, and each term on the right converges to $\Pi_t\otimes B_t$ by~\eqref{eq:finite-endpoint-limit}. This proves~\eqref{eq:spectral-dual-matrix}. The sum is Hermitian and is invariant under conjugation because $\overline{\Pi_t}=\Pi_{-t}$ and $\overline{B_t}=B_{-t}$. Hence it is real symmetric.

Evaluate the quadratic form at $\tau=\vrow T$. By our row-stacking convention and $\Pi_t^{\mathsf T}=\Pi_{-t}$,
\[
 \tau^{\mathsf T}(\Pi_t\otimes B_t)\tau
 =\Tr(\Pi_t^{\mathsf T}TB_tT^{\mathsf T})
 =\Tr[(T^{\mathsf T}\Pi_{-t}T)B_t].
\]
Summation over $t$ gives~\eqref{eq:spectral-response-value}. Each weight is positive semidefinite, and their sum follows from $\sum_t\Pi_{-t}=I_m$. Under~\LDcond{K}, Proposition~\ref{prop:dual-representations} gives $\widehat F_K^{\vee}=\widehat F_K^{-1}>0$. Hence each $B_t$ is positive definite and the matrix can be inverted on each spectral subspace.
\end{proof}

\begin{cor}[A common minimizer in $\mathcal D$-invariant models]\label{cor:d-invariant-affinity}
Suppose $\rho>0$ and the real span $\mathcal T$ of the SLDs $L_j=\Kop_0^{-1}(D_j)$ is invariant under the commutation operator $\mathcal D X=(2\ii)^{-1}\Kop_0^{-1}([\rho,X])$. For each response $T\in\R^{m\times d}$, the tuple $Y$ with entries $Y_a=\sum_j(TJ_0^{-1})_{aj}L_j$ minimizes the cost defining $\Phi_T(K)$ simultaneously for all normalized product coupling operators $K=L\otimes\rho$ with $L\in\mathcal H_m$. Consequently, for any two members $K_0,K_1$ of this family and $0\le s\le1$, the concavity inequality of Proposition~\ref{prop:dual-representations} becomes an equality,
\begin{equation}
 \widehat F_{(1-s)K_0+sK_1}^{\vee}=(1-s)\widehat F_{K_0}^{\vee}+s\widehat F_{K_1}^{\vee}.
 \label{eq:d-invariant-dual-affinity}
\end{equation}
In particular, for $W>0$ and $0\le\beta\le1$, we have $C^{(\beta)}(W)=(1-\beta)\CS(W)+\beta\CR(W)$ and $\CH(W)=\CM(W)=\CR(W)$.
\end{cor}
\begin{proof}
We have $E(Y)=TJ_0^{-1}J_0=T$. Since $\mathcal D\mathcal T\subseteq\mathcal T$, it follows that $\rho Y_a=\Kop_0(Y_a+\ii\mathcal D Y_a)\in\operatorname{span}_{\C}\{D_j\}$. Thus $(\Gamma_KY)_a=\Herm\bigl(\sum_b L_{ab}\rho Y_b\bigr)\in\operatorname{span}_{\R}\{D_j\}$, so $\Gamma_KY\in\Ran E^*$. The optimality condition~\eqref{eq:response-optimality} now gives the claim about $Y$. Writing $Z_{ab}=\tr(\rho Y_aY_b)$, we see that $\Phi_T(L\otimes\rho)=q_{L\otimes\rho}(Y)=\Tr(LZ)$ is linear in $L$. The corresponding quadratic forms agree for every $T$, so~\eqref{eq:nh-metric-inverse} gives~\eqref{eq:d-invariant-dual-affinity}.

Choose an even $m\ge d$ and append zero rows to $\sqrt W$ to obtain $T$. By Theorem~\ref{thm:unified-bounds} and~\eqref{eq:skew-extrema}, the maximum over $L=I_m+\ii\beta\Omega$ is $C^{(\beta)}(W)=\Tr Z+\beta\normt{\Ima Z}$. At $\beta=0,1$ the values are $\CS(W)$ and $\CR(W)$, respectively. By~\eqref{eq:real-covariance-dual}, the maximum over all of $\mathcal H_m$ is also $\Tr Z+\normt{\Ima Z}$.
\end{proof}

To isolate the contribution from each rotation plane, we record the effects of orthogonal changes of row coordinates and of direct sums. For $O\in O(m)$ and $K^O=(O\otimes I)K(O^{\mathsf T}\otimes I)$, the map $R\mapsto OR$ sends the response $T$ to $OT$ and preserves the cost. In a direct sum the two responses can be prescribed independently. Thus~\eqref{eq:nh-metric-inverse} gives
\begin{equation}
 \Phi_{OT}(K^O)=\Phi_T(K),\qquad
 \Phi_{\binom{T_1}{T_2}}(K_1\oplus K_2)=\Phi_{T_1}(K_1)+\Phi_{T_2}(K_2).
 \label{eq:response-direct-sum}
\end{equation}
On a single rotation plane with $A=t\Omega_2$, $0<t\le1$, set $\Pi_\pm=(I_2\pm\ii\Omega_2)/2$. Then~\eqref{eq:spectral-dual-matrix} becomes
\begin{equation}
 \widehat F_{K_t}^{\vee}=\Pi_+\otimes B_t+\Pi_-\otimes B_{-t}
 =I_2\otimes\Rea B_t-\Omega_2\otimes\Ima B_t
 \label{eq:rotation-plane-dual}
\end{equation}
in agreement with the two-row real representation~\eqref{eq:two-row-response-cost}.

\subsection{Duality between the fixed \texorpdfstring{$\beta$}{beta}-LD bound and covariance minimization}
For $A=0$, equation~\eqref{eq:spectral-response-value} gives $\Phi_T(I_m\otimes\rho)=\Tr(TB_0T^{\mathsf T})$. Choosing $T=S$ yields the SLD bound $\CS(W)=\Tr(SB_0S)$ in both even and odd dimensions. For fixed $\beta>0$, the eigenvalues of $\ii\beta\Omega$ are $\pm\beta$. Combining their contributions in~\eqref{eq:spectral-response-value} turns the maximization over $\Omega$ into a minimization over real covariance matrices.

\begin{theorem}[Dual representation of the fixed $\beta$-LD bound]\label{th:fixed-beta-duality}\label{th:even}\label{prop:ld-bound-endpoint}
Let $0\le\beta\le1$ and $\rho\succeq0$, and let $B_\beta$ be the minimum cost matrix in~\eqref{eq:finite-quot}. For every even $m$, every $T\in\R^{m\times d}$, and every $\Omega\in\mathfrak J_m$, we have
\begin{equation}
 \Phi_T\bigl((I_m+\ii\beta\Omega)\otimes\rho\bigr)
 =\Tr\!\left[(I_m-\ii\Omega)T B_\beta T^{\mathsf T}\right].
 \label{eq:fixedomega}
\end{equation}
Suppose further that $W>0$, $S=\sqrt W$, and $m\ge d$. Let $T$ be obtained by appending zero rows to $S$. With $Q_\beta=SB_\beta S$, we have
\begin{equation}
 \begin{aligned}
 C^{(\beta)}(W)
 &=\min_{\substack{V=V^{\mathsf T}\in\R^{d\times d}\\ V\succeq B_\beta}}\Tr(WV)
   =\max_{Y\in\mathcal H_d}\Tr(YQ_\beta)\\
 &=\max_{\Omega\in\mathfrak J_m}\Phi_T\bigl((I_m+\ii\beta\Omega)\otimes\rho\bigr)
   =\Tr\Rea Q_\beta+\normt{\Ima Q_\beta}.
 \end{aligned}
 \label{eq:finite-beta-cost}
\end{equation}
If $\rho>0$ or $\beta<1$, then $B_\beta=J_\beta^{-1}$. At a singular state the endpoint value $C^{(1)}(W)=\lim_{\beta\uparrow1}C^{(\beta)}(W)$ also exists and is given by~\eqref{eq:finite-beta-cost} with $B_1$.
\end{theorem}
\begin{proof}
Set $\Pi_\pm^\Omega=(I_m\pm\ii\Omega)/2$ and $M=TB_\beta T^{\mathsf T}$. For $\beta>0$ the two terms in~\eqref{eq:spectral-response-value} are complex conjugates. Each is real, being the trace of a product of Hermitian matrices. Thus
\[
 \Tr(\Pi_-^\Omega M)+\Tr(\Pi_+^\Omega\overline M)
 =2\Tr(\Pi_-^\Omega M)=\Tr[(I_m-\ii\Omega)M].
\]
For $\beta=0$, $M$ is real symmetric and $\Omega$ is real skew-symmetric. Hence $\Tr(\Omega M)=0$, so~\eqref{eq:fixedomega} also holds in this case.

Setting $X=SVS$ gives $V\succeq B_\beta\iff X\succeq Q_\beta$ and $\Tr(WV)=\Tr X$. By Lemma~\ref{lem:real-covariance} applied to $Q_\beta$, both the minimum trace over feasible real symmetric $X$ and $\max_{Y\in\mathcal H_d}\Tr(YQ_\beta)$ equal $\Tr\Rea Q_\beta+\normt{\Ima Q_\beta}$. Applying the same lemma to $M=Q_\beta\oplus0_{m-d}$ identifies this value with the maximum of $\Tr[(I_m-\ii\Omega)M]$ over $\Omega\in\mathfrak J_m$. Equation~\eqref{eq:fixedomega} now gives~\eqref{eq:finite-beta-cost}.

For $\rho>0$, the identity $B_\beta=J_\beta^{-1}$ recovers~\eqref{eq:cB}. For singular $\rho$ and $\beta<1$, Lemma~\ref{lem:ld-response-cost} gives the same identity with $J_\beta=D^\dagger\Kop_\beta^+D$. As $\beta\uparrow1$, equation~\eqref{eq:finite-endpoint-limit} gives $Q_\beta\to Q_1$. The endpoint claim follows by continuity of the trace and the trace norm.
\end{proof}

\begin{cor}[Regularization by faithful states]
Let $n=\dim\mathcal H$ and $\rho_{\theta,\varepsilon}=(1-\varepsilon)\rho_\theta+\varepsilon I/n$. For each fixed $0\le\beta\le1$, the $\beta$-LD bound of the regularized model converges to~\eqref{eq:finite-beta-cost} as $\varepsilon\downarrow0$.
\end{cor}
\begin{proof}
Keep $\beta$ fixed and vary the state. The tangent vectors become $(1-\varepsilon)D_j$, so the regularized response map is $(1-\varepsilon)D^\dagger$. Writing the estimator as $Y/(1-\varepsilon)$ restores the constraint $D^\dagger Y=y$. Since the cost at $I/n$ is $\|Y\|_{\mathrm{HS}}^2/n$, the regularized minimum cost is
\[
 y^\dagger B_{\beta,\varepsilon}y
 =\frac{1}{(1-\varepsilon)^2}\min_{D^\dagger Y=y}
 \left\{(1-\varepsilon)q_\beta(Y)+\frac{\varepsilon}{n}\|Y\|_{\mathrm{HS}}^2\right\}.
\]
The right-hand side converges to $y^\dagger B_\beta y$ by Lemma~\ref{lem:cost-segment-limit}. This holds for every $y$, so polarization gives $B_{\beta,\varepsilon}\to B_\beta$. Convergence of the bounds follows from~\eqref{eq:finite-beta-cost}.
\end{proof}

\subsection{Invariance under adjoining zero responses}\label{app:zero-padding}
\begin{prop}[Extension by zero responses]\label{prop:zero-padding}
Let $m\ge d$ and let $T$ be obtained by appending $m-d$ zero rows to $S$. The three maxima giving $\CBCRmax(W)$, $\CNH(W)$, and $\CH(W)$ in~\eqref{eq:three-metric-bounds} are independent of $m$. The maximum giving the fixed $\beta$-LD bound is independent of $m$ among even $m\ge d$. In particular, for odd $d$ the smallest choice $m=d+1$ gives
\begin{equation}
 C^{(\beta)}(W)=\max_{\Omega\in\mathfrak J_{d+1}}
 \Phi_T\bigl((\one+\ii\beta\Omega)\otimes\rho\bigr).
 \label{eq:odd}
\end{equation}
\end{prop}
\begin{proof}
Consider any of the first three families and suppose $m>d$. Compress an admissible $m$-row coupling operator $K$ to its first $d$ rows and columns, obtaining $K'$. The compression of $K'$ in a real direction $u\in\R^d$ equals that of $K$ in direction $(u,0)$, and compression preserves the product form. Thus $K'$ belongs to the corresponding $d$-row family. If $E(R')=S$, then $\binom{R'}0$ has response $T$ and cost $q_{K'}(R')$, so $\Phi_T(K)\le\Phi_S(K')$.

Conversely, any admissible $d$-row operator $K'$ extends to $K=K'\oplus(I_{m-d}\otimes\rho)$. Compression in direction $(u,v)$ adds $\|v\|^2\rho$ to the compression of $K'$ in direction $u$, preserving admissibility and normalization. For a product coupling operator, we take $L'\oplus I_{m-d}$ as its first factor. The additional zero response has minimum cost zero, so the direct sum identity~\eqref{eq:response-direct-sum} gives $\Phi_T(K)=\Phi_S(K')$. The two comparisons give equality of the maxima.

For the fixed $\beta$-LD family, a principal submatrix of $\Omega$ need not square to $-I$. Instead, equation~\eqref{eq:finite-beta-cost} identifies the maximum for every even $m\ge d$ with the same $d$-dimensional covariance minimization.
\end{proof}
Adjoining zero response rows leaves the number $d$ of tangent directions unchanged. In the minimization for a fixed $\Omega$, the additional $R_a$ vary subject to $D^\dagger R_a=0$.

\section{Spectral points and pairs of estimation directions determining the Holevo bound}\label{sec:holevo-finite}
Fix $W>0$ and $S=\sqrt W$. Write a coupling operator attaining the Holevo bound as $K_*=(I_d+\ii A_*)\otimes\rho$. The eigenvalues of $\ii A_*$ select a finite set of covariance constraints that together determine $\CH(W)$. Resolving the components of $S\theta$ along the rotation planes of $A_*$ gives pairs of estimation directions. For each pair, the absolute value of the corresponding rotation coefficient is an optimal $\beta$. We use the minimum response cost~\eqref{eq:finite-quot} to define $B_t$ throughout, including at $t=\pm1$ for singular states.

\subsection{A finite set of covariance constraints from the optimal spectrum}\label{sec:finite-proof}
Let $V$ be a real symmetric candidate covariance matrix for the original parameter $\theta$. For $K=(I_d+\ii A)\otimes\rho$ with $\ii A=\sum_t t\Pi_t$, equation~\eqref{eq:spectral-dual-matrix} gives $I_d\otimes V-\widehat F_K^\vee=\sum_t\Pi_t\otimes(V-B_t)$. Testing positivity on the mutually orthogonal spectral subspaces gives
\begin{equation}
 I_d\otimes V\succeq\widehat F_K^\vee
 \quad\Longleftrightarrow\quad
 V\succeq B_t\quad(t\in\operatorname{spec}(\ii A)).
 \label{eq:product-covariance-order}
\end{equation}
For each nonempty finite $\mathcal S\subset[-1,1]$, the minimum $c_{\mathcal S}(W)$ is attained. Indeed, $\lambda I_d$ is feasible for sufficiently large $\lambda$, and the feasible sublevel sets are compact because $V\succeq B_t\succeq0$ and $\Tr(WV)\ge\lambda_{\min}(W)\Tr V$.

\begin{proof}[Proof of Theorem~\ref{thm:finite-spectrum}]
Choose a maximizer $K_*$ in the Holevo representation of Theorem~\ref{thm:unified-bounds}. Set $\mathcal S_*=\operatorname{spec}(\ii A_*)$ and let $\Pi_t$ project onto the eigenspace of $\ii A_*$ at $t$. Applying~\eqref{eq:spectral-response-value} to $K_*$ decomposes the weight and the optimal value as follows.
\begin{equation}
 W_t:=S\Pi_{-t}S\succeq0,\qquad
 \sum_{t\in\mathcal S_*}W_t=W,\qquad
 \CH(W)=\Phi_S(K_*)=\sum_{t\in\mathcal S_*}\Tr(W_t B_t).
 \label{eq:finite-spectral-weights}
\end{equation}
Thus every $V$ satisfying the constraints at $\mathcal S_*$ obeys
\[
 \Tr(WV)-\CH(W)=\sum_{t\in\mathcal S_*}\Tr\!\bigl[W_t(V-B_t)\bigr]\ge0 .
\]
Since each summand is nonnegative, equality holds precisely when $(V-B_t)W_t=0$ for all $t\in\mathcal S_*$. In particular, $c_{\mathcal S_*}(W)\ge\CH(W)$.

For the reverse inequality, write a feasible pair for the Holevo primal problem~\eqref{eq:hp} in the original coordinates as $R\in\mathcal A(I_d)$ and $V\succeq Z(R)$. For each $y\in\C^d$, the operator $Y=\sum_j y_jR_j$ has response $y$. Its cost in~\eqref{eq:finite-quot} is the quadratic form at $y$ of the middle matrix below. Hence
\begin{equation}
 B_t\preceq\tfrac{1-t}{2}Z(R)+\tfrac{1+t}{2}\overline{Z(R)}
 \preceq V\qquad(-1\le t\le1).
 \label{eq:finite-trial-covariance}
\end{equation}
The last inequality holds because $V$ is real and dominates both $Z(R)$ and $\overline{Z(R)}$. It follows that $c_{\mathcal S}(W)\le\CH(W)$ for every finite $\mathcal S$, with equality at $\mathcal S_*$.

Since $I_d\pm\ii A_*\succeq0$, the spectrum $\mathcal S_*$ lies in $[-1,1]$. By the canonical form of a real skew-symmetric matrix, the nonzero eigenvalues of $\ii A_*$ occur in pairs $\pm t$. Thus $\mathcal S_*=-\mathcal S_*$ and $|\mathcal S_*|\le d$. There are at most $\lfloor d/2\rfloor$ positive points, and $0\in\mathcal S_*$ when $d$ is odd. This set attains the maximum in~\eqref{eq:finite-main}.
Since $V_\theta$ is real and $B_{-t}=\overline{B_t}$, the constraints at $t$ and $-t$ are equivalent. Counting each nonzero pair once and retaining zero when present leaves $\lceil |\mathcal S_*|/2\rceil\le\lceil d/2\rceil$ distinct constraints on the same $V_\theta$.
\end{proof}

\subsection{Optimization over \texorpdfstring{$\beta$}{beta} on each rotation plane}\label{sec:pair-proof}
\begin{proof}[Proof of Corollary~\ref{cor:holevo-pair-sum}]
On one rotation plane, write $P\in\R^{2\times d}$ for the response and $K_t=(I_2+\ii t\Omega_2)\otimes\rho$ for the coupling operator. Setting $\Omega=\pm\Omega_2$ in the fixed $\beta$ formula~\eqref{eq:fixedomega} and writing $Q_\beta(P)=PB_\beta P^{\mathsf T}$ gives
\begin{equation}
 \begin{aligned}
 \Phi_P(K_{\pm\beta})&=\Tr\Rea Q_\beta(P)\mp2\,\Ima(Q_\beta(P))_{12},\\
 \max_{t\in\{-\beta,\beta\}}\Phi_P(K_t)
 &=\Tr\Rea Q_\beta(P)+2|\Ima(Q_\beta(P))_{12}|=c_\beta(P).
 \end{aligned}
 \label{eq:fold}
\end{equation}
The last equality follows from Lemma~\ref{lem:real-covariance}, since the trace norm of the real skew-symmetric $2\times2$ matrix $\Ima Q_\beta(P)$ is twice the absolute value of its off-diagonal entry.

Let $m\ge d$ be even and obtain $T$ by appending zero rows to $S$. The real orthogonal canonical form of an admissible $A$ and the direct sum identity~\eqref{eq:response-direct-sum} give
\[
 A=O^{\mathsf T}\Bigl(\bigoplus_{j=1}^{m/2}t_j\Omega_2\Bigr)O
 \quad\Longrightarrow\quad
 \Phi_T\bigl((I_m+\ii A)\otimes\rho\bigr)
 =\sum_{j=1}^{m/2}\Phi_{T_j(O)}(K_{t_j}).
\]
Here $T_j(O)$ consists of rows $2j-1$ and $2j$ of $OT$. For fixed $O$, the coefficients $t_j$ vary independently over $[-1,1]$. By~\eqref{eq:fold}, the maximum of the $j$th term is $\max_{0\le\beta\le1}c_\beta(T_j(O))$. It is attained by upper semicontinuity of $\Phi_{T_j(O)}(K_t)$ in $t$ (Proposition~\ref{prop:dual-representations}). Maximizing over $O$ proves~\eqref{eq:holevo-pair-sum}. In fact, for any $O_*$ that puts a maximizer of the Holevo representation in canonical form, each $|t_j|$ is optimal for its pair. Improving a single term would increase the Holevo objective beyond its maximum by changing only that block. When $m=d$ is odd, the remaining one-dimensional zero block contributes the SLD cost $rB_0r^{\mathsf T}$ of the last row $r$.
\end{proof}

For example, when $d=m=4$, the maximum LD bounds for the two pairs $(\eta_1,\eta_2)$ and $(\eta_3,\eta_4)$ of $\eta=O_*S\theta$ sum to $\CH(W)$. The pairs may have different optimal values of $\beta$. For each pair the response constraints $\tr(D_k R_a)=P_{ak}$ involve all four original parameters. Repeated rotation coefficients allow different choices of rotation planes within the corresponding subspace.

\subsection{Equality for two parameters and simultaneous constraints for three}\label{sec:metric-two-application}
In two parameters a single pair of opposite spectral points suffices. In three parameters the skew-symmetric matrix $A_*$ also has a zero eigenvalue, which contributes the SLD constraint.

\begin{proof}[Proof of Corollary~\ref{cor:metric-two}]
When $d=2$, we can write $\mathcal S_*=\{-\beta_*,\beta_*\}$, a singleton $\{0\}$ if $\beta_*=0$. Theorem~\ref{thm:finite-spectrum} gives $\CH(W)=\max_{0\le\beta\le1}c_{\{-\beta,\beta\}}(W)$. For each $\beta$ the single condition $V\succeq B_\beta$ suffices, so~\eqref{eq:finite-beta-cost} gives $c_{\{-\beta,\beta\}}(W)=C^{(\beta)}(W)$. This proves~\eqref{eq:metric-two-app}.
\end{proof}

\begin{remark}[Signed-parameter duality for two parameters]
For $d=2$, we may take $m=2$ by Proposition~\ref{prop:zero-padding}. Then every admissible $A$ has the form $t\Omega_2$ with $|t|\le1$. Set $x=(1,\ii)^{\mathsf T}$ and $y=Sx$. The two-row formula~\eqref{eq:two-row-response-cost} gives $g_W(t):=\Phi_S(K_t)=y^\dagger B_t y$. By~\eqref{eq:fold}, $C^{(\beta)}(W)=\max\{g_W(\beta),g_W(-\beta)\}$. Indeed, for $P=S$, setting $V_\eta=SV_\theta S$ identifies the constraint in~\eqref{eq:two-response-beta-bound} with $V_\theta\succeq B_\beta$. Since $K_t$ is affine in $t$, Proposition~\ref{prop:dual-representations} gives concavity of $g_W$ on $[-1,1]$. Each maximizer $t_*$ of $g_W$ therefore gives a maximizer $\beta_*=|t_*|$ of $C^{(\beta)}(W)$. If $\rho>0$, then $B_t=J_t^{-1}$, and writing $z_j=B_{1j}+\ii B_{2j}$ gives the corresponding tangent metric $g_{K_t}(X(B),X(B))=z^\dagger J_tz$ (Proposition~\ref{prop:joint-fisher}).

For a three-dimensional $\mathcal D$-invariant extension, Yamagata~\cite{Yamagata2021} gives both $\CH=\CM$ and the optimal value. Corollary~\ref{cor:metric-two} imposes no restriction on the dimension of a $\mathcal D$-invariant extension and also covers singular states. In the one-variable dual of Sidhu et al.~\cite[Eqs.~(34) and (35)]{Sidhu2021}, the substitution $t=1-2u$ gives $uY\rho+(1-u)\rho Y=\Kop_t(Y)$ and identifies the objective with $g_W(t)$.
\end{remark}

\paragraph{A three-level model requiring an interior constraint.}
Let $E_{ab}=|a\rangle\langle b|$, $a,b=0,1,2$, be the matrix units on $\C^3$. In a neighborhood of the origin, define the two-parameter model $\rho_\theta=\rho+\theta_1D_1+\theta_2D_2$ by
\[
 \rho=\tfrac1{21}\operatorname{diag}(4,1,16),\qquad
 V_0=\tfrac1{\sqrt{21}}(E_{01}+E_{02}),\qquad
 D_1=V_0+V_0^\dagger,\quad D_2=-\ii(V_0-V_0^\dagger).
\]
At the origin, take $W=I_2$. By~\eqref{eq:qutrit-inverse-eigenvalues}, $C^{(\beta)}(I_2)=2h(\beta)$ with $h(\beta)=(25-9\beta^2)/(25-9\beta)$. Since $h(0)=h(1)=1$ and $10/9-h(\beta)=(9\beta-5)^2/[9(25-9\beta)]$, the unique maximizer in Corollary~\ref{cor:metric-two} is $\beta=5/9$. Consequently,
\begin{equation}
 \CS(I_2)=\CR(I_2)=2
 <\CH(I_2)=\CM(I_2)=\tfrac{20}{9},\qquad
 \mathcal S_*(I_2)=\{-5/9,5/9\}.
 \label{eq:qutrit-bounds-spectrum}
\end{equation}
The difference between the matrix constraints is visible at $V=I_2$. Since $J_0^{-1}=I_2$ and $J_1^{-1}$ has eigenvalues $1$ and $8/17$, $V$ satisfies both the SLD and RLD constraints. But $J_{5/9}^{-1}$ has largest eigenvalue $10/9$, so $V\succeq J_{5/9}^{-1}$ fails. The smallest $\mathcal D$-invariant extension of this model has dimension four and thus falls outside the three-dimensional hypothesis of Yamagata~\cite{Yamagata2021}. The \hyperref[app:qutrit-calculation]{calculation at the end of Appendix~B} gives the information matrix, verifies the extension dimension, and evaluates the NH bound.

\begin{cor}[Largest estimation bound from ordinary complex monotone metrics]\label{cor:ordinary-metric-bound}
Let $\rho>0$ and $W=W^{\mathsf T}>0$. For a normalized positive operator monotone function $f$, let $J_f$ be the Fisher information matrix of the corresponding complex monotone metric, and let $C_f(W)$ denote the bound obtained from its covariance constraint. With $\beta=|2f'(1)-1|$, we have
\begin{equation}
 \begin{aligned}
 C_f(W)&:=\min_{\substack{V=V^{\mathsf T}\in\R^{d\times d}\\ V\succeq J_f^{-1}}}\Tr(WV)
          \ \le\ C^{(\beta)}(W),\\
 \max_f C_f(W)&=\max_{0\le\beta\le1}C^{(\beta)}(W)=\CM(W).
 \end{aligned}
 \label{eq:ordinary-metric-optimum}
\end{equation}
In particular, $\max_f C_f(W)=\CH(W)$ for $d=2$.
\end{cor}
Appendix~\ref{app:ordinary-extrema} compares metrics at fixed slope $f'(1)$ and proves the corollary.

\begin{cor}[Two constraints on a common covariance matrix for three parameters]
If $d=3$, then for each $W>0$,
\begin{equation}
 \CH(W)=\max_{0\le\beta\le1}\ 
 \min_{\substack{V_\theta=V_\theta^{\mathsf T}\in\R^{3\times3}\\ V_\theta\succeq B_0,\; V_\theta\succeq B_\beta}}
 \Tr(WV_\theta).
 \label{eq:three-parameter-holevo}
\end{equation}
\end{cor}
\begin{proof}
The eigenvalues of $\ii A_*$ are $0,-\beta_*,\beta_*$. Hence $c_{\{0,-\beta,\beta\}}(W)\le\CH(W)$ with equality at $\beta=\beta_*$. The single constraint for $\pm\beta$ and the zero-eigenvalue constraint both remain, so the same $V_\theta$ must dominate $B_\beta$ and $B_0$.
\end{proof}

\subsection{The covariance region for all weights}
The finite set $\mathcal S_*(W)$ may depend on the weight. Allowing $W$ to vary over all positive definite weights, we recover from Theorem~\ref{thm:finite-spectrum} the following characterization of the Holevo covariance region due to Yamaguchi and Tajima~\cite{YT2026}.
\begin{prop}[The Holevo covariance region]\label{prop:finite-region}
\begin{equation}
 \{V_\theta:\exists R\in\mathcal A(I_d),\ V_\theta\succeq Z(R)\}
 =
 \bigcap_{t\in[-1,1]}\{V_\theta:V_\theta\succeq B_t\}.
 \label{eq:finite-region}
\end{equation}
\end{prop}
The left-hand side is the covariance region of the Holevo primal problem. It contains every covariance matrix attainable by locally unbiased estimation on one copy.
\begin{proof}
Denote the left- and right-hand sides by $\mathcal V_{\mathrm H}$ and $\mathcal V_{\mathrm{LD}}$, respectively. Equation~\eqref{eq:finite-trial-covariance} gives $\mathcal V_{\mathrm H}\subseteq\mathcal V_{\mathrm{LD}}$. For the converse, we first verify that $\mathcal V_{\mathrm H}$ is convex and closed. Convexity follows from linearity of the response constraint and the identity
\[
 sZ(R)+(1-s)Z(R')-Z\bigl(sR+(1-s)R'\bigr)
 =s(1-s)Z(R-R')\succeq0 \qquad(0\le s\le1).
\]
For closedness we use the Gram matrix argument of Section~\ref{sec:dual-primal}. Take $V_n\in\mathcal V_{\mathrm H}$ with $V_n\to V$ and choose $R^{(n)}\in\mathcal A(I_d)$ with $V_n\succeq Z(R^{(n)})$. Then $\sum_j\|R_j^{(n)}\sqrt\rho\|_{\mathrm{HS}}^2\le\Tr V_n$. Thus $(R_j^{(n)}\sqrt\rho)_j$ has a convergent subsequence. Its limit belongs to the same closed affine image of $\mathcal A(I_d)$. Taking the limit of the Gram matrices gives $V\in\mathcal V_{\mathrm H}$, including when $\rho$ is singular.

If $V_0\in\mathcal V_{\mathrm{LD}}\setminus\mathcal V_{\mathrm H}$, then strong separation gives a real symmetric matrix $W_0$ such that
\begin{equation}
 \delta:=\inf_{V\in\mathcal V_{\mathrm H}}\Tr(W_0V)-\Tr(W_0V_0)>0 .
 \label{eq:holevo-region-separation}
\end{equation}
For $V\in\mathcal V_{\mathrm H}$ and $r\ge0$ we also have $V+r uu^{\mathsf T}\in\mathcal V_{\mathrm H}$, so $u^{\mathsf T}W_0u\ge0$ for all $u$. Choose $\varepsilon>0$ such that $\varepsilon|\Tr V_0|<\delta$ and put $W=W_0+\varepsilon I_d$. Since $V\succeq0$ for $V\in\mathcal V_{\mathrm H}$, it follows that
\begin{equation}
 \Tr(WV_0)<\inf_{V\in\mathcal V_{\mathrm H}}\Tr(WV)=\CH(W).
 \label{eq:holevo-region-positive-weight}
\end{equation}
But $V_0$ satisfies every constraint at the finite set $\mathcal S_*(W)$ for this $W>0$. Hence $\Tr(WV_0)\ge c_{\mathcal S_*(W)}(W)=\CH(W)$, a contradiction.
\end{proof}

\section{Examples}\label{sec:examples}
We compute the metric induced by a fixed coupling operator $K$ on a tuple $X(B)$ of tangent vectors and the minimum cost $\Phi_T(K)$ of a prescribed response $T$.
Writing $\tau=\vrow{T}$, we have $\Phi_T(K)=\tau^{\mathsf T}\widehat F_K^\vee\tau$.
In the classical model the rows contribute independently. In the qubit and spin factor models the off-diagonal blocks of $K$ couple the rows. For pure states the dual matrix can vanish even within the family of product couplings.

\subsection{Classical Fisher information in each row of a three-point model}
Let $\theta=(p_1,p_2)^{\mathsf T}$ and $p_3=1-p_1-p_2$. Consider $\rho_\theta=\operatorname{diag}(p_1,p_2,p_3)$ with $p_i>0$. For $K_0=I_m\otimes\rho_{\theta_0}$, the operator $\Gamma_{K_0}$ acts as $\Kop_0$ on each row. The SLD for $\theta_j$ is the diagonal matrix of scores $\partial_{\theta_j}\log p_x$ for $x\in\{1,2,3\}$. Thus
\[
 F_{\rm cl}=\begin{pmatrix}1/p_1+1/p_3&1/p_3\\1/p_3&1/p_2+1/p_3\end{pmatrix},\qquad
 \widehat F_{K_0}=I_m\otimes F_{\rm cl},\qquad
 \widehat F_{K_0}^{\vee}=I_m\otimes F_{\rm cl}^{-1}.
\]
The quadratic forms on tangent vectors and responses are therefore
\begin{equation}
 g_{K_0}(X(B),X(B))=\Tr(BF_{\rm cl}B^{\mathsf T}),\qquad
 \Phi_T(K_0)=\Tr(TF_{\rm cl}^{-1}T^{\mathsf T}).
 \label{eq:example-classical-forms}
\end{equation}
The two indicator functions of outcomes $x=1$ and $x=2$ form an unbiased estimator of $\theta$ with covariance $F_{\rm cl}^{-1}$. The same basis measurement therefore attains the minimum cost for every response $T$ (Corollary~\ref{cor:suff-abelian}).

\subsection{Product and spin factor couplings for the qubit}
Let $X,Y,Z$ be the Pauli matrices and consider $\rho_\theta=(I+\theta_1X+\theta_2Y+\theta_3Z)/2$ at $\theta_0=(0,0,r)^{\mathsf T}$ with $0\le r<1$.
First fix $\theta_3=r$ and estimate the two transverse parameters $\theta_1,\theta_2$. Their SLDs are $X,Y$, and $J_0=I_2$.
Put $\Omega_2=\pairmat$ and $U=\Omega_2\otimes\Omega_2$, and consider
the product couplings $K_t=(I_2+\ii t\Omega_2)\otimes\rho$ for $-1\le t\le1$.
In the eigenbasis of $Z$, $\Kop_t$ multiplies the matrix units $|0\rangle\langle1|$ and $|1\rangle\langle0|$ by $(1+rt)/2$ and $(1-rt)/2$, respectively. Hence $J_t^{-1}=I_2-\ii rt\Omega_2$, and the two-row formula \eqref{eq:two-row-response-cost} gives
\begin{equation}
 \widehat F_{K_t}^\vee=I_4+rtU,\qquad
 \widehat F_{K_t}=\frac{I_4-rtU}{1-r^2t^2},\qquad
 \Phi_T(K_t)=\|T\|_{\rm F}^2+2rt\det T.
 \label{eq:example-qubit-product}
\end{equation}
Here $\|T\|_{\rm F}^2=\Tr(TT^{\mathsf T})$ and $U^2=I_4$. Since $r<1$, the inverse exists even at $t=\pm1$.

For the same response $T$, take $K_{\rm SF}$ with $\gamma_1=X,\gamma_2=Y$. Its upper off-diagonal block is $\ii\sqrt\rho Z\sqrt\rho$ in place of $\ii t\rho$.
Every operator tuple with response $T$ can be written as $R_a=T_{a1}X+T_{a2}Y+c_a I+u_a(Z-rI)$.
Taking $H=Z$ in \eqref{eq:two-operator-block} gives the cost $\|T\|_{\rm F}^2+2\det T+\|c\|^2+(1-r^2)\|u\|^2$. Minimizing over $c,u$ yields
\begin{equation}
 \widehat F_{K_{\rm SF}}^\vee=I_4+U,\qquad
 \Phi_T(K_{\rm SF})=\|T\|_{\rm F}^2+2\det T.
 \label{eq:example-qubit-spin}
\end{equation}
The two cost formulas differ only in the coefficient of the term coupling the rows.
For $T=\sqrt W$, we have $\det T=\sqrt{\det W}>0$. Of the two couplings $K_{\pm\beta}$ at fixed $\beta$, $K_\beta$ attains the maximum. At $\beta=1$ this gives the Holevo bound, while $K_{\rm SF}$ gives the strictly larger value $\CNH(W)=(\Tr\sqrt W)^2$ (Theorem~\ref{thm:spin-factor}). This is the Gill--Massar bound, attainable by a single-copy measurement~\cite{GillMassar2000}.

Now estimate all three parameters $\theta=(\theta_1,\theta_2,\theta_3)^{\mathsf T}$. At the same reference point, $J_0^{-1}=\operatorname{diag}(1,1,1-r^2)$ and $J_\beta^{-1}=J_0^{-1}-\ii\beta r(\Omega_2\oplus0)$. By \eqref{eq:opening-product-fisher}, the dual matrix of a normalized product coupling $K=(I_m+\ii A)\otimes\rho$ is
\[
 \widehat F_K^\vee=I_m\otimes J_0^{-1}+r A\otimes(\Omega_2\oplus0).
\]
For fixed $\beta$, append a zero row to the response to obtain $m=4$, and take $A=\beta\Omega$ with $\Omega\in\mathfrak J_4$. Combining this expression with the transverse two-parameter formula, we obtain for either model and all $W>0$
\begin{equation}
 C^{(\beta)}(W)=\Tr(WJ_0^{-1})+2\beta r\sqrt{W_{11}W_{22}-W_{12}^2},
 \qquad 0\le\beta\le1 .
 \label{eq:example-qubit}
\end{equation}
Indeed, let $S=\sqrt W$, $u=Se_1$, and $v=Se_2$. Then $\Ima(SJ_\beta^{-1}S)=-\beta r(uv^{\mathsf T}-vu^{\mathsf T})$, whose trace norm is $2\beta r\sqrt{\|u\|^2\|v\|^2-(u^{\mathsf T}v)^2}$ (Lemma~\ref{lem:real-covariance}).
Both models are $\mathcal D$-invariant. The common minimizer in Corollary~\ref{cor:d-invariant-affinity} accounts for the affine dependence on $\beta$. At $\beta=1$ we recover the Holevo bound for the two transverse parameters~\cite{Suzuki2016} and for the full three-parameter model~\cite{HayashiMatsumoto2008}.
For the full model, the choice $W=J_0$ gives $C^{(\beta)}=3+2\beta r$. For the same weight, take the three-row response $T=\sqrt{J_0}$. The coupling $(K_{\rm SF})_{ab}=\sqrt\rho\,\sigma_a\sigma_b\sqrt\rho$ built from the three Pauli matrices $\sigma_a$ gives $\Phi_T(K_{\rm SF})=9$. Choosing the three Pauli measurements with equal probabilities gives $F(M)=J_0/3$ and attains this value.

\subsection{The dual form and its kernel for a four-level spin factor}
Consider the five-parameter model $\Gamma^5$ of~\cite{YamagataSpin}, with $\theta\in\R^5$. Choose the Clifford generators
\[
 (G_1,\ldots,G_5)=(X\otimes I,\,Y\otimes I,\,Z\otimes X,\,Z\otimes Y,\,Z\otimes Z),
 \qquad \rho_\theta=\tfrac14\bigl(I_4+\textstyle\sum_{a=1}^5\theta_aG_a\bigr),
 \quad \|\theta\|<1.
\]
At the center $\theta_0=0$, the $G_a$ are the SLDs, and $\tr(\rho G_aG_b)=\delta_{ab}$ gives $J_0=I_5$.
For the operator column $V=(G_1,\ldots,G_5)^{\mathsf T}$, \eqref{eq:spin-coupling} gives
\begin{equation}
 K_{\rm SF}=\tfrac14 VV^\dagger,\qquad (K_{\rm SF})_{ab}=\tfrac14 G_aG_b,\qquad V^\dagger V=5I_4.
 \label{eq:example-clifford}
\end{equation}
Thus $K_{\rm SF}$ has rank $4$. For every real response $T\in\R^{5\times5}$, its dual form is
\begin{equation}
 \Phi_T(K_{\rm SF})=(\Tr T)^2+\sum_{a<b}(T_{ab}-T_{ba})^2.
 \label{eq:example-clifford-dual}
\end{equation}
To see this, let $E(R)=T$ and put $H=\sum_aG_aR_a$, so that $q_{K_{\rm SF}}(R)=\tr(H^\dagger H)/4$.
The matrices $I_4$ and $G_aG_b$ for $a<b$ are orthonormal for the real inner product $\langle A,B\rangle=\Rea\tr(A^\dagger B)/4$. The Clifford relations and $T_{aj}=\tr(G_jR_a)/4$ give
\[
 \langle I_4,H\rangle=\Tr T,\qquad
 \langle G_aG_b,H\rangle=\tfrac18\sum_c\tr\bigl([G_c,G_aG_b]R_c\bigr)=T_{ab}-T_{ba}.
\]
The sum of the squares of these components therefore bounds the cost from below. Choosing $R_a=\sum_j T_{aj}G_j$ gives $H=(\Tr T)I_4+\sum_{a<b}(T_{ab}-T_{ba})G_aG_b$, attaining equality.

By \eqref{eq:example-clifford-dual}, the kernel of $\widehat F_{K_{\rm SF}}^\vee$ consists precisely of the symmetric traceless responses, and its rank is $11$. Thus~\LDcond{K_{\rm SF}} fails. Nevertheless, the same $K_{\rm SF}$ with $T=\sqrt W$ gives $\Phi_T(K_{\rm SF})=(\Tr\sqrt W)^2=\CNH(W)=\CBCRmax(W)$ for every $W>0$.
At the center, $\Kop_t(Y)=Y/4$, so every normalized product coupling $K=L\otimes\rho$ has $\widehat F_K^\vee=I_m\otimes I_5$ by \eqref{eq:opening-product-fisher}. The Holevo and NH bounds at $W=I_5$, respectively $5$ and $25$, are the values of these two dual forms on the same response $I_5$. Choosing the five measurements of $G_a$ with equal probabilities gives $F(M)=I_5/5$ and attains $25$.

\subsection{Interior and endpoint product couplings for a pure three-level model}
For $\theta=(\theta_1,\theta_2)^{\mathsf T}\in\R^2$, consider the normalized pure state on $\C^3$ given by
\begin{equation}
 |\psi_\theta\rangle\ \propto\ |0\rangle+
 \tfrac12\bigl[(\theta_1+\tfrac45\ii\theta_2)|1\rangle+\tfrac35\theta_2|2\rangle\bigr].
 \label{eq:example-pure-state}
\end{equation}
At the origin $\theta_0=0$, set $u_j=2\partial_{\theta_j}|\psi_\theta\rangle\big|_{\theta=0}$. Then
$u_1=|1\rangle$ and $u_2=(4\ii|1\rangle+3|2\rangle)/5$. Since $\Rea\langle u_j|u_k\rangle=\delta_{jk}$, we have $J_0=I_2$. Write $\kappa=\Ima\langle u_1|u_2\rangle=4/5$.
Take $K_t=(I_2+\ii t\Omega_2)\otimes |0\rangle\langle0|$.
Substitution of $D_j=(|u_j\rangle\langle0|+|0\rangle\langle u_j|)/2$ into $\tr[D_j\Kop_t^+(D_k)]$ gives $J_t=(I_2+\ii\kappa t\Omega_2)/(1-t^2)$ for $|t|<1$.
By \eqref{eq:two-row-response-cost}, putting $U=\Omega_2\otimes\Omega_2$ gives
\begin{equation}
 \widehat F_{K_t}=\frac{I_4-\kappa t U}{1-t^2},\qquad
 \widehat F_{K_t}^\vee=\frac{1-t^2}{1-\kappa^2t^2}\,(I_4+\kappa t U)
 \qquad(|t|<1).
 \label{eq:example-pure-forms}
\end{equation}
At the endpoint $t=1$, the operator $Y=|v\rangle\langle0|$ with $v\perp|0\rangle$ has zero cost and response $\tr(D_jY)=\langle u_j|v\rangle/2$. Since $u_1,u_2$ are linearly independent over $\C$, these responses can be arbitrary. Equation~\eqref{eq:finite-quot} gives $B_1=B_{-1}=0$, hence $\widehat F_{K_{\pm1}}^\vee=0$. In particular,~\LDcond{K_{\pm1}} fails at both endpoints.

For $T=I_2$, we have $U\vrow{I_2}=\vrow{I_2}$. Combining \eqref{eq:example-pure-forms} with the endpoint values gives $\Phi_{I_2}(K_t)=2(1-t^2)/(1-\kappa t)$, and \eqref{eq:fold} then yields $C^{(\beta)}(I_2)=\Phi_{I_2}(K_\beta)$. Hence
\begin{equation}
 \tfrac52-\Phi_{I_2}(K_\beta)=\frac{2(\beta-\tfrac12)^2}{1-\tfrac45\beta}.
 \label{eq:example-pure-beta}
\end{equation}
The cost of response $I_2$ over the product family is maximal at $t=1/2$, and Corollary~\ref{cor:metric-two} gives $\CH(I_2)=5/2$. Matsumoto's attainability theorem for pure-state models~\cite{Matsumoto2002}, together with \eqref{eq:intro-bound-order}, gives $\CNH(I_2)=5/2$ as well.

Table~\ref{tab:example-risks} gives the bounds at weight $W=J_0$ in the four examples. Setting $\beta=0$ in the $C^{(\beta)}$ column recovers the SLD bound.
\begin{table}[htbp]
\centering
\caption{Estimation bounds at the SLD information weight $W=J_0$}\label{tab:example-risks}
\begin{tabular}{@{}lccc@{}}
\toprule
Model & $C^{(\beta)}(J_0)$ & $\CH(J_0)$ & $\CNH(J_0)$ \\
\midrule
Three-point distribution & $2$ & $2$ & $2$ \\
Qubit, two transverse parameters & $2+2\beta r$ & $2+2r$ & $4$ \\
Qubit, all three parameters & $3+2\beta r$ & $3+2r$ & $9$ \\
Four-level spin factor at the center & $5$ & $5$ & $25$ \\
Pure qutrit, two parameters at the origin & $2(1-\beta^2)/(1-\tfrac45\beta)$ & $5/2$ & $5/2$ \\
\bottomrule
\end{tabular}
\end{table}
Appendix~\ref{app:pointwise-seven} gives a faithful seven-level, three-parameter model in which a coupling outside the normalized family yields $\CBCRmax>\CNH$.

\section*{Conclusion}
For a fixed coupling operator $K$, the extended quantum Fisher metric bounds the information that a single measurement can extract along several tangent directions. The dual form $\Phi_T(K)$ gives a lower bound on the sum of variances for locally unbiased estimation of quantities with prescribed differentials $T$. Under~\LDcond{K} this form is the squared dual norm. It remains a quadratic form in $T$ even when some tangent directions admit no extended logarithmic derivative.

Maximizing $\Phi_T(K)$ over nested families of couplings gives four estimation bounds. The maximum block Cramér--Rao bound can strictly exceed the NH bound, even at a faithful state. For spin factor models, a single normalized coupling $K_{\rm SF}$ suffices at each reference state. For every $W>0$ there is a response $T$ with $T^{\mathsf T}T=W$ for which $\Phi_T(K_{\rm SF})=\CNH(W)=\CBCRmax(W)=C_{\rm opt}(W)$.

For the Holevo bound, an optimal product coupling $K_*=(I_d+\ii A_*)\otimes\rho$ may depend on the weight. For each fixed weight, the spectrum of $\ii A_*$ selects at most $\lceil d/2\rceil$ distinct $\beta$-LD constraints on a common covariance matrix. The orthogonal normal form of $A_*$ pairs the weighted estimation directions, with an additional SLD term in odd dimension. In two parameters there is a single pair, so the Holevo and maximum LD bounds coincide at every state rank.

\appendix
\renewcommand{\theequation}{\Alph{section}.\arabic{equation}}
\renewcommand{\thetheorem}{\Alph{section}.\arabic{theorem}}

\section{SLD representation of the extended quantum Fisher metric on an enlarged state}\label{sec:mono-gram}
For each $K\in\mathcal B_d(\rho)$ we construct a single enlarged state $\omega_K$ on which the SLD metric represents every finite tangent cost $\bar g_K[X(B)]$. An ancillary measurement on the same state recovers the information $\Tr(BF_MB^{\mathsf T})$ of the original measurement $M$.

\paragraph{Lifting the minimum cost}
Let $K\succeq0$ and suppose that the cost of $X=X(B)$ is finite.
By the generalized Schur complement criterion, the block matrix in~\eqref{eq:gram} is positive semidefinite if and only if
$KK^+C=C$ and $P\succeq C^\dagger K^+C$. Under the first condition, the minimum-norm solution to $K^{1/2}Z=C$ is $Z=(K^{1/2})^+C$. Proposition~\ref{thm:nh-cost} therefore gives
\begin{equation}
 \bar g_K[X]=\min_{\substack{\Herm C=X\\KK^+C=C}}\tr(C^\dagger K^+C)
 =\min_{\Herm(K^{1/2}Z)=X}\|Z\|_{\rm HS}^2 .
 \label{eq:gram-lift-norm}
\end{equation}
Here $\Herm$ takes the self-adjoint part of each component. The optimizer $C_*(X)=K\Gamma_K^+X$ in the same proposition gives the unique minimum-norm solution $Z_*=K^{1/2}\Gamma_K^+X$ on the right-hand side.

\paragraph{SLD representation on a single enlarged state}
Assume $m=d$ and $K\in\mathcal B_d(\rho)$. For each $C$ satisfying $\Herm C=X$ and $KK^+C=C$, define operators on $\C^{d+1}\otimes\mathcal H$ by
\[
 \omega_K=\frac1d\begin{pmatrix}0&0\\0&K\end{pmatrix},\qquad
 T_C=\frac1{2\sqrt d}\begin{pmatrix}0&C^\dagger\\ C&0\end{pmatrix},\qquad
 L_C=\sqrt d\begin{pmatrix}0&C^\dagger K^+\\K^+C&0\end{pmatrix}.
\]
Write $\tr_{\rm ext}$ for the trace on the enlarged system. The normalization condition~\eqref{eq:nhK} gives $\tr_{\rm ext}\omega_K=1$, and $KK^+C=C$ implies
$(\omega_KL_C+L_C\omega_K)/2=T_C$ and $\tr_{\rm ext}(\omega_KL_C)=0$.
Indeed, the curve obtained by normalizing $(I+tL_C/2)\omega_K(I+tL_C/2)$ to trace one has derivative $T_C$ at $t=0$.
Substituting $g^{\rm SLD}_{\omega_K}(T_C,T_C)=\tr_{\rm ext}(\omega_KL_C^2)=\tr(C^\dagger K^+C)$ into~\eqref{eq:gram-lift-norm} gives
\begin{equation}
 \bar g_K[X]
 =\min_{\substack{\Herm C=X\\KK^+C=C}}g^{\rm SLD}_{\omega_K}(T_C,T_C)
 =g^{\rm SLD}_{\omega_K}\bigl(T_{C_*(X)},T_{C_*(X)}\bigr).
 \label{eq:min-lift-sld}
\end{equation}
The state $\omega_K$ is independent of $X$, and the map $X\mapsto T_{C_*(X)}$ is real linear. Under condition~\LDcond{K}, polarization therefore gives $g_K(X,Y)=g^{\rm SLD}_{\omega_K}(T_{C_*(X)},T_{C_*(Y)})$.

\paragraph{Recovering classical Fisher information by an ancillary measurement}
Measure the physical system with a finite POVM $M=(M_x)_x$, and write $p_x=\tr(\rho M_x)$ and $\dot p_x=(\tr(D_jM_x))_{j=1}^d$.
For each outcome $x$, fix the real unit vector $u_x=B\dot p_x/\|B\dot p_x\|$ at the reference point, choosing any real unit vector if the numerator vanishes.
Embed $u_x$ in the lower $\C^d$ summand of the ancillary space. Measure the two projections onto $(|0\rangle\pm|u_x\rangle)/\sqrt2$ and the projection onto their common orthogonal complement.
Set $c_{xi}=\tr(M_xC_i)$ and $K(x)_{ij}=\tr(M_x K_{ij})$. Then $\Herm C=X$ and~\eqref{eq:nhK} give
$\Rea c_x=B\dot p_x$ and $u_x^{\mathsf T}K(x)u_x=p_x$. The joint probabilities at $\omega_K$ and their derivatives along $T_C$ are
\begin{equation}
 q_{x,\pm}=\frac{u_x^{\mathsf T}K(x)u_x}{2d}=\frac{p_x}{2d},\qquad
 \dot q_{x,\pm}=\pm\frac{u_x^{\mathsf T}\Rea c_x}{2\sqrt d}
               =\pm\frac{\|B\dot p_x\|}{2\sqrt d}.
 \label{eq:ng-signed-outcomes}
\end{equation}
The orthogonal complement has no $|0\rangle$ component, so its outcome probability has derivative zero. Taking $C=C_*(X)$ and applying the usual one-parameter SLD information bound to this measurement gives
\begin{equation}
 \sum_{x:p_x>0}\sum_{\pm}\frac{\dot q_{x,\pm}^{\,2}}{q_{x,\pm}}
 =\sum_{x:p_x>0}\frac{\|B\dot p_x\|^2}{p_x}
 =\Tr(BF_MB^{\mathsf T})\le \bar g_K[X(B)].
 \label{eq:ng-fisher}
\end{equation}
Thus both sides of the measurement bound~\eqref{eq:measured-cost-bound} have representations on the same enlarged state.

\section{Comparison of the NH and Holevo bounds for two parameters}\label{sec:primal2}
Let $d=m=2$ and consider a model that is locally identifiable at a faithful state $\rho$.
Given a weight $W>0$, set $S=\sqrt W$ and fix a pair of estimator operators $R=(R_1,R_2)^{\mathsf T}\in\mathcal A(S)$ with response $S$.
Denote the sum of the second moments and the state-weighted commutator by
\[
 B_R=\tr[\rho(R_1^2+R_2^2)],\qquad A_R=-\ii\sqrt\rho[R_1,R_2]\sqrt\rho,
\]
respectively. The off-diagonal block of the coupling operator determines how this commutator enters each bound.

\begin{theorem}[Two-parameter coupling operators and commutator terms]\label{th:main}
Let $\Omega_2=\pairmat$. The normalized family $\mathcal B_2(\rho)$ defining the NH bound consists precisely of the operators
\begin{equation}
 K_H=I_2\otimes\rho+\ii\Omega_2\otimes\sqrt\rho\,H\sqrt\rho,
 \qquad H=H^\dagger,\quad -I\preceq H\preceq I,
 \label{eq:two-operator-block}
\end{equation}
and the product family for the Holevo bound is the subfamily $H=tI$ with $-1\le t\le1$.
For fixed $R$, maximizing the cost over the two families gives
\begin{equation}
 \begin{aligned}
 \max_{|t|\le1}q_{K_{tI}}(R)&=B_R+|\tr A_R| &&\text{(Holevo)},\\
 \max_{\substack{H=H^\dagger\\-I\preceq H\preceq I}}q_{K_H}(R)&=B_R+\tr|A_R| &&\text{(NH)}.
 \end{aligned}
 \label{eq:two-commutator-signs}
\end{equation}
Consequently, the Nagaoka bound $\CN(W)$ and the maximum LD bound $\CM(W)$ satisfy
\begin{equation}
 \CNH(W)=\CN(W)\ \ge\ \CH(W)=\CM(W).
 \label{eq:main}
\end{equation}

\end{theorem}
\begin{proof}
Equation~\eqref{eq:nhK} gives $K_{11}=K_{22}=\rho$ and $K_{12}=-K_{12}^\dagger$.
Since $\rho>0$, we can write $K_{12}=\ii\sqrt\rho\,H\sqrt\rho$ uniquely.
After congruence by $I_2\otimes\rho^{-1/2}$, diagonalization in an eigenbasis of $\ii\Omega_2$ gives $(I+H)\oplus(I-H)$.
Hence $K_H\succeq0$ if and only if $-I\preceq H\preceq I$.

By cyclicity of the trace, the cross terms in $q_{K_H}(R)=\tr(R^\dagger K_H R)$ sum to $\tr(HA_R)$.
For the Holevo bound, taking $t=\operatorname{sgn}(\tr A_R)$ gives $t\tr A_R=|\tr A_R|$.
For the NH bound, we may choose the sign on each eigenspace of $A_R$. Indeed, in an orthonormal eigenbasis satisfying $A_R e_j=\lambda_j e_j$,
we have $\tr(HA_R)=\sum_j\lambda_j\langle e_j,He_j\rangle\le\sum_j|\lambda_j|$, with equality for $H=\operatorname{sgn}(A_R)$.

By the proof of Theorem~\ref{thm:unified-bounds}, minimizing each line of~\eqref{eq:two-commutator-signs} over $R\in\mathcal A(S)$ gives the corresponding bound.
The minimum in the second line equals Nagaoka's variational expression $\CN(W)=\min_{R\in\mathcal A(S)}(B_R+\tr|A_R|)$~\cite{Nagaoka1989,Conlon2021}.
The inequality $|\tr A_R|\le\tr|A_R|$ then gives $\CH(W)\le\CNH(W)$.
Finally, $\CH(W)=\CM(W)$ follows from Corollary~\ref{cor:metric-two}.
\end{proof}

\paragraph{The response norm of a maximally mixed qubit}
In general, let $N_{\rho,m}(T):=\max_{K\in\mathcal B_m(\rho)}\sqrt{\Phi_T(K)}$. By Proposition~\ref{prop:dual-representations}, $\sqrt{\Phi_T(K)}$ is a seminorm of $T$ for each $K$. The term for $K=I_m\otimes\rho$ is positive whenever $T\ne0$, so the maximum $N_{\rho,m}$ is a norm on the space of response matrices.
Take $\rho=I_2/2$ and $(D_1,D_2)=(\sigma_y,\sigma_x)/2$, so that $J_0=I_2$.
For an arbitrary response matrix $T\in\R^{2\times2}$, take a polar decomposition $T=OS$ with $O\in O(2)$ and $S=\sqrt{T^{\mathsf T}T}$.
The row transformation $K\mapsto K^O$ in~\eqref{eq:response-direct-sum} maps the normalized family bijectively onto itself, so $N_{\rho,2}(T)=N_{\rho,2}(S)$.
If $S>0$, applying~\eqref{eq:three-metric-bounds} and Theorem~\ref{thm:spin-factor} to this spin factor model with weight $W=S^2$ gives
$N_{\rho,2}(S)^2=\CNH(S^2)=(\Tr S)^2$.
Since $N_{\rho,2}$ is a norm on a finite-dimensional space, it is continuous. Taking $S+\varepsilon I_2\to S$ extends the equality to singular $S$.
Thus, if $s_1,s_2$ are the singular values of $T$, then
\begin{equation}
 N_{\rho,2}(T)^2=\max_{K\in\mathcal B_2(\rho)}\Phi_T(K)
 =(\Tr S)^2=(s_1+s_2)^2 .
 \label{eq:qubit-nh-response-norm}
\end{equation}

\paragraph{Calculation for the three-level example}\leavevmode\phantomsection\label{app:qutrit-calculation}
For the model in Section~\ref{sec:metric-two-application}, set $e_\pm=(1,\pm\ii)^{\mathsf T}/\sqrt{2}$,
$p_a=\rho_{aa}$, and $r_k=(p_0-p_k)/(p_0+p_k)$. Then $r_1=3/5$ and $r_2=-3/5$.
The matrix units occurring in $D_1+\ii D_2=2V_0$ and $D_1-\ii D_2=2V_0^\dagger$ are disjoint, and $\Kop_t$ acts by scalar multiplication on each matrix unit.
Hence $e_\pm$ form an eigenbasis of $J_t$. From $\Kop_t(E_{0k})=(p_0+p_k)(1+r_kt)E_{0k}/2$ we obtain
\[
 e_+^\dagger J_t e_+=\frac{4/5}{1+3t/5}+\frac{1/5}{1-3t/5}=\frac{25-9t}{25-9t^2}.
\]
Replacing $t$ by $-t$ gives the eigenvalue for $e_-$. Taking reciprocals gives
\begin{equation}
 J_t^{-1}e_\pm=h(\pm t)e_\pm,\qquad h(t)=\frac{25-9t^2}{25-9t},\qquad
 C^{(\beta)}(I_2)=2h(\beta),
 \label{eq:qutrit-inverse-eigenvalues}
\end{equation}
for $|t|\le1$ and $0\le\beta\le1$. Indeed, any real symmetric matrix $V\succeq J_\beta^{-1}$ satisfies
$\Tr V/2=e_+^\dagger V e_+\ge h(\beta)$. Since $h(\beta)\ge h(-\beta)$, equality holds for $V=h(\beta)I_2$.

The operator $L_1+\ii L_2=\Kop_0^{-1}(2V_0)$ has nonzero components along both matrix units $E_{01},E_{02}$, whose distinct eigenvalues are given by $\mathcal D E_{0k}=-\ii r_k E_{0k}$.
Thus the complexification of the smallest invariant real subspace contains $E_{01},E_{02}$ and their adjoints. The span of these four matrix units is itself $\mathcal D$-invariant, so the real dimension is exactly four.

To calculate the NH bound, set $Y=R_1+\ii R_2$. The response constraints are
\begin{equation}
 \tr[(D_1+\ii D_2)Y]=0,\qquad \tr[(D_1-\ii D_2)Y]=2.
 \label{eq:qutrit-nh-response}
\end{equation}
Let $U_\phi=\operatorname{diag}(e^{\ii\phi},1,1)$, and let $O_\phi$ denote rotation through angle $-\phi$ in the real plane.
Apply $Y\mapsto e^{-\ii\phi}U_\phi YU_\phi^\dagger$ and simultaneously conjugate the auxiliary variable $\mathbb L$ in~\eqref{eq:nhp} by $O_\phi\otimes U_\phi$.
These transformations preserve the response constraints, feasibility, and the objective value. By convexity, we may average both variables uniformly over $\phi$.
Only the matrix units $E_{01},E_{02}$ survive in $Y$, so we may write $Y=2H$, with $H=|0\rangle\langle v|$ and $v=v_1|1\rangle+v_2|2\rangle$.
Equation~\eqref{eq:qutrit-nh-response} reduces to $v_1+v_2=\sqrt{21}/2$.

We have $R_1^2+R_2^2=2(HH^\dagger+H^\dagger H)$ and $-\ii[R_1,R_2]=2(HH^\dagger-H^\dagger H)$.
The operators $HH^\dagger$ and $H^\dagger H$ have orthogonal supports even after congruence by $\sqrt\rho$. Thus the commutator term in~\eqref{eq:two-commutator-signs} equals the sum $B_R$ of the second moments, and
\[
 \CNH(I_2)=\frac4{21}\min_{v_1+v_2=\sqrt{21}/2}\bigl(5|v_1|^2+20|v_2|^2\bigr)=4.
\]
The last equality follows from $|v_1+v_2|^2\le(1/5+1/20)(5|v_1|^2+20|v_2|^2)$, with equality at $v_1=4v_2$.

\section{A fixed coupling operator whose bound strictly exceeds the NH bound}\label{app:pointwise-seven}
\begin{prop}\label{prop:seven-pointwise-witness}
There exist a faithful three-parameter model on a seven-level system and a coupling operator $K\in\mathcal B_3^{\le}(\rho)$ satisfying condition~\LDcond{K} such that
\begin{equation}
 \CNH(I_3)\le \frac{352}{225}<\frac85=\Phi_{I_3}(K)\le\CBCRmax(I_3).
 \label{eq:seven-bound-gap}
\end{equation}

\end{prop}
\begin{proof}
We construct a coupling operator $K$ with $\Phi_{I_3}(K)=8/5$ and a feasible point of the NH primal problem with objective value $352/225$. Together they certify a gap of at least $8/225$.

\smallskip\noindent\emph{Construction of the coupling operator.}
Take the physical Hilbert space to be $H_s\oplus H_a=\C^3\oplus\C^4$, with respective bases
$e_1,e_2,e_3$ and $f_0,f_{12},f_{23},f_{31}$.
Read the three indices cyclically, and set $f_{ij}=f_{ji}$.
Write $P_{ij}=|e_i\rangle\langle e_j|$ and define the block matrices $T=(T_{ij})$ and $Q$ on $\C^3\otimes H_s$ by
\[
 T_{ii}=P_{ii}+P_{i-1,i-1},\qquad
 T_{ij}=-(P_{ij}+P_{ji})/2\quad(i\ne j),\qquad Q=I_9/3-T/6 .
\]
On the span of $\{|ii\rangle\}_{i=1}^3$, the matrix of $T$ has diagonal entries $1$ and off-diagonal entries $-1/2$, with eigenvalues $0,3/2,3/2$.
The orthogonal complement is the direct sum of three two-dimensional spaces $\operatorname{span}\{|ij\rangle,|ji\rangle\}$, $(i<j)$. In a suitable ordering of each basis,
the restriction of $T$ has matrix $\left(\begin{smallmatrix}1&-1/2\\-1/2&0\end{smallmatrix}\right)$, with largest eigenvalue $(1+\sqrt2)/2<3/2$. It follows that $Q\succeq I_9/12$.

For a real vector $u$, the compression $T(u)=\sum_{ij}u_i u_j T_{ij}$ corresponds to Choi's biquadratic form~\cite{Choi1975}.
With $a=u_1^2,\ b=u_2^2,\ c=u_3^2$, the diagonal entries are $a+b,b+c,c+a$ and the off-diagonal entries are $-u_i u_j$.
The leading principal minor of order two is $(a+b)(b+c)-ab=ac+b^2+bc\ge0$, and cyclic permutation gives the same inequality for the other principal minors of order two. The determinant is
\[
 \det T(u)=a^2c+ab^2+bc^2-3abc\ge0,
\]
by the arithmetic--geometric mean inequality applied to the first three terms. Thus all principal minors are nonnegative, and $T(u)\succeq0$.
Set $\delta=1/252$ and $Z=1+4\delta$, and take the state and blocks
\[
 \rho=Z^{-1}\operatorname{diag}(I_3/3,\delta I_4),\qquad
 K_{ij}=Z^{-1}\operatorname{diag}(Q_{ij},0_4).
\]
The state $\rho$ is faithful and has trace $1$. Since $Q>0$, we have $K\succeq0$. Moreover,
\[
 \|u\|^2\rho-U(u)^\dagger K U(u)
 =Z^{-1}\operatorname{diag}\bigl(T(u)/6,\delta\|u\|^2 I_4\bigr)\succeq0,
\]
so $K\in\mathcal B_3^{\le}(\rho)$.

\smallskip\noindent\emph{Tangent directions and the dual cost for the fixed block.}
Define $A_i:H_s\to H_a$ by the first row of~\eqref{eq:seven-columns}, and let $E_i=\sum_j A_j Q_{ji}$.
\begin{equation}
 \begin{array}{c|ccc}
 &e_i&e_{i-1}&e_{i+1}\\ \hline
 A_i & f_0 & f_{i,i-1}/2 &2f_{i,i+1}\\
 E_i & f_0/3 & f_{i,i-1}/4 &17f_{i,i+1}/24
 \end{array}
 \label{eq:seven-columns}
\end{equation}
Indeed, the three columns of $\sum_j A_jT_{ji}$ are $0,-f_{i,i-1}/2,-f_{i,i+1}/4$, in that order.
Substitution into $E_i=A_i/3-\sum_j A_jT_{ji}/6$ gives the second row of~\eqref{eq:seven-columns}. Define tangent directions $D_i$ and self-adjoint operators $R_i$ by
\[
 D_i=\frac1{2\sqrt Z}\begin{pmatrix}0&E_i^\dagger\\ E_i&0\end{pmatrix},\qquad
 R_i=\sqrt Z\begin{pmatrix}0&A_i^\dagger\\ A_i&0\end{pmatrix}.
\]
The response entry $\tr(D_jR_i)=\Rea\tr(E_j^\dagger A_i)$ is the sum of the inner products of corresponding columns.
By~\eqref{eq:seven-columns}, all these inner products vanish for $i\ne j$. For $i=j$, their sum is $1/3+1/8+17/12=15/8$.
The response matrix is invertible, so the $D_i$ are linearly independent over the reals. Since $\tr D_i=0$ and $\rho>0$, the family $\rho+\sum_i\theta_iD_i$ defines a faithful three-parameter state model in a neighborhood of the origin.

The identity $\langle L,\Gamma_K L\rangle=\|K^{1/2}L\|_{\rm HS}^2$ and the positivity $Q>0$ show that $L\in\ker\Gamma_K$ precisely when each $L_i$ has range contained in $H_a$.
Since each $L_i$ is self-adjoint, this is equivalent to each $L_i$ being supported on $H_a$. The $D_j$ have only off-diagonal blocks and are orthogonal to all such $L_i$.
Every tangent tuple therefore belongs to $(\ker\Gamma_K)^\perp=\Ran\Gamma_K$, which proves condition~\LDcond{K}.
The only nonzero block of $\sum_j K_{ij}R_j$ is its upper right block, $Z^{-1/2}\sum_j Q_{ij}A_j^\dagger=Z^{-1/2}E_i^\dagger$. Taking the self-adjoint part gives $D_i$, so $\Gamma_K R=(D_i)_i$.

Set $s=8/15$. Then $sR$ has response $I_3$, and $\Gamma_K(sR)=E^*(sI_3)$.
It follows from~\eqref{eq:response-optimality} that $sR$ is a minimizer, and hence
\begin{equation}
 \Phi_{I_3}(K)=s^2\sum_i\tr(R_iD_i)=3s^2(15/8)=8/5\le\CBCRmax(I_3).
 \label{eq:seven-block-cost}
\end{equation}

\smallskip\noindent\emph{A feasible point of the NH primal problem.}
Use the same $sR$ in~\eqref{eq:nhp}. The centering condition $\tr(\rho R_i)=0$ holds because $\rho$ is block diagonal and $R_i$ is block off-diagonal.
The row for $A_i$ in~\eqref{eq:seven-columns} gives $\sum_i A_i^\dagger A_i=\gamma I_3$ with $\gamma=1+1/4+4=21/4$.
For $i\ne j$, exactly two pairs of columns of $A_i,A_j$ have nonzero inner product. Their common image directions are $f_0$ and $f_{ij}$, and in each pair the column coefficients have product $1$. Thus $A_i^\dagger A_j=P_{ij}+P_{ji}$. Set
\[
 \mathbb L_{ij}=s^2Z\operatorname{diag}(A_i^\dagger A_j,\gamma\delta_{ij}I_4).
\]
Each entry is self-adjoint and invariant under interchange of its indices.
On $\C^3\otimes H_s$, the operators $\mathbb L$ and $(sR)(sR)^\dagger$ coincide.
On $\C^3\otimes H_a$, division by $s^2Z$ gives $\gamma I$ and $AA^\dagger$, respectively, where $A:H_s\to H_a^{\oplus3}$ is defined by $v\mapsto(A_iv)_i$.
Since $A^\dagger A=\gamma I_3$, we have $AA^\dagger\preceq\gamma I$, which verifies the semidefinite constraint in the primal problem. The objective value at this feasible point is
\begin{equation}
 \sum_i\tr(\rho\mathbb L_{ii})
 =s^2\left(\tfrac13\tr\sum_i A_i^\dagger A_i+3\delta\gamma\tr I_4\right)
 =s^2\gamma(1+12\delta)=\frac{352}{225}<\frac85 .
 \label{eq:seven-nh-cost}
\end{equation}
Since $\CNH(I_3)$ is the minimum of the primal problem, the claim follows by combining~\eqref{eq:seven-nh-cost} and~\eqref{eq:seven-block-cost}.
\end{proof}

\section{Convex combinations of extended quantum Fisher metrics and Petz monotone metrics}\label{app:petz-mixtures}

\subsection{Monotonicity and realization by a direct sum}
\begin{prop}[Direct sums of blocks and convex combinations of metrics]\label{prop:mixture-pullback}
Let $K_j\in\mathcal B_m^{\le}(\rho)$, $1\le j\le r$, be coupling operators at the same state $\rho$, each satisfying~\LDcond{K_j}.
For fixed weights $w_j>0$ with $\sum_jw_j=1$, the inner product $g=\sum_j w_j g_{K_j}$ contracts under quantum channels.
Its information matrix satisfies $I_m\otimes F(M)\preceq\sum_jw_j\widehat F_{K_j}$.
If each $K_j$ is normalized, the metric after measurement is the $m$-fold direct sum of the classical Fisher metric.
Moreover, setting $\widetilde K=\bigoplus_j K_j$ and $\iota_w X=(\sqrt{w_1}X,\ldots,\sqrt{w_r}X)$ gives
\begin{equation}
 \widetilde K\in\mathcal B_{rm}^{\le}(\rho),\qquad
 g_{\widetilde K}(\iota_w X,\iota_w Y)=\sum_{j=1}^r w_j g_{K_j}(X,Y).
 \label{eq:metric-mixture-pullback}
\end{equation}
A direct sum of normalized coupling operators is again normalized.
\end{prop}
\begin{proof}
Let a quantum channel $\Lambda$ act on $\rho$ and on each tangent component, and send each $K_j$ to
$K'_j=(\operatorname{id}_m\otimes\Lambda)(K_j)$.
With $X'=\Lambda^{\oplus m}X$, \eqref{eq:contraction-tangent-metric} gives $g_{K'_j}(X',X')\le g_{K_j}(X,X)$ for every $j$.
Taking the weighted sum gives contractivity. The sum is positive definite since $g_{K_j}(X,X)>0$ for each $j$ whenever $X\ne0$.
For a measurement, summing \eqref{eq:ng-matrix} with the same weights gives the claimed matrix inequality, since $\sum_jw_j=1$.
Under normalization, each metric after measurement is the same direct sum of classical Fisher metrics, and hence so is their weighted sum.

Write $u=(u_1,\ldots,u_r)$ with $u_j\in\R^m$. Since $\widetilde K$ is block diagonal,
its compression along $u$ is the sum of the compressions of $K_j$ along $u_j$.
This sum is bounded above by $\sum_j\|u_j\|^2\rho=\|u\|^2\rho$, with equality under normalization.
We also have $\Gamma_{\widetilde K}=\bigoplus_j\Gamma_{K_j}$. Its range is the direct sum of the ranges, so~\LDcond{\widetilde K} holds, and its Moore--Penrose inverse is the direct sum of the individual inverses.
In Definition~\ref{def:nhmetric}, the two factors of $\sqrt{w_j}$ in $\iota_wX$ and $\iota_wY$ give the contribution $w_jg_{K_j}(X,Y)$, proving \eqref{eq:metric-mixture-pullback}.
\end{proof}
One can also average the coupling operators in the original auxiliary space. Let $\bar K=\sum_jw_jK_j$.
Since the summands of $\Gamma_{\bar K}=\sum_jw_j\Gamma_{K_j}$ are positive semidefinite, its kernel is the intersection of their kernels. Thus~\LDcond{\bar K} holds.
Completing the square gives
\[
 \begin{aligned}
 g_{\bar K}(X,X)
 &=\sup_R\sum_jw_j\bigl(2\langle X,R\rangle-\langle R,\Gamma_{K_j}R\rangle\bigr)\\
 &\le\sum_jw_j\sup_{R_j}\bigl(2\langle X,R_j\rangle-\langle R_j,\Gamma_{K_j}R_j\rangle\bigr)
 =\sum_jw_j g_{K_j}(X,X).
 \end{aligned}
\]
The inequality allows an independent choice of $R_j$ in each summand.
It follows that $\widehat F_{\bar K}\preceq\sum_jw_j\widehat F_{K_j}$.
For example, take $\rho>0$ and the two couplings $(I_2\pm\ii\beta\Omega_2)\otimes\rho$ with equal weights. Their average yields the SLD information $I_2\otimes J_0$,
whereas the average of their metrics has information matrix $I_2\otimes\Rea J_\beta$ by \eqref{eq:opening-beta-fisher}.

\subsection{An integral representation of Petz metrics and extremality of \texorpdfstring{$\beta$}{beta}-LD information}\label{app:ordinary-extrema}
At a faithful state $\rho>0$, consider ordinary complex monotone metrics on the complexified tangent space $(T_\rho\mathcal M)_{\C}$.
For a normalized operator monotone function $f:(0,\infty)\to(0,\infty)$, write $f(1)=1$ and $c_f(x,y)=1/[y f(x/y)]$.
In an eigenbasis of $\rho$ with eigenvalues $p_i$, the metric and its information matrix are
\begin{equation}
 g_f(X,Y)=\sum_{i,j}c_f(p_i,p_j)\overline{X_{ij}}Y_{ij},\qquad
 (J_f)_{jk}=g_f(D_j,D_k).
 \label{eq:petz-eigenbasis-metric}
\end{equation}
We allow $f$ to be nonsymmetric.

\begin{theorem}[Integral representation of Petz metrics by signed $t$-LD information]\label{thm:petz-ld-measure}
For each $f$ there is a unique probability measure $\mu_f$ on $[-1,1]$ such that
\begin{equation}
 \frac{1}{f(x)}=\int_{-1}^{1}\frac{2\,d\mu_f(t)}{(1+t)x+1-t}\quad(x>0),
 \qquad J_f(\rho)=\int_{-1}^{1}J_t(\rho)\,d\mu_f(t).
 \label{eq:petz-signed-measure}
\end{equation}
Conversely, every probability measure on $[-1,1]$ determines such an $f$ by the first identity in \eqref{eq:petz-signed-measure}. The symmetry $f(x)=x f(1/x)$ holds if and only if $\mu_f$ is invariant under $t\mapsto-t$.
In this case, writing $\nu_f$ for the pushforward of $\mu_f$ under $t\mapsto |t|$, we have
\begin{equation}
 J_f(\rho)=\int_0^1\Rea J_\beta(\rho)\,d\nu_f(\beta),\qquad
 c_f(x,y)=\int_0^1\frac{2(x+y)}{(x+y)^2-\beta^2(x-y)^2}\,d\nu_f(\beta).
 \label{eq:petz-real-measure}
\end{equation}
\end{theorem}
\begin{proof}
The adjoint function $f^*(z)=1/f(1/z)$ is operator monotone, because each of the two inversions reverses the matrix order.
Apply the integral representation by weighted harmonic means~\cite{ChansangiamLewkeeratiyutkul2015} to $f^*$.
Since $f^*(1)=1$, there is a unique probability measure $\sigma$ on $[0,1]$ such that $f^*(z)=\int_0^1(1-a+a/z)^{-1}d\sigma(a)$.
Set $z=1/x$ and push $\sigma$ forward by the bijection $a\mapsto t=2a-1$. The denominator becomes $1-a+ax=((1+t)x+1-t)/2$, proving the first identity in \eqref{eq:petz-signed-measure}.
Conversely, transporting a given $\mu_f$ back by $a=(1+t)/2$ gives a harmonic-mean integral defining a normalized operator monotone function $f^*$. Taking its adjoint recovers $f$. These operations are reversible, which gives uniqueness.

Substitute $x=p_i/p_j$ into the first identity in \eqref{eq:petz-signed-measure} and divide by $p_j$. The resulting kernel is
$2/[(1+t)p_i+(1-t)p_j]$, the eigenvalue of $\Kop_t^{-1}$ on the matrix unit $|i\rangle\langle j|$.
Interchanging the finite sum over $i,j$ with the integral in \eqref{eq:petz-eigenbasis-metric} gives $J_f=\int J_t\,d\mu_f$.
Write $k_t(x,y)=2/[(1+t)x+(1-t)y]$. Then $k_t(y,x)=k_{-t}(x,y)$.
The transpose function $f^\top(x)=x f(1/x)$ has kernel $c_{f^\top}(x,y)=c_f(y,x)$, so the reflection of $\mu_f$ under $t\mapsto-t$ represents $f^\top$.
In particular, $f^\top$ is normalized and operator monotone, and uniqueness gives the equivalence between $f=f^\top$ and symmetry of $\mu_f$.
The relation $J_{-t}=\overline{J_t}$ also gives $J_{f^\top}=\overline{J_f}$.

When $\mu_f$ is symmetric, we may integrate the even part of the integrand against its pushforward $\nu_f$ under $\beta=|t|$.
Since $J_{-\beta}=\overline{J_\beta}$, this even part is $\Rea J_\beta$. For the kernel we obtain
\[
 \frac{k_\beta(x,y)+k_{-\beta}(x,y)}2
 =\frac1{x+y+\beta(x-y)}+\frac1{x+y-\beta(x-y)}
 =\frac{2(x+y)}{(x+y)^2-\beta^2(x-y)^2}.
\]
This proves \eqref{eq:petz-real-measure}. The kernel formula is Hansen's representation of the Morozova--Chentsov kernel~\cite{Hansen2008} with $\beta=(1-\lambda)/(1+\lambda)$.
\end{proof}

\begin{cor}[Least and greatest complex monotone metrics at fixed slope]\label{prop:ordinary-metric-extrema}
Fix $\beta\in[0,1]$ and write $w_\pm=(1\pm\beta)/2$. For every $f$ with $f'(1)=w_+$,
\begin{equation}
 J_\beta\ \preceq\ J_f\ \preceq\ w_+ J_{+1}+w_- J_{-1}.
 \label{eq:ordinary-metric-extrema}
\end{equation}
The weighted arithmetic mean $A_\beta(x)=w_-+w_+x$ attains the lower bound, and the weighted harmonic mean $H_\beta(x)=(w_-+w_+/x)^{-1}$ attains the upper bound.
For $f'(1)=w_-$, the two extremal matrices are their respective complex conjugates.
\end{cor}
\begin{proof}
Differentiating the first identity in \eqref{eq:petz-signed-measure} at $x=1$ gives
\begin{equation}
 2f'(1)-1=\int_{-1}^1 t\,d\mu_f(t).
 \label{eq:petz-measure-slope}
\end{equation}
Indeed, the derivative of the integrand with respect to $x$ is bounded uniformly in $t$ near $x=1$ and takes the value $-(1+t)/2$ there.
Thus $f'(1)=w_+$ precisely when $\mu_f$ has mean $\beta$.

For fixed $x,y>0$, the kernel $k_t(x,y)=2/[(1+t)x+(1-t)y]$ is convex in $t$, being a positive multiple of the reciprocal of a positive affine function.
Jensen's inequality bounds the integral from below, and the chord joining the endpoint values at $t=-1,1$ bounds it from above. Thus
\[
 k_\beta(x,y)\ \le\ c_f(x,y)=\int_{-1}^{1} k_t(x,y)\,d\mu_f(t)
 \ \le\ w_+ k_{+1}(x,y)+w_- k_{-1}(x,y).
\]
For any $z\in\C^d$, let $X=\sum_k z_kD_k$. Set $x=p_i$, $y=p_j$, multiply by $|X_{ij}|^2$, and sum over $i,j$ to obtain \eqref{eq:ordinary-metric-extrema}.
The measures $\delta_\beta$ and $w_+\delta_{+1}+w_-\delta_{-1}$ attain the lower and upper bounds, respectively. Both have mean $\beta$.
Taking reciprocals at $y=1$ identifies the corresponding functions as $A_\beta$ and $H_\beta$, and gives $H_\beta(x)\le f(x)\le A_\beta(x)$ for every $x>0$.
Reflecting the measure under $t\mapsto-t$ treats the case of slope $w_-$. The mean changes from $\beta$ to $-\beta$ and the information matrix is conjugated.
\end{proof}
If two normalized functions satisfy $f\le h$ everywhere, then $h-f$ has a minimum at $1$, so $f'(1)=h'(1)$. It follows that $A_\beta$ is maximal and $H_\beta$ is minimal among all normalized operator monotone functions.
Order the corresponding metrics by their quadratic forms at every faithful state and in every complex tangent direction.
Equation~\eqref{eq:petz-eigenbasis-metric} gives $g_f\ge g_h$ whenever $f\le h$. Conversely, for any $x>0$ take $\rho=\operatorname{diag}(x,1)/(1+x)$ in the full two-level model and
$X=|1\rangle\langle2|$. Then $g_f(X,X)=(1+x)/f(x)$, so the order on metrics is precisely the reverse of the order on functions.

\begin{proof}[Proof of Corollary~\ref{cor:ordinary-metric-bound}]
Equation~\eqref{eq:petz-measure-slope} gives $2f'(1)-1\in[-1,1]$.
Set $\beta=|2f'(1)-1|$. If $f'(1)\ge1/2$, Corollary~\ref{prop:ordinary-metric-extrema} gives
$J_f^{-1}\preceq J_\beta^{-1}$. Every real symmetric $V$ satisfying $V\succeq J_\beta^{-1}$ therefore also satisfies $V\succeq J_f^{-1}$. Minimizing $\Tr(WV)$ over the latter feasible set gives $C_f(W)\le C^{(\beta)}(W)$.
If $f'(1)<1/2$, reflection gives a measure of mean $\beta$ representing $f^\top$.
Since $J_{f^\top}=\overline{J_f}$ and conjugation preserves the feasibility of real symmetric $V$, we have $C_f(W)=C_{f^\top}(W)$. Applying the bound for slope $(1+\beta)/2$ to $f^\top$ yields $C_f(W)\le C^{(\beta)}(W)$~\cite{Yamagata2021}.
Conversely, for each $\beta\in[0,1]$, taking $f=A_\beta$ gives equality, so the two maxima agree.
The assertion for $d=2$ follows from Corollary~\ref{cor:metric-two}.
\end{proof}

\subsection{Realizing symmetric Petz metrics by product coupling operators}
At a fixed state, only finitely many values of the kernel in \eqref{eq:petz-real-measure} matter. We determine the minimum number of auxiliary rows from the eigenvalue ratios and the representing measure.

\begin{cor}[Minimum number of rows for a product coupling]\label{cor:petz-one-block}
Let $\rho$ be a faithful state in finite dimension, with eigenvalues $p_i$. Let $a_1,\ldots,a_N$ be the distinct positive values of
$((p_i-p_j)/(p_i+p_j))^2$. Equivalently, $N$ counts the distinct eigenvalue ratios greater than one. For a normalized symmetric Petz metric, let $\mu_f$ be the symmetric probability measure on $[-1,1]$ in Theorem~\ref{thm:petz-ld-measure}.
On the full tangent space of traceless self-adjoint operators at $\rho$, the minimum number of rows required to realize the metric as the first diagonal block of the extended information matrix for a normalized product coupling is
\begin{equation}
 m_{\min}:=\min\bigl\{m\ge1:\ \exists\,L\in\mathcal H_m,\,
 J_f(\rho)=[\widehat F_{L\otimes\rho}]_{11}\bigr\}
 =\min\{N+1,\#\operatorname{supp}\mu_f\}.
 \label{eq:petz-pointwise-block}
\end{equation}
In particular, $m_{\min}=1$ at the maximally mixed state, and two rows suffice whenever $\rho$ has only two distinct eigenvalues.
\end{cor}
\begin{proof}
Write $L=I_m+\ii A\in\mathcal H_m$ and $\ii A=\sum_t t\Pi_t$. By \eqref{eq:joint-fisher-spectrum},
\[
 [\widehat F_{L\otimes\rho}]_{11}=\int_{-1}^1 J_t(\rho)\,d\sigma(t),
 \qquad \sigma=\sum_t\|\Pi_t e_1\|^2\delta_t .
\]
This probability measure is symmetric since $\Pi_{-t}=\overline{\Pi_t}$, and is supported on at most $m$ points.
Conversely, any symmetric probability measure supported on $s$ points of $[-1,1]$ can be realized with $s$ rows.
Form $\widetilde L$ as the direct sum of $I_2+\ii t\Omega_2$ for each pair $\pm t$ with $t>0$, and a scalar block $1$ if zero is an atom.
In each block give the first coordinate of a real vector $v$ the square root of the total mass of that block, and set the remaining coordinates to zero.
Then $\|v\|=1$. Choose a real orthogonal $O$ with $Oe_1=v$. The first basis vector in each two-dimensional block has squared projection $1/2$ onto each eigenspace of $\ii t\Omega_2$, so $L=O^{\mathsf T}\widetilde L O\in\mathcal H_s$ gives the prescribed measure.

By \eqref{eq:petz-real-measure}, the kernel for a pair $p_i,p_j$ is the average of
$2/[(p_i+p_j)(1-a_k t^2)]$ when the pair gives $a_k$, and is independent of $t$ when $p_i=p_j$.
For matrix units in an eigenbasis of $\rho$, testing on $E_{ij}+E_{ji}$ with $i\ne j$ isolates each off-diagonal coefficient.
Thus the two metrics agree exactly when $\sigma$ and $\mu_f$ integrate $1$ and $(1-a_k t^2)^{-1}$, $1\le k\le N$, equally.
Put $D(t)=\prod_{k=1}^N(1-a_k t^2)>0$ on $[-1,1]$. Multiplying these functions by $D$ gives a basis of the even polynomials of degree at most $2N$, by partial fractions. Odd moments vanish by symmetry. Hence the condition is equivalent to
\[
 \int_{-1}^1 t^j\,\frac{d\sigma(t)}{D(t)}
 =\int_{-1}^1 t^j\,d\lambda(t)
 \quad(0\le j\le 2N),\qquad d\lambda(t)=\frac{d\mu_f(t)}{D(t)}.
\]

The Gram matrix of $1,t,\ldots,t^N$ in $L^2(\lambda)$ has rank
$r=\min\{N+1,\#\operatorname{supp}\mu_f\}$ by the Vandermonde determinant.
The moment identities give the same Gram matrix for $d\sigma/D$, hence $r\le\#\operatorname{supp}\sigma\le m$.

To attain the bound, we construct a symmetric Gauss quadrature rule. Compress multiplication by $t$ to the span of $1,t,\ldots,t^N$ in $L^2(\lambda)$.
The resulting self-adjoint contraction $H$ has a spectral measure $\eta$ at the constant function $1$ with at most $r$ atoms in $[-1,1]$.
Reflection fixes $1$ and sends $H$ to $-H$, so $\eta$ is symmetric. Since $H^j1=t^j$ for $0\le j\le N$,
\[
 \int t^{j+k}\,d\eta(t)
 =\langle H^j1,H^k1\rangle_{L^2(\lambda)}
 =\int t^{j+k}\,d\lambda(t)\qquad(0\le j,k\le N).
\]
Taking $d\sigma=D\,d\eta$ gives the required moments and $\int D\,d\eta=\int D\,d\lambda=1$.
The construction above therefore realizes the metric with $r$ rows.
\end{proof}
The measure $\mu_f$ depends only on $f$, whereas the realizing matrix $L$ may depend on $\rho$.
For the Bogoliubov--Kubo--Mori (BKM) metric, $\mu_f$ is uniform on $[-1,1]$, so $m_{\min}=N+1$.
The dependence on the state is essential here. At $y=1$ every finite mixture of $\beta$-LD kernels is rational in $x$, which precludes agreement with $c_f(x,1)=\log x/(x-1)$ over all eigenvalue ratios.

\subsection{Comparison with Hayashi's \texorpdfstring{$p$}{p}-inner product}
Given a probability measure $p$ on $[0,1]$, Hayashi~\cite{Hayashi2017} defines the inner products of scores $A,B$ and of tangent vectors $X,Y$ by
\begin{equation}
 \begin{aligned}
 E_{\rho,p}(A)&=\int_0^1\rho^s A\rho^{1-s}\,p(ds),\\
 \langle A,B\rangle^{(e)}_{\rho,p}&=\tr[A^\dagger E_{\rho,p}(B)],\qquad
 \langle X,Y\rangle^{(m)}_{\rho,p}=\tr[X^\dagger E_{\rho,p}^{-1}(Y)].
 \end{aligned}
 \label{eq:hayashi-inner-products}
\end{equation}
Since $\rho^s|i\rangle\langle j|\rho^{1-s}=p_i^s p_j^{1-s}|i\rangle\langle j|$, the eigenvalue of $E_{\rho,p}$ on this matrix unit is $p_j f_p(p_i/p_j)$, with $f_p(x)=\int_0^1 x^s p(ds)$.
Hayashi's construction first integrates to obtain $f_p$ and then takes its reciprocal. In \eqref{eq:petz-signed-measure} the kernels indexed by $t$ integrate directly to $1/f$. Table~\ref{tab:petz-measures} illustrates the distinction for three symmetric metrics.
\begin{table}[htbp]
\centering
\caption{Measures representing three symmetric Petz metrics}\label{tab:petz-measures}
\begin{tabular}{@{}lll@{}}
\toprule
Symmetric Petz function $f(x)$ & Hayashi measure $p$ for $f_p=f$ & $\beta$-LD measure $\nu_f$\\
\midrule
SLD \quad $(1+x)/2$ & $(\delta_0+\delta_1)/2$ & $\delta_0$\\
BKM \quad $(x-1)/\log x$ & Uniform $ds$ & Uniform $d\beta$\\
Maximal metric \quad $2x/(1+x)$ & None & $\delta_1$\\
\bottomrule
\end{tabular}
\end{table}
The BKM row follows from $\int_0^1 x^s ds=(x-1)/\log x$ and $\int_0^1(1-a+ax)^{-1}da=\log x/(x-1)$. For \eqref{eq:petz-signed-measure}, the uniform law of $a\in[0,1]$ pushes forward under $t=2a-1$ to the uniform law on $[-1,1]$, and then under $\beta=|t|$ to the uniform law on $[0,1]$. The identities extend to $x=1$ by continuity.

\begin{prop}[Symmetric Petz metrics represented directly by Hayashi's $p$-inner product]\label{prop:hayashi-power-max}
Suppose a symmetric Petz function $f$ has a finite limit at infinity. No probability measure $p$ on $[0,1]$ then satisfies $f(x)=f_p(x)$ for all $x>0$. The symmetric Petz metrics obtained directly from Hayashi's construction thus form a proper subset of all symmetric Petz metrics.
\end{prop}
\begin{proof}
If $p\ne\delta_0$, then $\mu=\int_0^1 s\,p(ds)>0$. Jensen's inequality for the convex function $s\mapsto x^s$ gives $f_p(x)\ge x^\mu$, so $f_p(x)\to\infty$ as $x\to\infty$. If $p=\delta_0$, then $f_p\equiv1$, which fails the symmetry condition $f(x)=xf(1/x)$.
In particular, the maximal symmetric metric has no such representation, since its function $f(x)=2x/(1+x)$ tends to $2$ as $x\to\infty$.
\end{proof}

\section{Nonattainment of the NH primal infimum at a singular state}\label{app:nh-nonattainment}
In the two-parameter, three-level model of Yamagata~\cite{YamagataSupport}, the infimum in \eqref{eq:nhp} equals $2$ and no feasible point attains it.
Take $W=I_2$ and let the state at the reference point be $\rho=P/2$, where $P=|0\rangle\langle0|+|1\rangle\langle1|$.
Writing $|\pm\rangle=(|0\rangle\pm|1\rangle)/\sqrt2$, we may choose the SLDs as
\[
 L_1=|0\rangle\langle0|-|1\rangle\langle1|,\qquad
 L_2=\sqrt2\bigl(|+\rangle\langle2|+|2\rangle\langle+|\bigr).
\]
The SLD information matrix is $I_2$. The locally unbiased estimators constructed there have covariance
$V_\varepsilon=\operatorname{diag}((1-\varepsilon)^{-1},1)$ for $0<\varepsilon<1$, so
\begin{equation}
 2=\CS(I_2)\le\CNH(I_2)\le C_{\rm opt}(I_2)
 \le\lim_{\varepsilon\downarrow0}\Tr V_\varepsilon=2 .
 \label{eq:nh-singular-value}
\end{equation}

For a feasible point $(R,\mathbb L)$ in \eqref{eq:nhp}, put $\Delta=\mathbb L-RR^\dagger\succeq0$.
Using $D_i=(\rho L_i+L_i\rho)/2$, $\tr(D_iR_i)=1$, and $\tr(\rho L_i^2)=1$,
we can write the gap between its objective value and the infimum in \eqref{eq:nh-singular-value} as
\begin{equation}
 \sum_{i=1}^2\tr(\rho\mathbb L_{ii})-2
 =\sum_{i=1}^2\bigl\|(R_i-L_i)\sqrt\rho\bigr\|_{\rm HS}^2
 +\bigl\|\Delta^{1/2}(I_2\otimes\sqrt\rho)\bigr\|_{\rm HS}^2 .
 \label{eq:nh-singular-equality}
\end{equation}
If the infimum were attained, every term on the right of \eqref{eq:nh-singular-equality} would vanish. Since $\sqrt\rho=P/\sqrt2$, this would give
$R_iP=L_iP$ and $\Delta(I_2\otimes P)=0$.
The $(1,2)$ and $(2,1)$ blocks of the second identity, together with $\mathbb L_{12}=\mathbb L_{21}$, would imply
$R_1R_2P=\mathbb L_{12}P=\mathbb L_{21}P=R_2R_1P$.
Yet both $|+\rangle$ and $|-\rangle$ lie in the range of $P$, and $L_2|-\rangle=0$, $L_1|-\rangle=|+\rangle$. Hence
\[
 [R_1,R_2]|-\rangle=-R_2|+\rangle=-L_2|+\rangle=-\sqrt2\,|2\rangle\ne0 .
\]
This contradicts $[R_1,R_2]P=0$ and proves nonattainment in \eqref{eq:nhp}.

\section*{Declarations}
\paragraph{Funding.}
This work was supported by the Japan Society for the Promotion of Science (JSPS KAKENHI, grants JP23H01090 and JP22K03466) and the Japan Science and Technology Agency (JST ERATO, grant JPMJER2402).
\paragraph{Competing interests.}
The author declares no competing interests.
\paragraph{Data availability.}
All results in this article are analytical. No datasets were generated or analyzed.
\paragraph{Use of generative AI.}
The author used OpenAI’s ChatGPT to assist in drafting and revising the manuscript and in developing some of the mathematical arguments.

\end{document}